\documentclass{article}
\usepackage{graphicx} 
\usepackage{waingarten}
\title{Dimension-Free $\ell_2^2$-Sampling Algorithms for Eigenvalue Estimation}
\date{}
    \author { 
      Nicolas Menand\thanks{University of Pennsylvania. Supported by the National Science Foundation (NSF) under Grant No. CCF-2337993, as well as No. CCF-2045128. Email: \texttt{nmenand@cis.upenn.edu}.}
      \and
      Erik Waingarten\thanks{University of Pennsylvania. Supported by the National Science Foundation (NSF) under Grant No. CCF-2337993. }
      \and
      David P. Woodruff\thanks{Carnegie Mellon University and Google Research. Supported in part by Office of Naval Research award number N000142112647, and a Simons Investigator Award} }

\begin{document}

\maketitle

\begin{abstract}
We study the problem of estimating the eigenvalues of a symmetric matrix $A \in \R^{n \times n}$ to an additive error $\eps\|A\|_F$ with constant probability, given query access to the entries of $A$ and access to the squared row norms.
We give an algorithm which queries $\tilde{O}(\log(1/\eps))/\eps^4$ entries of $A$, all of which lie in a single principal submatrix of dimension $O(\log(1/\eps)/\eps^2)$. 
The previous best bounds, due to Swartworth and Woodruff (SODA 2025), grow as $\polylog(n/\eps)$. Our bounds are independent of $n$. 
We complement our algorithm with lower bounds which show that all algorithms in the $\ell_2^2$-model must query entries in $\Omega(\log(1/\eps)/\eps^2)$ distinct rows and columns, and must query $\Omega(\log(1/\eps)/\eps^4)$ entries in total. 
The dimension of our sampled principal submatrix is therefore optimal up to a constant factor, and our query complexity is optimal up to a $\poly(\log\log(1/\eps))$ factor.
\end{abstract}

\newpage
{\setlength{\parskip}{4.3pt}\tableofcontents}
\newpage

\section{Introduction}
 
Computing the eigenvalues of a symmetric matrix is among the most basic
primitives in computational mathematics, and is the starting point of a great
many spectral algorithms across machine learning, data analysis, and scientific
computing (see~\cite{KV09} for a survey). Classical algorithms compute the
entire spectrum to high precision in polynomial time~\cite{Francis61,GVL13}, but
any such algorithm must, at the very least, read its input: for a dense
$n \times n$ matrix $A$, this already costs $\Omega(n^2)$ time. As the matrices
arising in modern applications grow, even this linear-in-the-input cost becomes
prohibitive, so sublinear-time algorithms are desired---that is, those inspecting only a vanishing fraction of
the entries of $A$. This goal has driven a long line of work in sublinear
numerical linear algebra, including low-rank approximation~%
\cite{MM17,MW17,BW18,BCW20}, kernel density estimation~\cite{CS17,CKNS20}, and testing positive-semidefiniteness~\cite{BCJ20}. 
For estimating all of the eigenvalues of a
symmetric, not necessarily PSD, matrix, Bhattacharjee, Dexter, Drineas, Musco, and
Ray~\cite{BDD+24} first asked whether a
sublinear number of entry queries to $A$ suffices. They and subsequent work~\cite{SW25} studied the following two settings:
\begin{itemize}
    \item In the bounded-entry model~\cite{BLWZ19,BCJ20}, one assumes that $\|A\|_\infty \le 1$ and asks for an additive $\eps n$-approximation to every eigenvalue. 
    \item In the $\ell_2^2$-sampling model, the algorithm is given query access to $A$
together with the list of squared row norms $\|A_1\|_2^2,\dots,\|A_n\|_2^2$
(equivalently, the ability to sample a row index $i$ with probability
proportional to $\|A_i\|_2^2$ and knowledge of these probabilities and of $\|A\|_F$), and asks for an additive
$\eps\|A\|_F$-approximation to every eigenvalue.
\end{itemize} 
These are arguably the most natural models for computing on large or implicit matrices (e.g., similar to the dense-graph model of~\cite{GGR98}).\footnote{Some assumption on $A$ is unavoidable. A matrix that is entirely zero
except for a single large entry at positions $(i,j)$ and $(j,i)$ is
indistinguishable from the all-zeros matrix unless one inspects $\Omega(n^2)$
entries, and yet the two have very different spectra.} Furthermore, row-norm samplers have become a standard
primitive, both in the randomized numerical linear algebra literature and, more
recently, as the data-structural backbone of so-called ``quantum-inspired''
algorithms~\cite{Tang19}; when $A$ is stored entrywise, they are
inexpensive to maintain, supporting $O(\log n)$-time sampling and entry
updates. 

In both models, the algorithms studied share a common structure: they sample a random principal submatrix $A_S = (A_{ij})_{i,j\in S}$ of $A$ and (after minor processing) compute its eigenvalues. The central quantity of interest is
the dimension $|S|$ of the sampled principal submatrix (since reading the entire submatrix takes $|S|^2$ queries). This leads to two natural measures for the complexity of an algorithm which receives query access to the entries of $A$ and approximates the spectrum of $A$.
\begin{itemize}
\item \textbf{Query Complexity:} The number of entries of $A$ which the algorithm reads.
\item \textbf{Sample Complexity:} The number of distinct rows (equivalently, columns) of $A$ in which the algorithm queries an entry, i.e., the dimension of the smallest principal submatrix which contains all queries.
\end{itemize}

In the bounded-entry model, the dependence on the dimension $n$ is already known to be unnecessary: \cite{BDD+24} showed that a principal submatrix of dimension $\polylog(n)/\eps^3$ suffices, and \cite{SW25} improved this to $\polylog(1/\eps)/\eps^2$, which is independent of $n$.

In the $\ell_2^2$-sampling model, however, the dependence on $n$ remained. 
The prior bounds in this model, summarized in Table~\ref{tab:results}, were sub-optimal with respect to both $n$ and $\eps$. Specifically, the state of the art~\cite{SW25} incurred a $\polylog(n/\eps)$ dependence, and removing this dependence on $n$ was recently posed as an open question in~\cite{W25}: is there an algorithm in the $\ell_2^2$-sampling model whose complexity depends only on $\eps$? 

\subsection{Our Contributions}

Our main result answers this question with the first dimension-free algorithm in the $\ell_2^2$-sampling model: it estimates every eigenvalue of a symmetric matrix $A$ up to an additive $\eps\|A\|_F$ error, while reading entries of a single principal submatrix of dimension $O(\log(1/\eps)/\eps^2)$, regardless of $n$. Together with matching lower bounds, we show that the sample complexity of the problem is $\Theta(\log(1/\eps)/\eps^2)$.

\begin{theorem}[Upper Bound--Informal (see Theorem~\ref{thm:main-general})]\label{thm:upper-informal}
There exists a randomized algorithm that, given query access to a symmetric matrix
$A \in \R^{n\times n}$, accuracy parameter $\eps \in (0,1/2)$, and squared row norms $\|A_1\|_2^2,\dots,\|A_n\|_2^2 \in \R$, outputs estimates $\wh\blambda_1,\dots,\wh\blambda_n \in \R$ which, with probability at least $2/3$, satisfy
\[
   \forall i \in [n] : \bigl|\wh\blambda_i - \lambda_i(A)\bigr| \;\le\; \eps\|A\|_F .
\]
\begin{itemize}
    \item The algorithm has \textbf{sample complexity} $O(\log(1/\eps)/\eps^2)$. 
    \item The algorithm has \textbf{query complexity} $\tilde{O}(\log(1/\eps))/\eps^4$.
\end{itemize}
\end{theorem}

The algorithm (Figure~\ref{fig:alg}) modifies the algorithms studied in~\cite{BDD+24,SW25} by adding an extra post-processing step (the subroutine \RegSub{}) after sampling a principal submatrix.
In this step, rather than reading the entire submatrix, which takes $O(\log^2(1/\eps)/\eps^4)$ queries, the algorithm reads a random $\poly(\log\log(1/\eps))/\log(1/\eps)$-fraction of its entries, and discards the large entries it reads that appear in large rows or in small dense clusters.
This extra step is still non-adaptive: the algorithm's queries can all be specified before the algorithm reads any entry of $A$.
\ignore{{\color{red}The analysis of this step applies to any symmetric matrix whose entries and row norms are bounded, and may be of independent interest.

\begin{theorem}[Regularized Sub-Sampling--Informal (see Lemma~\ref{lem:reg-sub-sample})]\label{thm:reg-informal}
There exists a randomized algorithm that, given query access to a symmetric matrix $X \in \R^{N\times N}$, an accuracy parameter $\delta \in (0,1)$, and parameters $b, \Delta > 0$ such that
\[ \max_{i\neq j}|X_{ij}| \leq b \qquad\text{and}\qquad \max_i\sum_{j\neq i}X_{ij}^2 \leq b^2\Delta, \]
where $\Delta$ is at least $\log N$ and a sufficiently large constant, outputs a symmetric matrix $\bM \in \R^{N\times N}$ which, with probability at least $0.97$, satisfies
\[ \|X - \bM\|_2 \leq \delta\, b\Delta. \]
The algorithm non-adaptively queries the diagonal of $X$, and each off-diagonal entry independently with probability $q = \min\{1, O(\log^4(\Delta)/(\delta^4\Delta))\}$.
\end{theorem}

The natural approach is uniform sub-sampling, which keeps every off-diagonal entry with probability $q$ and rescales it by $1/q$. This gives an unbiased estimate of $X$ whose error has independent entries, and by a bound of Bandeira and van Handel~\cite{BvH16}, its spectral norm is $O(b\sqrt{\Delta/q} + b\sqrt{\log N}/q)$. The first term comes from the variance of the rows, and is at most $\delta b\Delta$ once $q \gtrsim 1/(\delta^2\Delta)$. The second term comes from the largest entries, and when $\log N = \Theta(\Delta)$, it requires $q \gtrsim 1/(\delta\sqrt{\Delta})$. Theorem~\ref{thm:reg-informal} matches the first requirement up to a $\log^4 \Delta$ factor, at the cost of discarding some of the sampled entries.
The principal submatrix $X = \bS A'\bS^{\intercal}$ sampled by our algorithm satisfies these assumptions with $b = \Theta(\eps\|A\|_F/\log(1/\eps))$, $\Delta = \Theta(\log(1/\eps))$ and $N = O(\log(1/\eps)/\eps^2)$, so that $b\Delta = \Theta(\eps\|A\|_F)$, and Theorem~\ref{thm:reg-informal} gives the query complexity of Theorem~\ref{thm:upper-informal}. In this application, the lower bound of Theorem~\ref{thm:lower-informal} below shows that reading a $q = o(1/\log(1/\eps))$ fraction of the entries of $\bS A'\bS^{\intercal}$ cannot suffice, so Theorem~\ref{thm:reg-informal} is optimal up to the $\log^4 \Delta$ factor.}}

We complement Theorem~\ref{thm:upper-informal} with lower bounds, showing that the $\log(1/\eps)$ factor is necessary.

\begin{theorem}[Lower Bound--Informal (see Theorems~\ref{thm:sample-lb} and~\ref{thm:query-lb})]\label{thm:lower-informal}
    Any (possibly adaptive) algorithm which, given query access to a symmetric matrix $A \in \R^{n\times n}$ and its squared row norms, estimates every eigenvalue of $A$ to within additive error $\eps\|A\|_F$ with probability at least $2/3$, must have worst-case  
    \begin{itemize}
        \item  \textbf{sample complexity:} $\Omega(\log(1/\eps)/\eps^2)$
        \item  \textbf{query complexity:} $\Omega(\log(1/\eps)/\eps^4)$ 
    \end{itemize}
\end{theorem}

The above lower bound implies that the sample complexity of Theorem~\ref{thm:upper-informal} is optimal up to a constant factor. In other words, $\Theta(\log(1/\eps)/\eps^2)$ is the smallest dimension of a principal submatrix from which one can estimate the spectrum of $A$ in the $\ell_2^2$-sampling model. Since the upper bound holds for every $n$ and the lower bounds hold for arbitrarily large $n$, this pins down the sample complexity as a function of $\eps$ alone. Moreover, the lower bounds hold for adaptive algorithms, while our algorithm is non-adaptive, so adaptivity cannot reduce the sample complexity by more than a constant factor. For the query complexity, the two bounds match up to a $\poly(\log\log(1/\eps))$ factor.
Both lower bounds use the same hard instance: a block-diagonal matrix with $\Theta(1/\eps^2)$ blocks of random sign, whose rows all have the same norm. Any algorithm which is correct with probability $2/3$ must find every block with probability at least $1/3$, which leads to a coupon-collector argument (see Section~\ref{sec:lb}). Our lower bounds do not apply to the bounded-entry model, since the error $\eps n$ allowed there is much larger than $\eps\|A\|_F$. Table~\ref{tab:results} summarizes our bounds alongside those of prior work.

Whether adaptive queries can close the $\poly(\log\log(1/\eps))$ gap in the query complexity is analogous to a question in property testing in the dense graph model~\cite{GGR98}, where a tester can be measured either by the number of vertices which it accesses (its sample complexity) or by the number of vertex pairs which it queries (its query complexity). Every tester can be converted into a canonical tester, which queries every pair of the vertices it samples~\cite{GT03}, but for some properties, adaptive testers make polynomially fewer queries than any canonical tester~\cite{GR09,GR10} (see also~\cite{G17}).

Our approach also suggests an improvement in the bounded-entry model, where $\|A\|_\infty \leq 1$ and estimates are allowed additive $\eps n$ error. There, the algorithm does not receive row norms, but adding a random symmetric sign matrix $\bG$ to $A$ perturbs every eigenvalue by at most $\|\bG\|_2 = O(\sqrt{n})$ and makes every squared row norm $\Theta(n)$, so the algorithm can use uniform weights in place of the row norms. The entries of the sampled submatrix are also smaller, so the algorithm can read a sparser subset of them, which suggests a query complexity of $O(\log(1/\eps)/\eps^4)$. We sketch this reduction in Remark~\ref{rem:bounded-entry}.

\begin{table}[h]
\centering
\renewcommand{\arraystretch}{1.3}
\begin{tabular}{l c c}
\hline
\textbf{Reference} & \textbf{Sample Complexity} & \textbf{Query Complexity} \\
\hline
\cite{BDD+24} & $O(\log^{10} n / \eps^8)$ & $O(\log^{20} n / \eps^{16})$ \\
\cite{SW25}   & $\polylog(n/\eps) / \eps^2$ & $\polylog(n/\eps) / \eps^4$ \\
\textbf{This work}, upper bound (Thm.~\ref{thm:main-general}) & $O(\log(1/\eps)/\eps^{2})$ & $\tilde{O}(\log(1/\eps))/\eps^{4}$ \\
\textbf{This work}, lower bound (Thms.~\ref{thm:sample-lb} and~\ref{thm:query-lb}) & $\Omega(\log(1/\eps)/\eps^{2})$ & $\Omega(\log(1/\eps)/\eps^{4})$ \\
\hline
\end{tabular}
\caption{The sample complexity (principal submatrix dimension) and query complexity (the number of entries of $A$ read) to estimate all eigenvalues of a symmetric matrix to additive $\eps\|A\|_F$ error in the $\ell_2^2$-sampling model.}
\label{tab:results}
\end{table}
 
\subsection{Related Work}
Recent works have also studied the task of estimating the top eigenvectors of symmetric matrices. For bounded-entry PSD matrices, \cite{SW25} find a vector whose Rayleigh quotient is within $\eps n$ of $\lambda_{\max}(A)$ from $\tilde{O}(1/\eps)$ sampled columns. Two recent works extend the sampling approach to general symmetric matrices. Menand and Waingarten~\cite{MW26} give a local computation algorithm for the largest positive eigenvector of a bounded-entry matrix $A$, where the per-coordinate query complexity ranges from $\tilde{O}(1/\eps^2)$ to $\tilde{O}(1/\eps^{3.\ol{3}})$, depending on the ratio between the magnitudes of the largest positive and largest negative eigenvalues. Concurrently, Bhattacharjee, Musco, and Rutkowski~\cite{BMR26} approximate the eigenvectors corresponding to every eigenvalue of magnitude at least $\eps n$ by sampling $\tilde{O}(\log n/\eps^4)$ columns, and give analogous results in the $\ell_2^2$ model with error $\eps\|A\|_F$. In the bounded-entry model, both works give algorithms that use $\tilde{O}(n/\eps^2)$ queries to approximate the eigenvector of the largest-magnitude eigenvalue, and show that $\Omega(n/\eps^2)$ queries are necessary.
These works use prior eigenvalue estimation bounds in their analysis, and our improvements to the sample complexity can likely be applied to~\cite{MW26,BMR26} to improve their query complexities.

Another related line of work estimates the spectral density of $A$, i.e., the distribution of its eigenvalues. For normalized adjacency and Laplacian matrices of graphs, Cohen-Steiner, Kong, Sohler, and Valiant~\cite{CKSV18} give an algorithm based on random walks whose running time is independent of $n$ but exponential in $1/\eps$, and Braverman, Krishnan, and Musco~\cite{BKM22} give an algorithm which runs in $n\cdot\poly(1/\eps)$ time. Bhattacharjee, Jayaram, Musco, Musco, and Ray~\cite{BJM+25} consider a different model, where $A$ is accessed through matrix-vector products, and obtain improved error guarantees.

Beyond eigenvalue estimation, sublinear query algorithms are known for low-rank approximation of PSD matrices~\cite{MM17,MW17,BCW20}, distance matrices~\cite{BW18}, and Hankel matrices~\cite{MMS26}, for local reconstruction of matrices which are close to low rank~\cite{DGK17}, as well as for testing the rank~\cite{BLWZ19} and positive semi-definiteness~\cite{BCJ20} of a matrix. 

\subsection{Technical Overview}\label{sec:overview}

We give an overview of the algorithm and analysis behind Theorem~\ref{thm:upper-informal}, and then of the lower bounds of Theorem~\ref{thm:lower-informal}.
To simplify the analysis of the algorithm, we assume that every row of $A$ satisfies $\|A_i\|_2^2 \leq \|A\|_F^2/s$ where $s = \Theta(\log(1/\eps)/\eps^2)$, as the algorithm will sample rows of $A$ with probability 
$s\|A_i\|_2^2/\|A\|_F^2$ which the assumption bounds by at most $1$. As in~\cite{SW25}, we can assume this without loss of generality, as we can provide query access to a new $ns \times ns$ matrix with the same Frobenius norm and non-zero eigenvalues as $A$, but whose squared row norms are smaller by a factor of $s$. The new matrix replaces every row and column of $A$ by $s$ copies, so that it consists of $s^2$ copies of $A/s$. Entries in the new matrix can be read with a single query to $A$ and since the algorithm has no dependence on $n$, running it on the new matrix doesn't change the sample or query complexity. (Section~\ref{sec:reduction}). 

The algorithm (Algorithm~\ref{fig:alg}) proceeds in two stages. The first stage samples a principal submatrix of optimal dimension while the second stage sparsifies the principal submatrix to reduce the query complexity. 
\begin{itemize}
    \item \textbf{Sampling a principal submatrix.} Every row $i$ is sampled independently with probability $p_i = s\|A_i\|_2^2/\|A\|_F^2$ with $s = \Theta(\log(1/\eps)/\eps^2)$, and $\bS$ is the sampling matrix which keeps the sampled rows and rescales them by $1/\sqrt{p_i}$. The algorithm works with the (rescaled) principal submatrix $\bS A'\bS^{\intercal}$ of a matrix $A'$, which is obtained from $A$ by \emph{zeroing} the diagonal and every entry which is large compared to the norms of its row and column, namely every entry with
    $|A_{ij}| \geq 2\|A_i\|_2\|A_j\|_2/( \eps\|A\|_F)$.
    Since the row norms are known to the algorithm, zeroing requires no additional queries to $A$.
    \item \textbf{Regularized sub-sampling.} Instead of reading all of $\bS A'\bS^{\intercal}$, the subroutine \RegSub{} queries each of its entries independently with probability $q = \Theta((\log\log(1/\eps))^4/\log(1/\eps))$, and rescales the queried entries by $1/q$. It then \emph{flags} some of the rows, according to two rules which we describe in Section~\ref{sec:overview-reg}, and sets the large queried entries in the flagged rows and columns to zero. The algorithm outputs the eigenvalues of the resulting matrix $\bM$, padded with $n - |\bS|$ zeros.
\end{itemize}
Each stage perturbs the eigenvalues by $O(\eps\|A\|_F)$. Lemma~\ref{lem:submatrix} bounds the error of the first stage, which we prove in Section~\ref{sec:submatrix}, and Lemma~\ref{lem:reg-sub-sample} bounds the error of the second stage, which we prove in Section~\ref{sec:reg}. The first stage determines the sample complexity, however reading all $O(s^2) = O(\log^2(1/\eps)/\eps^4)$ entries of $\bS A'\bS^{\intercal}$ would exceed the lower bound on the query complexity by a $\log(1/\eps)$ factor. The second stage closes this gap up to a $\poly(\log\log(1/\eps))$ factor, since it reads $O(qs^2) = \tilde{O}(\log(1/\eps))/\eps^4$ entries.

\subsubsection{The Sampled Principal Submatrix}\label{sec:overview-submatrix}

The principal submatrix $\bS A'\bS^{\intercal}$ sampled in the first stage was analyzed in~\cite{BDD+24,SW25}, and our analysis follows the same general outline.
The best previous bound on the expected dimension $s$, due to~\cite{SW25}, is $s = \polylog(n/\eps)/\eps^2$.

Let $L = \eps\|A\|_F/200$ and decompose the zeroed matrix $A' = A'_H + A'_L$ by splitting the eigen-decomposition of $A'$ into its \emph{outer} eigenvalues, of magnitude at least $L$, and its \emph{middle} eigenvalues, of magnitude less than $L$ (Definition~\ref{def:spectral-decomp}). The analysis compares the spectra through the chain
\begin{equation}\label{eq:overview-chain}
\lambda_i(A) \approx \lambda_i(A') \approx \lambda_i(A'_H) \approx \lambda_i(\bS A'_H\bS^{\intercal}) \approx \lambda_i(\bS A'\bS^{\intercal}),
\end{equation}
where every step incurs an error of $O(\eps\|A\|_F)$. The prior analyses of the first step (zeroing) and the last step (the middle eigenvalues after sampling) lose $\polylog(n)$ factors, and that of the third step (the outer eigenvalues after sampling) loses $\log(1/\eps)$ factors. We now explain how to avoid each of these losses.

\paragraph{Zeroing.} A sampled entry $A_{ij}$ gets rescaled by $1/\sqrt{p_ip_j}$, equivalently $\|A\|_F^2/(s\|A_i\|_2\|A_j\|_2)$, so an entry which contains a large fraction of a small row's norm can become far larger than its contribution to the spectrum of $A$. For example, suppose that the only non-zero entry of row $i$ is $A_{ii} = a$. It contributes the eigenvalue $a$ to $A$, but when sampled it gets rescaled to $a/p_i = \|A\|_F^2/(sa)$, which is at least $\eps\|A\|_F$ when $a \leq \|A\|_F/(\eps s)$. If $A$ contains many such rows, some of them are likely to be sampled and produce a large spurious eigenvalue. The zeroing step removes such entries so that every entry of $\bS A'\bS^{\intercal}$ satisfies (Claim~\ref{clm:entry-bound})
\begin{equation}\label{eq:overview-entry}
\frac{|A'_{ij}|}{\sqrt{p_ip_j}} < \frac{2\|A_i\|_2\|A_j\|_2}{\eps\|A\|_F}\cdot\frac{\|A\|_F^2}{s\|A_i\|_2\|A_j\|_2} = O\Big(\frac{\eps\|A\|_F}{\log(1/\eps)}\Big).
\end{equation}
This maximum entry bound will be useful throughout the rest of the analysis, but we must first show that zeroing does not significantly perturb the spectrum, i.e. $\|A - A'\|_2 \leq \eps\|A\|_F$ (Lemma~\ref{lem:spectrum-A'}). 

Observe that a zeroed entry is large compared to the norms of its row and column, $\|A_i\|_2\|A_j\|_2 \lsim \eps\|A\|_F\cdot|A_{ij}|$, so multiplying both sides by $|A_{ij}|/(\|A_i\|_2\|A_j\|_2)$, every zeroed off-diagonal entry satisfies
\[ |A_{ij}| \lsim \eps\|A\|_F \cdot \sqrt{\frac{A_{ij}^2}{\|A_i\|_2^2}\cdot\frac{A_{ij}^2}{\|A_j\|_2^2}}. \]
Essentially a zeroed entry is at most $O(\eps\|A\|_F)$ times the product of the entry's fraction of squared row norm with its fraction of the squared column norm.
Taking the Rayleigh quotient over the matrix of zeroed off-diagonal entries and applying Cauchy--Schwarz, we can split the product over the row and column fractions into separate sums and bound each by $1$, which in turn bounds the Rayleigh quotient by $O(\eps\|A\|_F)$.
The error from the matrix of zeroed diagonal entries is trivially bounded by the maximum magnitude entry, which is always small due to the bounded row assumption, i.e. $|A_{ii}| \leq \|A_i\|_2 \leq \eps \|A\|_F$.

\paragraph{The Outer Eigenvalues.} We now show that sampling preserves the outer eigenvalues of $A'_H$ up to an additive $O(L)$ error. Since $A'_H$ has low rank, a natural approach is to ask that $\bS$ approximately preserve the geometry of its eigenvectors, and for an additive $O(L)$ error, the right notion is the subspace embedding guarantee of~\cite{SW25} (Lemma~\ref{lem:event-1}): for every $\lambda \geq L$ simultaneously, $\bS$ is a $\min(L/\lambda, 1/10)$-distortion subspace embedding for the span of the eigenvectors of $A'$ whose eigenvalues have magnitude at least $\lambda$.
Given this guarantee, \cite{SW25} show that sampling decreases every positive eigenvalue of $A'_H$ by at most $O(L)$ (Lemma~\ref{lem:outer-lb}).
It remains to show that sampling does not increase the outer eigenvalues by more than $O(L)$.
By Courant--Fischer, bounding the $i$-th eigenvalue reduces to bounding the top eigenvalue of $\bS A\bS^{\intercal}$, where the PSD matrix $A$ is $A'_H$ with its negative eigenvalues\footnote{Removing the negative eigenvalues of $A'_H$ can only increase the positive eigenvalues, and hence the upper bounds carry over. The bounds on the negative eigenvalues of $A'_H$ follow by symmetry.} and top $i-1$ eigenvalues removed. So it suffices to show that every such $A$ satisfies $\lambda_{\max}(\bS A\bS^{\intercal}) \leq \lambda_1 + O(L)$, where $\lambda_1 = \lambda_{\max}(A)$ (Lemmas~\ref{lem:outer-ub} and~\ref{lem:outer-top-ub}).

Let $A = U\Lambda U^{\intercal}$; then $\lambda_{\max}(\bS A\bS^{\intercal})$ can be expressed as $\max_{x \in \mathbb{S}^{n-1}}\|\bS U\Lambda^{1/2}x\|_2^2$. Without $\bS$, this is always $\lambda_1$, since the eigenvectors are orthogonal. Under $\bS$ the projected eigenvectors may align, and our goal is to understand how much these alignments can shift the top eigenvalue. Following~\cite{SW25}, we group the eigenvalues into $r = \lceil\log_2(\lambda_1/L)\rceil$ scales $(\lambda_1/2^i, \lambda_1/2^{i-1}]$, letting $U_i$ and $\Lambda_i$ hold the eigenvectors and eigenvalues in scale $i$, and splitting $x = (x_1,\dots,x_r)$ accordingly, so that
\[ \|\bS U\Lambda^{1/2}x\|_2^2 = \sum_{i,j}\big\langle \bS U_i\Lambda_i^{1/2}x_i,\ \bS U_j\Lambda_j^{1/2}x_j\big\rangle. \]
For $j \leq i$, scales $i$ and $j$ both lie in the span of the eigenvectors with eigenvalue above $\lambda_1/2^i$, on which $\bS$ is a $2^iL/\lambda_1$-distortion subspace embedding. Essentially, the alignment between two scales is bounded by the subspace embedding guarantee on the smaller eigenvalues. Splitting the sum into the diagonal and off-diagonal terms, we have that for $j < i$ the $(i,j)$ term is at most $2\sqrt2^{\,i-j}L\,\|x_i\|_2\|x_j\|_2$, and the $(i,i)$ term is at most $(\lambda_1/2^{i-1} + 2L)\|x_i\|_2^2$. Applying this to the unit vector $(\|x_1\|_2,\dots,\|x_r\|_2)$ gives $\lambda_{\max}(\bS A\bS^{\intercal}) \leq \|M\|_2 + 2L$ for the $r\times r$ matrix $M$ where
\[ M_{ii} = \frac{\lambda_1}{2^{i-1}} \qquad\text{and}\qquad M_{ij} = 2\sqrt{2}^{\,|i-j|}L \quad\text{for } i \neq j. \]
The diagonal of $M$ holds the eigenvalues at each scale, and its off-diagonal entries bound how much sampling aligns the eigenvectors at different scales. These grow geometrically away from the diagonal, up to $\Theta(\sqrt{\lambda_1L}) \gg L$. \cite{SW25} show that $\|M\|_2 \leq \lambda_1 + O(L\log(\lambda_1/L))$, which forces them to set $L = \eps\|A\|_F/\log(1/\eps)$, and costs a $\log^2(1/\eps)$ factor in $s$, since the guarantee requires $s$ to grow with $\|A\|_F^2/L^2$.

We show that $\|M\|_2 \leq \lambda_1 + O(L)$ when $\lambda_1$ is a large constant factor larger than $L$ (otherwise, the $1/10$-distortion guarantee suffices). Since the off-diagonal entries of $M$ can be as large as $\Theta(\sqrt{\lambda_1 L})$, a unit vector that places its mass along the overlap between the top scale and the lower scales might gain more from these cross terms than it loses on the diagonal. Two properties of $M$ prevent this. First, the top scale is separated from the rest by a constant-factor gap: the submatrix $M_{-1,-1}$ without the first row and column has norm at most $3\lambda_1/4$. Second, the overlap is small: the first row $M_{1,-1}$ of $M$ without its diagonal entry satisfies $\|M_{1,-1}\|_2^2 \leq 8L\lambda_1$. A unit vector can only exploit the overlap by moving mass off the top scale, but this loses more than it gains: for a unit vector $z = \alpha e_1 + \beta y$ where $y \in \mathbb{S}^{r-1}$ is an arbitrary unit vector,
\[ z^{\intercal}Mz \leq \alpha^2\lambda_1 + 2|\alpha\beta|\cdot\|M_{1,-1}\|_2 + \beta^2\cdot\frac{3\lambda_1}{4} \leq \lambda_1 + 32L. \]
In words, the overlap with the top scale increases the top eigenvalue by at most $\|M_{1,-1}\|_2^2$ divided by the gap, which is $O(L)$.

\paragraph{The Middle Eigenvalues.} It remains to show that the spectral norm of $\bS A'_L\bS^{\intercal}$ is bounded by $\eps\|A\|_F$, which by Weyl's inequality would show that $\bS A' \bS^{\intercal}$ approximates the spectrum of $\bS A'_H \bS^{\intercal}$. 
We will handle the diagonal and off-diagonal entries separately. To deal with the diagonal entries, we bound the entries of $A'_L$. We use the bound $|A'_{H,ij}| \leq \|A_i\|_2\|A_j\|_2/L$ of~\cite{BDD+24} (Claim~\ref{clm:incoherence-magnitude}), which has the same form as the zeroing condition. As in~\eqref{eq:overview-entry}, sampling therefore rescales every entry of $A'_H$, and hence of $A'_L = A' - A'_H$, to $O(\eps\|A\|_F/\log(1/\eps))$. This handles the diagonal of $A'_L$, so it remains to bound its off-diagonal part $H_L$.

For $H_L$, we follow the approach of~\cite{MW26}. First, a decoupling bound of Tropp~\cite{Tro08} replaces the second copy of $\bS$ by an independent copy $\bS'$, so that the rows and the columns are sampled independently. We then bound $\|\bS H_L\bS'^{\intercal}\|_2$ by the argument of Rudelson and Vershynin~\cite{RV07} for matrices with sampled columns. Writing $x_i$ for column $i$ of $\bS H_L$, the matrix $(\bS H_L\bS'^{\intercal})(\bS H_L\bS'^{\intercal})^{\intercal}$ is a sum of the rank-one terms $x_ix_i^{\intercal}/p_i$ over the columns $i$ sampled by $\bS'$. We symmetrize this sum by random signs, freeze $\bS'$, and apply a matrix Hoeffding bound to the resulting sum of the matrices $\pm x_ix_i^{\intercal}/p_i$. Such bounds lose a factor logarithmic in the dimension, which is $n$ in general. However, once $\bS'$ is frozen, the sum only involves the $|\bS'|$ sampled columns, so it lies in a subspace of dimension at most $|\bS'|$, and the logarithmic factor is only $\sqrt{\log|\bS'|}$. This gives, roughly speaking (see Lemma~\ref{lem:tropp}),
\[ \E\|\bS H_L\bS^{\intercal}\|_2 \lsim \|H_L\|_2 + \sqrt{\log|\bS'|}\cdot\E\|\bS H_L\bS'^{\intercal}\|_{1\to2},\] where $\|\cdot\|_{1\to 2}$ is the maximum of the column norms. The first term is at most $2L$. Prior analyses lose factors of $n$ in the second term in two ways. First, their logarithmic factor in the prior bound is $\sqrt{\log n}$, which the argument above improves to $\sqrt{\log|\bS'|}$. Second, they bound the norms of all $n$ columns of $\bS H_L$ with a union bound. Using similar ideas, we observe that only the $|\bS'| = O(s)$ columns sampled by $\bS'$ appear in $\bS H_L\bS'^{\intercal}$, so after fixing $\bS'$, a union bound over these columns suffices (Lemma~\ref{lem:submatrix-column-norm}).

The proof of Lemma~\ref{lem:submatrix-column-norm} mirrors the argument above, with scalar sums in place of matrix sums. The squared norm of column $i$ of $\bS H_L\bS'^{\intercal}$ is a sum of independent terms over the rows sampled by $\bS$, with expectation at most $\|A_i\|_2^2/p_i = \|A\|_F^2/s$. After fixing $\bS'$, we symmetrize these sums by random signs, freeze $\bS$, and apply Hoeffding's inequality to each of the $|\bS'|$ columns, so that the union bound again only costs a factor logarithmic in $|\bS'|$ rather than $n$. By the entry bound, every term is a $\Theta(\log(1/\eps))$ factor smaller than the expectation, which is enough to pay for this union bound. Hence the largest column norm is $O(\|A\|_F/\sqrt{s})$, and the second term is $O(\sqrt{\log s}\cdot\|A\|_F/\sqrt{s}) = O(\eps\|A\|_F)$.

\subsubsection{Regularized Sub-Sampling}\label{sec:overview-reg}
In the second stage of the algorithm, we sub-sample the principal sub-matrix $\bS A' \bS^{\intercal}$ in order to further reduce the query complexity of the algorithm. For simplicity, we rescale the sampled sub-matrix so that its largest entry is a constant, by letting
\[ X = \frac{\log(1/\eps)}{\eps\|A\|_F}\cdot\bS A'\bS^{\intercal}, \]
and we write $\wt\bM$ for the algorithm's output $\bM$ rescaled in the same way. Note that $X$ is a symmetric $|\bS|\times|\bS|$ matrix with zero diagonal, every entry satisfies $|X_{ij}| \leq 1$, and every row satisfies $\|X_i\|_2^2 \leq \log(1/\eps)$. We also assume that $|\bS| = O(\log(1/\eps)/\eps^2)$. Our goal is to design a procedure which non-adaptively queries a $q$-fraction of the entries of $X$ and outputs a matrix $\wt\bM$ which satisfies $\|X - \wt\bM\|_2 \leq \log(1/\eps)$ (Lemma~\ref{lem:reg-sub-sample}).

The natural approach is to sample every entry independently with probability $q$ and rescale it by $1/q$. For $i <j$ let $\bxi_{ij} = \bxi_{ji} \sim \Ber(q)$ be i.i.d. random variables and output $\frac1q\,\bxi\circ X$. This estimator is unbiased, and its error $\bZ = X - \frac1q\,\bxi\circ X$ is a symmetric random matrix with independent and centered entries above the diagonal. As a result, one can apply a bound of Bandeira and van Handel~\cite{BvH16} (Corollary~\ref{cor:bvh}), which states that $\E\|\bZ\|_2 \lsim \sigma + \sigma_*\sqrt{\log|\bS|}$, where $\sigma^2 = \max_i\sum_j\E[\bZ_{ij}^2]$ is the largest expected squared norm of a row, and $\sigma_* = \max_{i,j}\|\bZ_{ij}\|_\infty$ is the largest magnitude of an entry. Since $\E[\bZ_{ij}^2] \leq X_{ij}^2/q$ and $|\bZ_{ij}| \leq |X_{ij}|/q \leq 1/q$,
\begin{equation}\label{eq:overview-bvh}
\E\|\bZ\|_2 \lsim \sqrt{\frac{\log(1/\eps)}{q}} + \frac{\sqrt{\log(1/\eps)}}{q}.
\end{equation}
The first term comes from the row bound and is at most $\log(1/\eps)$ as soon as $q \geq 1/\log(1/\eps)$ while the second term comes from the entry bound and is at most $\log(1/\eps)$ when $q \geq 1/\sqrt{\log(1/\eps)}$. Thus the second term bounds the setting of $q$, giving a query complexity of $O(\log^{3/2}(1/\eps)/\eps^4)$. 

This bottleneck is not an artifact of the bound, as the following example shows. The reader may find it helpful to keep it in mind for the rest of the overview. Suppose that every entry of $X$ is $0$ or $1$, so that $X$ is the adjacency matrix of a graph in which every vertex has degree at most $\log(1/\eps)$. Then $\bxi\circ X$ is the adjacency matrix of a random subgraph in which every vertex has expected degree at most $q\log(1/\eps)$, which for our choice of $q$ is only $\poly(\log\log(1/\eps))$,  while there are $|\bS| = \poly(1/\eps)$ vertices. As in the Erd\H{o}s--R\'enyi graph $G(N, d/N)$ with $d \ll \log N$, the largest degree in such a graph is typically much larger than the expected degree $d$. For instance, if $X$ is a disjoint union of cliques of size $\log(1/\eps) + 1$, then with high probability, some vertex keeps $\Omega(\log(1/\eps)/\log\log(1/\eps))$ of its edges, and the corresponding row of $\bZ$ has that many entries of magnitude $1/q - 1$. Since the spectral norm of a matrix is at least the norm of each of its rows, $\|\bZ\|_2 = \Omega(\sqrt{\log(1/\eps)/\log\log(1/\eps)}/q)$, which matches the second term of~\eqref{eq:overview-bvh} up to a $\sqrt{\log\log(1/\eps)}$ factor.

\paragraph{Heavy and Light Entries.} Since the obstruction comes from large entries, \RegSub{} treats the entries of $X$ according to their magnitude. An entry is \emph{heavy} if $|X_{ij}| > c_e\sqrt{q}$, and \emph{light} otherwise, and we write $X = W + R$, where $W$ consists of the heavy entries and $R$ of the light entries. The threshold $\sqrt{q}$ is where the two terms of~\eqref{eq:overview-bvh} balance: a light entry rescaled by $1/q$ has magnitude $O(1/\sqrt{q})$, so for the light entries, $\sigma_*\sqrt{\log|\bS|} = O(\sqrt{\log(1/\eps)/q})$, which is the same as the bound on $\sigma$. Hence uniform sub-sampling of the light entries has error $O(\sqrt{\log(1/\eps)/q})$ (Lemma~\ref{lem:reg-light}), and \RegSub{} keeps every queried light entry.

The heavy entries are the difficult part, and they have the structure of a sparse graph. Every heavy entry has squared magnitude at least $q$, so by the squared row bound, every row has fewer than $\log(1/\eps)/q \leq \log^2(1/\eps)$ heavy entries. Let $G$ be the graph on the rows of $X$ whose edges are the heavy entries, which is fixed since it only depends on $X$, and whose maximum degree is less than $\log^2(1/\eps)$. The queried heavy entries form a random subgraph $\bG_H \subseteq G$, which contains every edge of $G$ independently with probability $q$. Writing $\wh\bW = \bxi\circ W$ for the matrix of the queried heavy entries before rescaling, every row satisfies $\E\|\wh\bW_i\|_2^2 = q\|W_i\|_2^2 \leq q\log(1/\eps)$. In the example above, every non-zero entry is heavy, and $q\log(1/\eps)$ is the expected degree of the random subgraph. In general, we think of $q\log(1/\eps)$ as the expected degree of $\bG_H$, where every edge is weighted by the square of its entry. 
For our choice of $q$, the expected degree is $q\log(1/\eps) = c_q(\log\log(1/\eps))^4$. This is much larger than the logarithm of the maximum degree of $G$ (roughly $\log\log(1/\eps)$) and this gap allows the union bounds over connected sets below to succeed.

\paragraph{Regularization.} The phenomenon in the example is well understood for sparse random graphs. The spectral norm of the centered adjacency matrix of $G(N, d/N)$ with $d \ll \log N$ is dominated by the vertices of unusually high degree. Feige and Ofek~\cite{FO05} showed that once these vertices are removed, the spectral norm becomes $O(\sqrt{d})$, and Le, Levina and Vershynin~\cite{LLV17} showed that other ways of \emph{regularizing} the vertices of high degree, such as reducing the weights of their edges, have the same effect. In our setting, $\wh\bW - qW$ plays the role of the centered adjacency matrix, and after multiplying by $q$, the target error $\log(1/\eps)$ becomes $q\log(1/\eps)$ which matches the expected degree.

\RegSub{} regularizes by \emph{flagging} rows, and keeps a queried heavy entry only if both of its endpoints have not been flagged. That is, if $\bF$ is the set of flagged rows, then
\[ \wt\bM_{ij} = \begin{cases} X_{ij}/q & \text{if } \bxi_{ij} = 1, \text{ and $(i,j)$ is light or } i,j \notin \bF, \\ 0 & \text{otherwise.}\end{cases} \]
In other words, \RegSub{} discards the queried heavy entries in the flagged rows and columns, and keeps every other queried entry. The set $\bF$ only depends on the queried entries, so the algorithm remains non-adaptive. Rows are flagged by two rules.
\begin{itemize}
    \item \textbf{Row rule:} flag every row $i$ whose queried heavy entries have squared norm $\|\wh\bW_i\|_2^2 > c_rq\log(1/\eps)$, which is $c_r$ times the largest possible expectation. This is the analogue of removing the vertices of high degree.
    \item \textbf{Cluster rule:} then, as long as there is a set $U$ of at most $t_0 = c_t\sqrt{\log(1/\eps)/q}$ unflagged rows which is connected in $\bG_H$ and spans at least $4qt_0|U|$ edges of $\bG_H$, flag every row of $U$. A set of at most $t_0$ rows spans at most $qt_0|U|/2$ edges of $\bG_H$ in expectation, so the flagged sets are much denser than expected. (We explain the choice of $t_0$ below.)
\end{itemize}
The cluster rule has no analogue in the $G(N, d/N)$ case, where with high probability, every small set of vertices spans few edges. In our setting, the heavy entries form an arbitrary graph $G$ of bounded degree, which may have dense regions (for instance, it may consist of disjoint cliques), and sampling every edge with probability $q$ does not make these regions sparse. Some small set of rows may then span many more queried heavy entries than expected, and such a set can produce a large eigenvalue even if each of its rows have the expected norm. Indeed, if all of the entries among $r$ rows are queried and have magnitude $a$, then the corresponding $r\times r$ block of $\wt\bM$ has spectral norm about $ra/q$, which is $\sqrt{r}$ times larger than the norm $\sqrt{r}a/q$ of each of its rows. For example, suppose that $X$ consists of disjoint cliques of size $r/q$ whose entries have magnitude $a = \sqrt{q\log(1/\eps)/r}$, so that every row has squared norm $\log(1/\eps)$. When $r \approx \sqrt{\log(1/\eps)/\log\log(1/\eps)}$, with high probability, one of the cliques contains $r$ rows all of whose pairwise entries are queried. Each of these rows has about $2r$ queried heavy entries of squared magnitude $a^2$, so it passes the row rule, yet the $r\times r$ block has spectral norm about $ra/q = \sqrt{r}\cdot\sqrt{\log(1/\eps)/q}$, which is larger than $\log(1/\eps)$ for our choice of $q$.

\paragraph{Three Sources of Error.} Let $\bP$ be the diagonal matrix which projects onto the unflagged rows. Then $\wt\bM = \frac1q\,\bxi\circ R + \frac1q\,\bP\wh\bW\bP$, and the error splits into three terms (see~\eqref{eq:reg-error}),
\[ X - \wt\bM = \underbrace{\Big(R - \frac1q\,\bxi\circ R\Big)}_{\text{light-entry error}} + \underbrace{\big(W - \bP W\bP\big)}_{\text{regularization error}} + \underbrace{\frac1q\,\bP\big(qW - \wh\bW\big)\bP}_{\text{sampling error}}, \]
which we bound in Lemmas~\ref{lem:reg-light},~\ref{lem:reg-bias} and~\ref{lem:reg-sampling}, respectively. The regularization error is the bias which the algorithm introduces by discarding entries: it consists of all heavy entries of $X$ in the flagged rows and columns. The sampling error is the deviation of the queried heavy entries between unflagged rows from their expectation. In both cases, the difficulty is that the regularization $\bP$ depends on $\bxi$: the flags of different rows are correlated, and the entries of $\bP(qW - \wh\bW)\bP$ are not independent. We will analyze both using the following observation.

\paragraph{Union Bounds over Connected Sets.} The analyses will rule out certain bad events which involve a set of $t$ rows, for example a set of rows which spans many more queried heavy entries than expected. The probability of such an event decays exponentially in $t$, at a rate of at least $e^{-\Omega(\sqrt{q\log(1/\eps)})}$ per row, while there are $\binom{|\bS|}{t} = e^{\Theta(t\log(1/\eps))}$ sets of $t$ rows, so a union bound over all of them is hopeless. However, it will suffice to consider sets which are connected in $G$. Since the maximum degree of $G$ is less than $\log^2(1/\eps)$, every row lies in at most $(4\log^2(1/\eps))^{t-1} = e^{O(t\log\log(1/\eps))}$ connected sets of $t$ rows (Fact~\ref{fact:reg-connected}). So a union bound over connected sets costs a factor of $|\bS|$ for the choice of a first row, and only a factor of $e^{O(\log\log(1/\eps))}$ for every additional row. Since $\sqrt{q\log(1/\eps)} = \sqrt{c_q}(\log\log(1/\eps))^2$, the probability decays faster than the number of connected sets grows, and the union bound succeeds once $t$ is large enough for the decay to also pay for the factor $|\bS| = \poly(1/\eps)$, namely, once $\sqrt{q\log(1/\eps)}\cdot t \gtrsim \log(1/\eps)$. Note that the bounded degree of $G$ comes from the squared row bound, and holds only because we restrict our attention to the heavy entries; this is the second reason for the split into heavy and light entries. (The same count shows that the cluster rule can be implemented in $\poly(1/\eps)$ time, by enumerating the connected sets of at most $t_0$ unflagged rows.)

\paragraph{The Regularization Error.} If every row has at most $k$ flagged neighbors in $G$, then a short calculation using the squared row bound gives $\|W - \bP W\bP\|_2 \leq 2\sqrt{k\log(1/\eps)}$ (Claim~\ref{clm:reg-deletion}). So it suffices to show that every row has $k = O(\sqrt{\log(1/\eps)/q})$ flagged neighbors, which gives a regularization error of $O(\log^{3/4}(1/\eps)/q^{1/4}) = O(\log(1/\eps)/(q\log(1/\eps))^{1/4})$. By Chernoff bounds, a given row is flagged by the row rule with probability $e^{-\Omega(q\log(1/\eps))}$, and a given set of $m \leq t_0$ rows is dense enough to be flagged by the cluster rule with probability $e^{-\Omega(qt_0m)} = e^{-\Omega(\sqrt{q\log(1/\eps)})\cdot m}$. The difficulty is that flags are correlated, and we need a bound for all rows simultaneously. Consider a row $v$ with $k$ neighbors which are flagged by the cluster rule (Claim~\ref{clm:reg-cluster}). The sets flagged by the cluster rule are disjoint, connected, dense, and have at most $t_0$ rows. So taking the flagged sets which contain neighbors of $v$ until their total size $T$ reaches $k$, gives a family of disjoint, connected and dense sets near $v$, with $k \leq T \leq k + t_0$. By the bounded degree of $G$, there are only $e^{O(T\log\log(1/\eps))}$ such families, and since the sets of a family are disjoint, they are all dense with probability $e^{-\Omega(\sqrt{q\log(1/\eps)})\cdot T}$. The union bound over all families and over the $|\bS|$ choices of $v$ succeeds once $\sqrt{q\log(1/\eps)}\cdot k \gtrsim \log(1/\eps)$, i.e., for $k = \Theta(\sqrt{\log(1/\eps)/q})$. The row rule is handled similarly (Claim~\ref{clm:reg-row}), and every row has $O(1/q)$ neighbors which are flagged by it.

\paragraph{The Sampling Error.} Let $\bY = \bP(\wh\bW - qW)\bP$, so that the sampling error is $\|\bY\|_2/q$. We show that $\|\bY\|_2 = O((q\log(1/\eps))^{3/4}\log\log(1/\eps))$ (Lemma~\ref{lem:reg-sampling}). Since $\bP$ depends on $\bxi$, the entries of $\bY$ are not independent, and the bound of~\cite{BvH16} does not apply. As in the analysis of sparse random graphs~\cite{FO05}, we instead reduce the spectral norm to the values of cuts, using a converse of the expander mixing lemma due to Bilu and Linial~\cite{BL06}. For disjoint sets $U$ and $V$ of rows, the \emph{value} of the cut $(U,V)$ is $\bY(U,V) = \sum_{i\in U,\,j\in V}\bY_{ij}$. The lemma states that if every cut satisfies $|\bY(U,V)| \leq \alpha\sqrt{|U||V|}$, and every row of $\bY$ has absolute sum at most $\rho$, then $\|\bY\|_2 \lsim \alpha(1 + \log^+(\rho/\alpha))$ (Lemma~\ref{lem:bl}). Since every heavy entry has magnitude at least $\sqrt{q}$, it is at most its square divided by $\sqrt{q}$, so the row rule gives $\rho = O(\sqrt{q}\log(1/\eps))$. We will take $\alpha = \Theta((q\log(1/\eps))^{3/4})$, so that $\log(\rho/\alpha) = O(\log\log(1/\eps))$, and it remains to bound the values of the cuts.

Cuts are convenient for two reasons. First, the value of a fixed cut is a sum, which lets us separate the randomness from the flags. If a cut \emph{survives}, i.e., avoids the flagged rows, then its value $\bY(U,V) = \sum_{i\in U,\,j\in V}(\bxi_{ij} - q)W_{ij}$ is a sum of independent terms, and a cut which contains flagged rows has the same value as the surviving cut obtained by removing them. Second, $\bY$ vanishes outside of the edges of $G$, so a cut which violates the bound can be split along the connected components of $G[U\cup V]$, and one of the pieces violates the bound as well. Hence it suffices to consider surviving cuts which are connected in $G$ (Claim~\ref{clm:reg-reduction}), and the counting above applies to them. We handle the cuts according to their size $t = |U| + |V|$, with the large cuts first.

\paragraph{Large Cuts.} Fix a connected cut $(U,V)$ with $|U| \leq |V|$. The terms $(\bxi_{ij} - q)W_{ij}$ of its value have total variance at most $q\sum_{i\in U}\|W_i\|_2^2 \leq q|U|\log(1/\eps)$, so if all of the terms were small, Bernstein's inequality would show that $|\bY(U,V)| > \alpha\sqrt{|U||V|}$ with probability at most
\[ \exp\Big(-\Omega\Big(\frac{\alpha^2|U||V|}{q|U|\log(1/\eps)}\Big)\Big) = \exp\Big(-\Omega\big(\sqrt{q\log(1/\eps)}\cdot|V|\big)\Big) \leq \exp\Big(-\Omega\big(\sqrt{q\log(1/\eps)}\cdot t\big)\Big). \]
However, the entries of $W$ may have magnitude up to $1$, which weakens Bernstein's inequality for unbalanced cuts. We therefore split the value of the cut at the threshold $\beta = (q\log(1/\eps))^{1/4}\sqrt{|U||V|}/t$, which is the largest magnitude of the terms for which Bernstein's inequality still gives the tail above (Claim~\ref{clm:reg-large}). The entries larger than $\beta$ are handled deterministically by the row rule (Claim~\ref{clm:reg-large-entries}). Each of them is at most its square divided by $\beta$, and the squares in the rows of $U$ sum to $O(q|U|\log(1/\eps))$, both for the queried entries and in expectation. So these entries contribute $O(q|U|\log(1/\eps)/\beta) = O(\alpha\sqrt{|U||V|})$, using $|U| \leq |V|$. The union bound over the $|\bS|\,e^{O(t\log\log(1/\eps))}$ connected cuts of size $t$ then succeeds when $\sqrt{q\log(1/\eps)}\cdot t \gtrsim \log(1/\eps)$, which is the case when $t > t_0 = c_t\sqrt{\log(1/\eps)/q}$. Importantly, this argument never conditions on which rows are flagged: the bad event for a fixed cut only concerns a fixed sum of independent terms, so we take the union bound over all large connected cuts, whether or not they survive.

\paragraph{Small Cuts.} For cuts of size $t \leq t_0$, the tail $e^{-\Omega(\sqrt{q\log(1/\eps)}\cdot t)}$ cannot pay for the factor of $|\bS|$ in the union bound, and indeed, the dense clusters in the example above are small cuts which violate the bound. Small cuts are exactly where the cluster rule is needed, and they are handled deterministically (Claim~\ref{clm:reg-small}). Let $(U,V)$ be a surviving cut of size at most $t_0$. The connected components of $\bG_H[U\cup V]$ are connected sets of at most $t_0$ unflagged rows, and since the cluster rule did not flag them, every component $J$ spans fewer than $4qt_0|J|$ queried heavy entries. Hence the cut contains $O(qt_0|V|) = O(\sqrt{q\log(1/\eps)}\cdot|V|)$ queried heavy entries, and by the row rule, their squares sum to $O(q|U|\log(1/\eps))$. By Cauchy--Schwarz, the queried heavy entries of the cut sum to at most
\[ \sqrt{O\big(\sqrt{q\log(1/\eps)}\cdot|V|\big)\cdot O\big(q|U|\log(1/\eps)\big)} = O\big((q\log(1/\eps))^{3/4}\big)\cdot\sqrt{|U||V|}, \]
and the expectation $q\sum_{i\in U,\,j\in V}|W_{ij}| \leq q|U||V| \leq qt_0\sqrt{|U||V|}$ is bounded similarly.

The two regimes explain the exponent $3/4$. The cluster rule must consider sets of up to $t_0 \approx \sqrt{\log(1/\eps)/q}$ rows, the size below which the union bound fails, and such a set may span $qt_0 = \Theta(\sqrt{q\log(1/\eps)})$ queried heavy entries per row in expectation. So the cluster rule can only guarantee $O(\sqrt{q\log(1/\eps)})$ queried heavy entries per row in a surviving small cut, which Cauchy--Schwarz turns into $\alpha = O((q\log(1/\eps))^{3/4})$. A smaller $\alpha$ would weaken the tail bound for large cuts, so the union bound would require a larger $t_0$, which in turn would weaken the guarantee of the cluster rule.

Combining the three bounds,
\[ \|X - \wt\bM\|_2 \lsim \sqrt{\frac{\log(1/\eps)}{q}} + \frac{\log(1/\eps)}{(q\log(1/\eps))^{1/4}} + \frac{\log(1/\eps)\cdot\log\log(1/\eps)}{(q\log(1/\eps))^{1/4}}, \]
which is at most $\log(1/\eps)$ when $q\log(1/\eps) = c_q(\log\log(1/\eps))^4$ for a sufficiently large constant $c_q$. The $\poly(\log\log(1/\eps))$ factor in $q$ is needed in two places: the union bounds over connected sets require that $\sqrt{q\log(1/\eps)}$ be much larger than $\log\log(1/\eps)$, and the last term, which combines the loss of $(q\log(1/\eps))^{1/4}$ in the bound on the cuts with the logarithmic factor of Lemma~\ref{lem:bl}, requires that $(q\log(1/\eps))^{1/4}$ be much larger than $\log\log(1/\eps)$.

\paragraph{Lower Bounds.} Both lower bounds proceed via a coupon-collector style argument.
A collector who receives uniformly random coupons of $k$ types needs $\Theta(k \log k)$ samples to see every type; more generally, if each draw shows any given unseen type with probability at most $\alpha$, then about $\ln(k)/\alpha$ draws are necessary.
We show that estimating the spectrum requires collecting $k = \Theta(1/\eps^2)$ coupons, one for each block of a hidden block-diagonal matrix, where every new row\slash column lies in a specific block with probability roughly $1/k$ for Theorem~\ref{thm:sample-lb}, and every query in a specific block with probability roughly $1/k^2$ for Theorem~\ref{thm:query-lb}.
The hard instance is the following distribution of random matrices:
\begin{itemize}
    \item $\bA$ is block diagonal with $k$ blocks of size $m \times m$, where the off-diagonal entries of the $\ell$-th block are a uniformly random sign $\bb_\ell$ and its diagonal is zero, and the rows and columns of $\bA$ are permuted uniformly at random.
    \item Every row has the same norm, so the row norms reveal nothing, and the $\ell$-th block contributes an eigenvalue $\bb_\ell (m-1)$, while all other eigenvalues are $\pm 1$.
\end{itemize}
Since $\eps\|\bA\|_F \leq m/4$, a correct output determines the number of positive blocks. If the algorithm never queries an entry of block $\ell$, then flipping $\bb_\ell$ would cause the algorithm to fail; thus, any algorithm which succeeds with probability $2/3$ must find every block with probability at least $1/3$ (Lemma~\ref{lem:query-find-all}). Importantly, the algorithm is unaware of the random permutation, so a newly sampled row\slash column lies in any given block with probability about $1/k$, and a query finds a given block only if both its row and its column lie in it, which happens with probability about $1/k^2$.
We then plug this probability into a coupon collector argument (Lemma~\ref{lem:coupon}), which states that if the probability of finding a new block at each step (query/sample) is $\alpha$, then $\Omega(\log k/\alpha)$ total steps are needed to recover the signs of all blocks.

For queries, one more difficulty arises: since every block has exactly $m$ rows, queries answered with $0$ also carry information, and a row which has been ruled out of all but $u$ blocks finds a given unknown block with probability about $1/(uk) \gg 1/k^2$. We handle this by revealing the block of any row which has taken part in $k/2$ queries answered with $0$, which can only help the algorithm. Every other row is then still spread out over at least $k/2$ unseen blocks (Lemma~\ref{lem:hbp-spread}), so a query finds a given unknown block with probability $O(1/k^2)$. On the other hand, a reveal does so with probability $O(1/k)$, but there are few of them (at most $O(q/k)$), bounding their contribution (Lemma~\ref{lem:hbp-step}).

\subsection{Open Questions}\label{sec:open}

Theorems~\ref{thm:upper-informal} and~\ref{thm:lower-informal} are stated in terms of a constant probability of success. It's possible to boost this to a $1-\delta$ success probability by running the algorithm $O(\log(1/\delta))$ times independently and outputting the coordinate-wise median of the estimates.
However this incurs a multiplicative $\log(1/\delta)$ factor in the sample and query complexity, giving a sample complexity of $O(\log(1/\eps)\log(1/\delta)/\eps^2)$ and a query complexity of $O(\log(1/\eps)\log(1/\delta)/\eps^4)$ respectively (ignoring $\polylog \log$ factors). It remains open if this dependence can be tightened to achieve 
a sample complexity of $O((\log(1/\eps)+\log(1/\delta))/\eps^2)$ and a query complexity of $O((\log(1/\eps)+\log(1/\delta))/\eps^4)$ respectively or if the lower bounds can be strengthened to show that the multiplicative $\log(1/\eps)$ guarantee is needed. 

In the bounded-entry model, where $A \in [-1,1 ]^{n \times n}$ and we seek an $\eps n$ additive approximation to the spectrum,  Remark~\ref{rem:bounded-entry} suggests an algorithm which estimates every eigenvalue of $A$ up to $\eps n$ with constant probability, using a sample complexity of $O(\log(1/\eps)/\eps^2)$ and a query complexity of $O(\log(1/\eps)/\eps^4)$.
However, our lower bounds do not apply in this model, since the error $\eps n$ allowed there is much larger than $\eps\|A\|_F$ for the hard instance of Section~\ref{sec:lb}. It remains open if we can prove matching bounds in this model.

\subsection{AI Acknowledgements}
The authors used AI tools (Astra, Gemini, Opus) to assist with developing certain results, searching the literature, as well as with drafting and revising the manuscript. Specifically, interactions with Gemini 4 in the Stellar Colosseum harness \cite{lw26} as well as discussion with Astra were used in developing and proving the regularization procedure (Lemma~\ref{lem:reg-sub-sample}). The authors subsequently revised and simplified the proof, which appears in Section~\ref{sec:reg}. Additionally, Claude Opus suggested various simplifications to certain arguments in the manuscript, for instance with the specific formulation of Lemma \ref{lem:coupon} or the proof of Claim~\ref{clm:event-4}. 
The authors have verified the arguments in this paper and take full responsibility for its results, proofs, references and exposition.

\section{Preliminaries}
We start by outlining some standard definitions that we refer to throughout the analysis.
Throughout, $c$ and $c_q$ denote the constants in the parameters $s$ and $q$ of Algorithm~\ref{fig:alg}, which we take to be sufficiently large. We use $C$ for an absolute constant whose value may differ between statements, and write $f \lsim g$ if $f \leq Cg$ for an absolute constant $C$. We name other constants, such as $c_1$, $c_2$, $c_3$ and $C_0$, only when a later statement refers to them. Throughout, $\log$ denotes the natural logarithm unless a base is specified.

\begin{definition}[Subspace Embedding]
For any $\eps \in (0,1)$ and an $n \times d$ matrix $X$, we say that a $t \times n$ matrix $T$ is an $\eps$-distortion subspace embedding of $X$ if for all $v \in \R^d$,
\[ \left| \| X v \|_2^2 - \| T X v \|_2^2 \right| \leq \eps \| X v\|_2^2. \]
\end{definition}
In order to construct these subspace embeddings in the row-sampling model, it suffices to sample each row with probability at least proportional to its leverage score, which we define below:

\begin{definition}[Leverage Scores]\label{def:lev-scores}
For an $n\times d$ matrix $X$, the leverage score for row $i$ of $X$ is $\tau_i = e_i^{\intercal} X (X^{\intercal} X)^{\dagger} X^{\intercal} e_i$, where $(X^{\intercal} X)^{\dagger}$ denotes the Moore-Penrose pseudo-inverse of $X^{\intercal} X$, and we will make use of the following equivalent characterization,
\[ \tau_i = \max_{\substack{v \in \R^d \\ Xv \neq 0}} \frac{(Xv)_i^2}{\| Xv\|_2^2}. \]
\end{definition}

Now we outline the sampling process we use to construct the subspace embeddings. Let a row-sampling matrix $\bS$ be generated as follows: For each $i \in [n]$ sample $\bdelta_i \sim \Ber(p_i)$ for some probability $p_i \leq 1$, and if $\bdelta_i = 1$ add the row $e_i^{\intercal}/\sqrt{p_i}$, which is the $i$-th basis vector $e_i$ transposed and rescaled by $1/\sqrt{p_i}$. Equivalently, $\bS$ can be viewed as the $n \times n$ diagonal matrix with $\bS_{ii} = \bdelta_i/\sqrt{p_i}$, whose non-zero rows are exactly the rows above. Matrices such as $\bS A \bS^{\intercal}$ and $A\bS^{\intercal}$ then change only by zero rows and columns, which affects neither their non-zero eigenvalues nor their column norms. We use the two views interchangeably, and also write $\bS$ for the set of sampled indices $\{i : \bdelta_i = 1\}$, so that $|\bS|$ is the number of sampled rows and $\bS \in \R^{|\bS| \times n}$ in the first view. The following Theorem from~\cite{SW25} specifies the probabilities $p_i$ necessary in order for $\bS$ to be a subspace embedding.

\begin{theorem}[Theorem 3.4 in~\cite{SW25}]\label{thm:sampling-subspace}
For any $n\times d$ matrix $X$, any $\eps,\delta \in (0,1)$, and probabilities $p_1,\dots,p_n \in [0,1]$ which satisfy for all $i \in [n]$, $p_i \geq \min(C\tau_i \log(2d/\delta) / \eps^2, 1)$ for a sufficiently large universal constant $C$, a draw of $\bS$ is an $\eps$-distortion subspace embedding of $X$ with probability at least $1-\delta$.
\end{theorem}

Lastly, we introduce some basic linear algebraic definitions. In this paper, we generally order the eigenvalues of a matrix $A$ by $\lambda_1(A) \geq \lambda_2(A) \geq \dots \geq \lambda_n(A)$ and also use $\lambda_{\max}(A) = \lambda_1(A)$. We use the following notation to decompose a symmetric matrix $A \in \R^{n \times n}$.
\begin{definition}[Spectral Decomposition]\label{def:spectral-decomp}
We express $A = U \Lambda U^{\intercal}$ as its eigen-decomposition.
\begin{itemize}
\item $U$ is an orthogonal matrix whose columns are eigenvectors of $A$. 
\item $\Lambda$ is an $n\times n$ diagonal matrix of eigenvalues.
\end{itemize}
Now given a parameter $\lambda$, decompose $A = A_{H} + A_{L}$, where $A_{H} = U_{H} \Lambda_{H} U_{H}^{\intercal}$ and $A_{L} = U_L \Lambda_{L} U_{L}^{\intercal}$.
\begin{itemize}
\item The matrix $U_{H}$ has columns given by the subset of eigenvectors from $U$ whose corresponding eigenvalue has magnitude at least $\lambda$.
\item The matrix $U_L$ has columns given by the subset of eigenvectors from $U$ whose corresponding eigenvalue has magnitude smaller than $\lambda$.
\item The matrices $\Lambda_H$ and $\Lambda_L$ are the square diagonal matrices of the corresponding eigenvalues.
\end{itemize}
\end{definition}
We refer to the eigenvalues of $A$ of magnitude at least $\lambda$, which are those of $A_H$, as its \emph{outer} eigenvalues, and to the remaining eigenvalues, which are those of $A_L$, as its \emph{middle} eigenvalues.
Throughout the paper, some other notation may be used such as $A_P$ and $A_N$ to denote the decomposition of $A$ in the same manner as $A_H$ and $A_L$, but corresponding to the positive and negative eigenvalues rather than the eigenvalues larger and smaller than $\lambda$.

\section{$\ell_2^2$-Sampling Algorithm for Eigenvalue Approximation}
\begin{theorem}\label{thm:main-general} There exists an algorithm which receives query access to a symmetric matrix $A \in \R^{n \times n}$, an accuracy parameter $\eps \in (0,1/2)$, and the squared row norms $\|A_1\|_2^2,\dots,\|A_n\|_2^2$ of $A$, and returns $n$ scalars $\hat{\blambda}_1,\dots, \hat{\blambda}_n \in \R$ such that:
\begin{itemize}
    \item The algorithm always queries at most $\tilde{O}(\log(1/\eps))/\eps^4$ entries of $A$, all of which lie in an $O(\frac{\log(1/\eps)}{\eps^2}) \times O(\frac{\log(1/\eps)}{\eps^2})$ sized principal sub-matrix of $A$.
    \item The estimated eigenvalues satisfy \[\Prx_{\Alg}\left[\forall i \in [n] : \vert \hat{\blambda}_i -\lambda_i \vert \leq \eps \|A\|_F\right] \geq \frac{2}{3}.\]
\end{itemize}
\end{theorem}

In Algorithm~\ref{fig:alg} and its analysis, we assume that $\eps \leq \eps_0$ for a sufficiently small absolute constant $\eps_0 > 0$, chosen after the constants $c$ and $c_q$ of Algorithm~\ref{fig:alg} and its subroutine. This does not restrict Theorem~\ref{thm:main-general}, as the algorithm can be run with an accuracy parameter of at most $\eps_0$, which changes the accuracy and sample/query complexity by some constant factors.
We also assume that each row of $A$ has non-zero norm; otherwise, we can remove the corresponding row/column from $A$. Furthermore, if $\|A\|_F=0$, the algorithm can immediately return $n$ zeros.
\begin{figure}[p]
\begin{framed}
\textbf{Algorithm~\ref*{fig:alg}} Given query access to a symmetric matrix $A \in \R^{n \times n}$ satisfying Definition~\ref{def:bounded-row-assumption}, a list of the squared row norms $\|A_1\|_2^2,\dots,\|A_n\|_2^2$ of $A$, and accuracy parameter $\eps \in (0,\eps_0]$. The algorithm proceeds as follows with 
\[ s = \left\lceil \frac{c \log(1/\eps)}{\eps^2} \right\rceil, \]
where $c$ is a sufficiently large absolute constant and $s$ is the expected number of sampled rows.\begin{itemize}
    \item Let $\mathcal{S}$ be a row-sampling distribution where draws of a
    matrix $\bS\sim\mathcal{S}$ include each row $i$ independently with probability $p_i = \frac{s\|A_i\|_2^2}{\|A\|_F^2}$, and each sampled row is rescaled by $1/\sqrt{p_{i}}$. Let $|\bS|$ denote the number of sampled rows.
    \item Implicitly form the matrix $A' \in \R^{n \times n}$ by 
    \begin{align}\label{eq:zeroing-condition} A'_{i,j} = \begin{cases}
        A_{i,j} & i \neq j \text{ and } |A_{i,j}| < \frac{2\|A_i\|_2\|A_j\|_2}{\eps\|A\|_F}\\
        0 & \text{o.w.}
    \end{cases}\end{align}
    Note that $A'$ has zero diagonal.

    \item Run the subroutine \RegSub{} on $\bS A'\bS^{\intercal} \in \R^{|\bS| \times |\bS|}$, and let $\bM \in \R^{|\bS| \times |\bS|}$ be the matrix it returns.
    \item Return the $|\bS|$ eigenvalues of $\bM$ (and $n-|\bS|$ zeros).
\end{itemize}
\end{framed}
\begin{framed}
\textbf{SubRoutine:} \RegSub{} The regularized subsampling step proceeds with
\[ q = \frac{c_q(\log\log(1/\eps))^4}{\log(1/\eps)}, \qquad t_0 = c_t\sqrt{\frac{\log(1/\eps)}{q}}, \]
where $c_e, c_r, c_t$ and then $c_q$ are sufficiently large constants. Here $q$ is the rate at which the subroutine sub-samples the entries of $\bS A'\bS^{\intercal}$, and $t_0$ is the largest size of a set which the cluster rule inspects.
\begin{itemize}
    \item Sample $\bxi_{ij} = \bxi_{ji} \sim \Ber(q)$ independently for each $i < j$, and query the entries $(\bS A'\bS^{\intercal})_{ij}$ with $\bxi_{ij} = 1$. Call a queried entry \emph{heavy} if $|(\bS A'\bS^{\intercal})_{ij}| > c_e\sqrt{q}\,\eps\|A\|_F/\log(1/\eps)$, and \emph{light} otherwise. Let $\bG_H$ be the graph on the sampled rows whose edges are the heavy entries.
    \item Compute a set $\bF$ of flagged rows as follows.
    \begin{itemize}
        \item Flag every row $i$ with $\sum_{j : (i,j) \text{ heavy}} (\bS A'\bS^{\intercal})_{ij}^2 > c_r\,q\,\eps^2\|A\|_F^2/\log(1/\eps)$.
        \item While there is a set $U$ of unflagged rows with $|U| \leq t_0$ such that $\bG_H[U]$ is connected and has at least $4q\,t_0|U|$ edges, flag every row in $U$.
    \end{itemize}
    \item Return the matrix $\bM \in \R^{|\bS| \times |\bS|}$ given by
        \begin{align}\label{eq:sparsified-matrix} \bM_{i,j} = \begin{cases}
        (\bS A'\bS^{\intercal})_{i,j}/q & \bxi_{i,j}=1, \text{ and } (i,j) \text{ is light or } i,j \notin \bF \\
        0 &  o.w.
    \end{cases}\end{align}
\end{itemize}
\end{framed}
\caption{Spectral Estimation Algorithm for Bounded Row-Norm Matrices \label{fig:alg}}
\end{figure}

\paragraph{Bounded Row Norm Assumption} Following the approach of~\cite{SW25}, rather than directly analyzing the algorithm of Theorem~\ref{thm:main-general}, we instead analyze an algorithm which assumes that the matrix $A$ satisfies the following property:
\begin{definition}[Bounded Row-Norm Property]\label{def:bounded-row-assumption} Given a symmetric matrix $A \in \R^{n \times n}$ and parameter $\eps \in (0,1)$, we say that $A$ has bounded row-norms if the following property holds:
 \begin{align} \forall i \in [n], \quad  \frac{s\|A_i\|_2^2}{\|A\|_F^2} \leq 1, \label{eq:bounded-row-assumption}
\end{align} 
where $s = \lceil \frac{c \log(1/\eps)}{\eps^2} \rceil$ and $c$ is the constant of Algorithm~\ref{fig:alg}.
\end{definition}
The property depends only on the squared row norms, so an algorithm which receives them can check it without querying $A$. It ensures that the sampling probabilities $p_i$ of Algorithm~\ref{fig:alg} are at most $1$, and that the diagonal entries of $A$, which the zeroing step of Algorithm~\ref{fig:alg} removes, are small (Lemma~\ref{lem:spectrum-A'}).
In Section \ref{sec:proof-main}, we prove the following theorem, which, assuming that the matrix $A$ satisfies Definition \ref{def:bounded-row-assumption}, shows the existence of an algorithm which finds an $O(\eps \|A\|_F)$ approximation to the spectrum of $A$ by querying an $O(\log(1/\eps)/\eps^2)$ by $O(\log(1/\eps)/\eps^2)$ sized principal sub-matrix.
\begin{theorem}[Algorithm assuming Definition \ref{def:bounded-row-assumption}]\label{thm:main} There exists an algorithm which receives an accuracy parameter $\eps \in (0,\eps_0]$, query access to a symmetric matrix $A \in \R^{n \times n}$ which satisfies Definition~\ref{def:bounded-row-assumption}, and the squared row norms $\|A_1\|_2^2,\dots,\|A_n\|_2^2$ of $A$, and returns $n$ scalars $\hat{\blambda}_1,\dots, \hat{\blambda}_n \in \R$ such that:
\begin{itemize}
    \item The algorithm always queries at most $\tilde{O}(\log(1/\eps))/\eps^4$ entries of $A$, all of which lie in an $O(\frac{\log(1/\eps)}{\eps^2}) \times O(\frac{\log(1/\eps)}{\eps^2})$ sized principal sub-matrix of $A$.
    \item The estimated eigenvalues satisfy \[\Prx_{\Alg}\left[\forall i \in [n] : \vert \hat{\blambda}_i -\lambda_i \vert \leq O(\eps) \|A\|_F\right] \geq \frac{2}{3}.\]
\end{itemize}
\end{theorem}

The algorithm of Theorem \ref{thm:main} is described in Figure~\ref{fig:alg}, together with its subroutine \RegSub{}. Since $\|A\|_F^2 = \sum_i \|A_i\|_2^2$, \RegSub{} can compute its thresholds without querying $A$. It only queries the entries with $\bxi_{ij} = 1$, and computes $\bF$ from these entries only, so its queries are non-adaptive, and its output $\bM$ is symmetric. The set $\bF$ may depend on the order in which the cluster rule finds the sets $U$, and Lemma~\ref{lem:reg-sub-sample} holds for any order: its proof only uses that the sets flagged by the cluster rule are disjoint, and that no set of unflagged rows satisfies the condition of the rule when the algorithm ends. \RegSub{} never queries the diagonal of $\bS A'\bS^{\intercal}$, which is zero since $A'$ has zero diagonal by definition~(\ref{eq:zeroing-condition}). \RegSub{} also runs in time $\poly(1/\eps)$. Each heavy entry contributes more than $c_e^2q\eps^2\|A\|_F^2/\log^2(1/\eps)$ to the sum in the row rule, so every row which is not flagged by the row rule has fewer than $d_{\max} = (c_r/c_e^2)\log(1/\eps)$ neighbors in $\bG_H$. By Fact~\ref{fact:reg-connected}, every row therefore lies in at most $t_0(4d_{\max})^{t_0}$ sets of at most $t_0$ such rows which are connected in $\bG_H$, and the cluster rule can be implemented by enumerating them. Since $t_0\log(4d_{\max}) = O(\sqrt{\log(1/\eps)/q}\,\log\log(1/\eps)) = O(\log(1/\eps)/\log\log(1/\eps))$, this enumeration takes time $\poly(1/\eps)$.

We prove Theorem~\ref{thm:main} in Section~\ref{sec:proof-main} by combining two results: a bound on the sampled principal sub-matrix (Lemma~\ref{lem:submatrix}), which we prove in Section~\ref{sec:submatrix}, and a bound on \RegSub{} (Lemma~\ref{lem:reg-sub-sample}), which we prove in Section~\ref{sec:reg}. So that the query bound always holds, in the proof of Theorem~\ref{thm:main} the algorithm also returns $n$ zeros without querying $A$ in the unlikely event that it would sample too many rows or query too many entries. In Section~\ref{sec:reduction}, we extend Theorem~\ref{thm:main} to all symmetric matrices.

\subsection{Proof of Theorem~\ref{thm:main} assuming Lemmas~\ref{lem:submatrix} and~\ref{lem:reg-sub-sample}}\label{sec:proof-main}

The analysis of Algorithm~\ref{fig:alg} splits into two parts, one for each source of randomness. The first part depends only on $\bS$. It shows that the sampled principal sub-matrix $\bS A'\bS^{\intercal}$ approximates the spectrum of $A$, and that its entries and rows are small, which is what \RegSub{} needs. We prove it in Section~\ref{sec:submatrix}.

\begin{lemma}[Sampled Principal Sub-Matrix]\label{lem:submatrix}
Let $A \in \R^{n \times n}$ be a symmetric matrix which satisfies Definition~\ref{def:bounded-row-assumption} for $\eps \in (0,\eps_0]$, and let $\bS$ and $A'$ be as in Algorithm~\ref{fig:alg}. If $c$ is a sufficiently large constant, then with probability at least $0.8$ over $\bS$, the following hold.
\begin{itemize}
    \item The number of sampled rows is $|\bS| \leq c_3 s$, where $c_3 = 20$.
    \item The matrix $\bS A'\bS^{\intercal}$ has zero diagonal, and its entries and squared row norms satisfy
    \[ \max_{i,j}|(\bS A'\bS^{\intercal})_{ij}| \leq \frac{2\eps\|A\|_F}{c\log(1/\eps)} \qquad\text{and}\qquad \max_i \sum_{j} (\bS A'\bS^{\intercal})_{ij}^2 \leq \frac{1000\,\eps^2\|A\|_F^2}{c\log(1/\eps)}. \]
    \item The spectrum of $\bS A'\bS^{\intercal}$, padded with $n - |\bS|$ zeros and sorted, satisfies
    \[ |\lambda_i(\bS A'\bS^{\intercal}) - \lambda_i(A)| \leq O(\eps)\|A\|_F \qquad \text{for all } i \in [n]. \]
\end{itemize}
\end{lemma}

Computing the eigenvalues of $\bS A'\bS^{\intercal}$ by reading all of its entries gives a sample complexity that matches the lower bound of Theorem~\ref{thm:sample-lb}, but takes $O(\log^2(1/\eps)/\eps^4)$ queries, which does not match the lower bound of Theorem~\ref{thm:query-lb}.
The second part of the analysis depends only on the sub-sampling $\bxi$ of \RegSub{}, and only uses the conclusions of Lemma~\ref{lem:submatrix}. We prove it in Section~\ref{sec:reg}. 
\begin{restatable}[Regularized Sub-Sampling]{lemma}{regsubsample}\label{lem:reg-sub-sample}
Let $A$, $\eps$, $\bS$ and $A'$ be as in Lemma~\ref{lem:submatrix}, fix $\bS$ such that the conclusions of Lemma~\ref{lem:submatrix} hold, and let $\bM$ be the output of \RegSub{}. If $c_q$ is a sufficiently large constant, then with probability at least $0.97$ over $\bxi$,
\[ \|\bS A'\bS^{\intercal} - \bM\|_2 \leq \eps\|A\|_F. \]
The algorithm queries $\sum_{i<j}\bxi_{ij}$ entries of $\bS A'\bS^{\intercal}$, which is $q|\bS|^2/2$ in expectation.
\end{restatable}
Besides the bounds on the entries and row norms of $\bS A'\bS^{\intercal}$, the proof of Lemma~\ref{lem:reg-sub-sample} uses that $|\bS| \leq c_3s$, so that $\log|\bS| = O(\log(1/\eps))$. This lets it afford union bounds over the $|\bS|$ rows of $\bS A'\bS^{\intercal}$, in particular over the starting rows of connected sets of more than $t_0$ rows, and it also controls the $\sqrt{\log|\bS|}$ factor in the bound on the light entries.

\begin{proof}[Proof of Theorem~\ref{thm:main} assuming Lemmas~\ref{lem:submatrix} and~\ref{lem:reg-sub-sample}]
Fix $\bS$ such that the conclusions of Lemma~\ref{lem:submatrix} hold, which happens with probability at least $0.8$. By Lemma~\ref{lem:reg-sub-sample}, with probability at least $0.97$ over $\bxi$, we have $\|\bS A'\bS^{\intercal} - \bM\|_2 \leq \eps\|A\|_F$.

The algorithm returns the eigenvalues of $\bM$ padded with $n - |\bS|$ zeros. Padding $\bS A'\bS^{\intercal}$ and $\bM$ with the same zero block does not change the spectral norm of their difference, so by Weyl's inequality~\cite{W12}, $|\lambda_i(\bM) - \lambda_i(\bS A'\bS^{\intercal})| \leq \eps\|A\|_F$ for all $i \in [n]$. Together with Lemma~\ref{lem:submatrix}, the estimates satisfy $|\hat{\blambda}_i - \lambda_i(A)| \leq O(\eps)\|A\|_F$ for all $i \in [n]$.

Since $\bS A'\bS^{\intercal}$ has zero diagonal, the only queries the algorithm makes to $A$ are the entries of $\bS A\bS^{\intercal}$ with $\bxi_{ij} = 1$; the flagged set $\bF$ is computed from these entries only. By Lemma~\ref{lem:reg-sub-sample} and $|\bS| \leq c_3s$, the expected number of queried entries is at most $qc_3^2s^2/2$, which is $\tilde{O}(\log(1/\eps))/\eps^4$, so by Markov's inequality, it is at most $Q = 50qc_3^2s^2$ with probability at least $0.99$. Both $\bS$ and $\bxi$ are drawn before any entry is queried, so the algorithm knows $|\bS|$ and the number of entries it will query before making any queries. If $|\bS| > c_3s$, or if it would query more than $Q$ entries, the algorithm returns $n$ zeros without querying $A$. Hence the algorithm always queries at most $Q = \tilde{O}(\log(1/\eps))/\eps^4$ entries of $A$, all of which lie in the principal sub-matrix indexed by the at most $c_3s = O(\log(1/\eps)/\eps^2)$ sampled rows.

The conclusions of Lemma~\ref{lem:submatrix} fail with probability at most $0.2$, the error bound of Lemma~\ref{lem:reg-sub-sample} with probability at most $0.03$, and the bound $Q$ on the number of queries with probability at most $0.01$. Otherwise, the algorithm does not return $n$ zeros, and its estimates satisfy the error bound above. The total failure probability is at most $0.24 \leq 1/3$.
\end{proof}

\subsection{Proof of Theorem~\ref{thm:main-general}: Reduction to Bounded Row Norms}\label{sec:reduction}

In order to extend Theorem \ref{thm:main} to all symmetric matrices, we show that for a given matrix $A$ and accuracy parameter $\eps > 0$, there exists a way to provide query access to a new matrix $\hat{A}$, including its squared row norms, such that $\hat{A}$ satisfies Definition \ref{def:bounded-row-assumption}.
In Figure \ref{fig:row-norm-reduction}, we describe the construction of $\hat{A} = VAV^{\intercal}$, which is taken from the proof of Theorem 7.8 in~\cite{SW25}.  We first prove some important properties of the matrix constructed by Algorithm \ref{fig:row-norm-reduction} and prove Theorem \ref{thm:main-general} assuming Theorem \ref{thm:main}.

\begin{figure}[ht]
\begin{framed}
\textbf{Algorithm~\ref*{fig:row-norm-reduction}}
Given query access to a symmetric matrix $A \in \R^{n \times n}$, a list of squared row norms $\|A_1\|_2^2,\dots,\|A_n\|_2^2$ of $A$, and parameter $\eps \in (0,\eps_0]$. The algorithm proceeds as follows with $s = \lceil \frac{c \log(1/\eps)}{\eps^2} \rceil$ for the constant $c$ of Algorithm~\ref{fig:alg}.
\begin{itemize}
    \item Use query access to $A$ to provide query access to the matrix $VAV^{\intercal} \in \R^{sn \times sn}$ where the matrix $V \in \R^{sn \times n}$ is given by stacking $s$ copies of $I_n$ vertically and rescaling by $1/\sqrt{s}$.
    \item Compute the squared row norms of $VAV^{\intercal}$, which are $\|(VAV^{\intercal})_l\|_2^2 = \|A_i\|_2^2/s$ for $l \in [sn]$ and $i \equiv l \pmod n$.
    \item Run Algorithm~\ref{fig:alg} given as input the matrix $VAV^{\intercal}$, a list of its row norms, and accuracy parameter $\eps$, then output the $n$ largest magnitude values it returns.
\end{itemize}
\end{framed}
    \caption{Reduction to Bounded Row-Norm Matrices\label{fig:row-norm-reduction}}
\end{figure}

\begin{claim}\label{clm:reduc-row-norms} Given a symmetric matrix $A \in \R^{n \times n}$ and accuracy parameter $\eps \in (0,1)$, the matrix  $VAV^{\intercal} \in \R^{sn \times sn}$ defined by Algorithm \ref{fig:row-norm-reduction} satisfies \[\quad \forall l \in [sn], \ \|(VAV^{\intercal})_l\|_2^2 = \frac{\|A_i\|_2^2}{s} \quad \text{and} \quad \frac{s \cdot \|(VAV^{\intercal})_l\|_2^2}{ \|VAV^{\intercal}\|_F^2} \leq 1,\] where $i \equiv l \pmod n$ and $s = \lceil c\log(1/\eps)/\eps^2 \rceil$ is as in Algorithm~\ref{fig:row-norm-reduction}.\end{claim}
\begin{proof}
Observe that the matrix $VAV^{\intercal}$ is an $sn\times sn$ block matrix containing $s^2$ copies of $A$. Each row of $VAV^{\intercal}$ contains $s$ copies of a row in $A$ rescaled by $1/s$. Then for $l \in [sn]$, the squared norm of the $l$-th row of $VAV^{\intercal}$ is given by \[\|(VAV^{\intercal})_{l}\|_2^2 = \sum_{k=1}^s \sum_{j=1}^n \left ( \frac{A_{i,j}}{s} \right )^2 = \frac{\|A_i\|_2^2}{s}\] where $i \equiv l \pmod n$. There are $s$ copies of each distinct row, hence the squared Frobenius norm of $VAV^{\intercal}$ is equal to the squared Frobenius norm of $A$. Thus for $l \in [s n]$, we have that \[\frac{s \cdot \|(VAV^{\intercal})_l\|_2^2}{ \|VAV^{\intercal}\|_F^2} =  \frac{\|A_i\|_2^2}{ \|A\|_F^2} \leq 1\]
where $i \equiv l \pmod n$. 
\end{proof}

\begin{claim}\label{clm:reduc-spectrum} Given a symmetric matrix $A \in \R^{n \times n}$ and accuracy parameter $\eps \in (0,1)$, the matrix  $VAV^{\intercal} \in \R^{sn \times sn}$ defined by Algorithm \ref{fig:row-norm-reduction} has the same non-zero eigenvalues as the matrix $A$.
\end{claim}
\begin{proof}
We start by computing the eigen-decomposition of $VAV^{\intercal}$. Let $ U \Lambda U^{\intercal}$ be the eigen-decomposition of $A$. Now observe that $V$ contains orthonormal columns. Therefore we can decompose $VAV^{\intercal}$ into $(VU)\Lambda (VU)^{\intercal}$ where $VU \in \R^{sn \times n}$ has orthonormal columns. Hence the eigenvalues of $VAV^{\intercal}$ are those of $A$ together with $(s-1)n$ additional zeros.
\end{proof}

\textbf{Proof of Theorem \ref{thm:main-general} assuming Theorem \ref{thm:main}} \\
We start by showing the correctness of Theorem \ref{thm:main-general}. First, Claim \ref{clm:reduc-row-norms} implies that $VAV^{\intercal}$ satisfies Definition \ref{def:bounded-row-assumption}, and that Algorithm~\ref{fig:row-norm-reduction} gives Algorithm~\ref{fig:alg} the exact squared row norms of $VAV^{\intercal}$. As a result, for $\eps \leq \eps_0$, we can apply Theorem \ref{thm:main} on $VAV^{\intercal}$ to find $\bnu_1 \geq \dots \geq \bnu_{sn}$ such that with probability $2/3$,
$\vert \bnu_l -\lambda_l(VAV^{\intercal}) \vert \leq \eps \|A\|_F$ for $l \in [sn]$, where for simplicity we assume that the absolute constant $C$ in the error bound of Theorem~\ref{thm:main} is $1$ (otherwise, replace $\eps$ with $\eps/C$).
Now, Claim \ref{clm:reduc-spectrum} implies that the spectrum of $VAV^{\intercal}$ is the spectrum of $A$ padded with $(s-1)n$ zeros, and that $(s-1) \geq 1$. Let $\hat\blambda_1 \geq \dots \geq \hat\blambda_n$ be the output of Algorithm~\ref{fig:row-norm-reduction}, i.e., the $n$ values of largest magnitude among $\bnu_1,\dots,\bnu_{sn}$, with ties broken arbitrarily. Then $|\hat\blambda_i - \lambda_i(A)| \leq 3\eps\|A\|_F$ for all $i \in [n]$.\footnote{The estimates of the additional zero eigenvalues have magnitude at most $\eps\|A\|_F$, so the output always returns a valid estimate of every eigenvalue of magnitude larger than $2\eps\|A\|_F$. Eigenvalues of magnitude at most $2\eps\|A\|_F$ may be under-estimated and replaced by an estimate of magnitude $\eps\|A\|_F$ with opposite sign, giving the $3\eps\|A\|_F$ approximation.}
For any $\eps \in (0,1/2)$, running Algorithm~\ref{fig:row-norm-reduction} with $\min\{\eps/(3C), \eps_0\}$ in place of $\eps$ therefore gives the desired error bound, and since $C$ and $\eps_0$ are absolute constants, the complexity changes by only a constant factor.

Now we bound the query complexity. Observe that in order to provide query access to $VAV^{\intercal}$, the algorithm only needs to query a single entry in $A$, as for any $l,k \in [sn]$, $(VAV^{\intercal})_{l,k} = A_{i,j}/s$ where  $i \equiv l$ and $j \equiv k \pmod n$. Thus the query complexity of Algorithm \ref{fig:row-norm-reduction} is the same as the query complexity of Algorithm \ref{fig:alg} on $VAV^{\intercal}$, which is independent of the size of the matrix. Theorem \ref{thm:main} implies that Algorithm \ref{fig:alg} always queries at most $\tilde{O}(\log(1/\eps))/\eps^4$ entries of a principal sub-matrix of size at most $O(\log(1/\eps)/\eps^2)$ by $O(\log(1/\eps)/\eps^2)$, which immediately gives the desired query complexity.

The same ideas extend to the bounded-entry model, giving an algorithm with the same sample complexity and an improved query complexity. 
We give a high-level sketch of the reduction. 
\begin{remark}[Bounded-entry matrices]\label{rem:bounded-entry}
In the bounded-entry model, $\|A\|_\infty \leq 1$, no row norms are given, and the goal is an additive $\eps n$ approximation to every eigenvalue. We assume that $n$ is sufficiently large (i.e. $n \gg 1/\eps^2$). The reduction to Algorithm~\ref{fig:row-norm-reduction} (Theorem~\ref{thm:main-general}) has 3 main steps.
\begin{itemize}
    \item Add a random symmetric sign matrix $\bG$ to $A$, and run the algorithm on $\bB = A + \bG$, note that each query to $\bB$ takes one query to $A$. We have that $\|\bG\|_2 = O(\sqrt{n})$~\cite{V18} so by Weyl's inequality~\cite{W12} every eigenvalue deviates by $O(\sqrt{n})$ for sufficiently large $n$ and every row of $\bB$ has squared norm $\Theta(n)$ with high probability.
    \item Use a fixed quantity $\Theta(n)$ as a constant factor over-estimate of the row norms. The analysis of Theorem~\ref{thm:main-general} carries over up to constant factors both in the sampling and in the zeroing condition. 
    \item Set $q\simeq1/\log(1/\eps)$. Since the entries of $\bB$ are bounded and every row is sampled with the same probability, every entry of the sampled submatrix is a factor of $\eps$ smaller than the bound of Claim~\ref{clm:entry-bound}. As a result, no entry is heavy, so no regularization step is needed and the analysis follows from Lemma~\ref{lem:reg-light}.
\end{itemize}
The constant factors lost in these steps are absorbed by running Algorithm~\ref{fig:row-norm-reduction} with accuracy $\eps/C$ for a sufficiently large constant $C$.
In total, this suggests that one can obtain an algorithm which can estimate every eigenvalue of $A$ to within $\eps n$ with constant probability, using $O(\log(1/\eps)/\eps^4)$ queries to entries of $A$, all of which lie in an $O(\log(1/\eps)/\eps^2) \times O(\log(1/\eps)/\eps^2)$ principal sub-matrix.
\end{remark}

\ignore{\section{Bounded-Entry Matrices}\label{sec:bounded-entry}
In this section, we provide a reduction from the bounded-entry model to the $\ell_2^2$-sampling model. In the bounded entry model, the algorithm receives as input a symmetric matrix $A \in \R^{n\times n}$ with $\|A\|_{\infty} \leq 1$ and must estimate the spectrum of $A$ up to $\eps n$ additive error. However unlike in the $\ell_2^2$-sampling case, the algorithm does not receive weights which can be used to sample from $A$.

\begin{theorem}\label{thm:bounded-entry} Given query access to a symmetric matrix $A \in \R^{n \times n}$ with $\|A\|_{\infty}\leq 1$ and parameter $\eps > 0$, there exists an algorithm which receives query access to $A$ and returns $n$ scalars $\hat{\blambda}_1,\dots \hat{\blambda}_n \in \R$ such that with probability at least $3/5$:
\begin{itemize}
    \item The algorithm only queries $O(\frac{\log(1/\eps)}{\eps^4})$ entries of $A$, all of which lie in an $O(\frac{\log(1/\eps)}{\eps^2}) \times O(\frac{\log(1/\eps)}{\eps^2})$ sized principal sub-matrix of $A$.
    \item For all $i \in [n]$, the estimated eigenvalue $\hat{\blambda}_i$ satisfies \[\vert \hat{\blambda}_i -\lambda_i \vert \leq \eps n.\]
\end{itemize}
\end{theorem}
We describe the reduction in Figure~\ref{fig:bounded-entry-reduction}.

\begin{figure}[h!]
\begin{framed}
\textbf{Algorithm 3:}
Given query access to a symmetric matrix $A \in \R^{n \times n}$ and parameter $\eps > 0$. The algorithm proceeds as follows
\begin{itemize}
    \item Draw a symmetric $n\times n$ matrix $\bG \in \{-1,1\}^{n\times n}$ and use query access to the matrix $A$ to provide query access to the matrix $\bB = A+\bG$.
    \item Run Algorithm~\ref{fig:alg} given as input the matrix $\bB$, accuracy parameter $\eps/4$, weights $\rho_1,\dots,\rho_n = \frac{6}{n}$, and parameter $q = 1/\log(4/\eps)$, and output the values it returns.
\end{itemize}
\end{framed}
    \caption{Algorithm for Bounded-Entry Matrices}
    \label{fig:bounded-entry-reduction}
\end{figure}
Before we prove theorem~\ref{thm:bounded-entry}, we first outline some basic properties of the matrix $\bB$ constructed by the algorithm which we show occur with large constant probability. 
\begin{lemma}\label{lem:bounded-entry-events}
For any symmetric matrix $A \in \R^{n \times n}$ with $\|A\|_{\infty} \leq 1$ and accuracy parameter $\eps > 0$, let $\bG\sim\{-1,1\}^{n \times n}$ be a symmetric random matrix and $\bB = A + \bG$. Then with probability at least $0.98$, $\bB$ satisfies the following properties simultaneously:
\begin{itemize}
    \item For all $i \in [n]$, $\vert \lambda_i(\bB) - \lambda_i(A)\vert \leq \eps n/2.$
    \item For all $i \in [n]$, $\frac{n}{2} \leq \|\bB_i\|_2^2 \leq 3n$.
\end{itemize}
\end{lemma}

\begin{proof}
We begin by bounding the deviation of the eigenvalues of $\bB$ via Weyl's inequality and a spectral norm bound on $\bG$. Observe that $\bG$ is a zero-mean symmetric random matrix whose entries are independent and bounded in magnitude by $1$. Thus Corollary 4.4.8 of~\cite{V18} implies that $\|\bG\|_{2} \leq C\sqrt{n}$ holds with probability at least $0.99$ for some absolute constant $C > 0$. For a sufficiently large setting of $n$ (i.e. $C\sqrt{n} \leq \eps n/2$), we apply Weyl's inequality~\cite{W12} to obtain that for all $i \in [n]$:
\begin{align*}
    \vert \lambda_i(\bB) - \lambda_i (A)\vert \leq \|\bG\|_2 \leq \eps n/2.
\end{align*}

Next, we bound the $\ell_2^2$-norm of the rows of $\bB$. Since $\|A\|_{\infty} \leq 1$ and $\bG_{i,j} \in \{-1,1\}$, the entries of $\bB$ satisfy $-2 \leq \bB_{i,j} \leq 2$, which implies $0 \leq \bB_{i,j}^2 \leq 4$. Because the entries of $\bG$ are drawn uniformly from $\{-1,1\}$, the expectation is $\E_{\bG}[\bB_{i,j}] = A_{i,j}$ and the second moment is $\E_{\bG}[\bB_{i,j}^2] = A_{i,j}^2 + 1$. By linearity of expectation, the expected squared row norm is:
\[ \mu_i := \E_{\bG}[\|\bB_i\|_2^2] = \sum_{j=1}^n \E_{\bG} \left [ \bB_{i,j}^2 \right ] = \sum_{j=1}^n \left (A_{i,j}^2 + 1 \right ). \]
Using the fact that $0 \leq A_{i,j}^2 \leq 1$, the expectation is bounded by $n \leq \mu_i \leq 2n$ for every row $i$. For any fixed row $i \in [n]$, the random variables $\{\bG_{i,j}\}_{j=1}^n$ are independent from one another. Consequently, the terms $\bB_{i,1}^2, \dots, \bB_{i,n}^2$ in $\|\bB_i\|_2^2$ are independent random variables bounded in the interval $[0, 4]$. Applying Hoeffding's inequality yields:
\[ \Pr_\bG\left [ \left \vert \|\bB_i\|_2^2 - \mu_i \right \vert \geq t\right ] \leq 2\exp\left (\frac{-2t^2}{\sum_{j=1}^n 4^2} \right ) = 2\exp\left (\frac{-t^2}{8 n} \right ). \]
Setting $t = n/2$, the failure probability for a single row $i$ is bounded by:
\[ \Pr_\bG \left[ \left \vert \|\bB_i\|_2^2 - \mu_i \right \vert \geq \frac{n}{2} \right ] \leq 2\exp\left(-\frac{n}{128}\right). \]
When this condition is satisfied, the row norm stays close to its expectation. Since $n \leq \mu_i \leq 2n$, we have:
\[ \|\bB_i\|_2^2 \geq \mu_i - \frac{n}{2} \geq \frac{n}{2} \quad \text{ and } \quad \|\bB_i\|_2^2 \leq \mu_i + \frac{n}{2}  \leq 3n.\]
To ensure this property holds for all rows simultaneously, we take a union bound over all $i \in [n]$, 
\[ \Pr_{\bG}\left [\exists i \in [n] : \left \vert \|\bB_i\|_2^2 - \mu_i \right \vert \geq \frac{n}{2}\right ] \leq \sum_{i=1}^n \Pr_\bG \left[ \left \vert \|\bB_i\|_2^2 - \mu_i \right \vert \geq \frac{n}{2} \right ] \leq 2n\exp\left(-\frac{n}{128}\right). \]
For a sufficiently large choice of $n$, this row-wise failure probability is strictly bounded by $0.01$. Thus via a final union bound over the probability that either property fails to hold, we have that with probability at least $0.98$, the matrix $\bB$ satisfies both properties.
\end{proof}

\textbf{Proof of Theorem~\ref{thm:bounded-entry}} We first show the correctness of the reduction. Let $\hat{\blambda}_1,\dots \hat{\blambda}_n$ refer to the output of the reduction (also the output of Algorithm~\ref{fig:alg}). For every $i \in [n]$, we bound the error of the estimated eigenvalue $\hat{\blambda}_i$ via the triangle inequality
\[ \vert \hat{\blambda}_i - \lambda_i(A)\vert \leq \vert \hat{\blambda}_i - \lambda_i(\bB)\vert + \vert  \lambda_i(\bB) - \lambda_i(A)\vert.\]

Assuming the properties of Lemma~\ref{lem:bounded-entry-events} occur, then for each $i \in [n]$, we have that $\vert  \lambda_i(\bB) - \lambda_i(A)\vert \leq \eps n/2$.
Furthermore, Lemma~\ref{lem:bounded-entry-events} ensures that for all $i\in [n]$,  the $\ell_2^2$ norm of $i$-th row of $\bB$ is bounded by $n/2 \leq \|\bB_i\|_2^2 \leq 3n$. Hence the squared Frobenius norm of $\bB$ is bounded by $n^2/2 \leq \|\bB\|_F^2 \leq 3n^2$. These bounds allow us to show that setting $\rho_1,\dots,\rho_n = \frac{6}{n}$ ensures that $\rho_1,\dots,\rho_n$ satisfy Definition~\ref{def:approx-weights} as $6$-approximate weights for $\bB$. The first condition of Definition~\ref{def:approx-weights} requires upper bounding $\|\bB_i\|_2^2 / \|\bB\|_F^2$. Using the previously computed bounds on $\|\bB_i\|_2^2$ and $\|\bB\|_F^2$, we have that 
\[ \frac{\|\bB_i\|_2^2}{\|\bB\|_F^2} \leq \frac{3n}{\frac{n^2}{2}} \leq \frac{6}{n}.\] 
The second condition of Definition~\ref{def:approx-weights} requires that the sum of the weights is bounded by a constant. Clearly, we have that
\[\sum_{i=1}^n \rho_i  = \sum_{i=1}^n \frac{6}{n} = 6.\]
Thus the setting of $\rho_1,\dots,\rho_n = \frac{6}{n}$ are valid $6$-approximate weights for $\bB$. We have $s\rho_i = 6s/n \leq 1$\footnotemark, so $\bB$ and $\rho_1,\dots,\rho_n$ satisfy Definition~\ref{def:bounded-row-assumption}.

\begin{remark}\label{rem:bounded-entry-q} Before we can apply Theorem \ref{thm:main} and finish the proof of Theorem \ref{thm:bounded-entry}, note that 
Theorem~\ref{thm:main} is stated for $q = 1/\sqrt{\log(1/\eps)}$, whereas Algorithm~\ref{fig:bounded-entry-reduction} uses $q = 1/\log(4/\eps)$.
In the analysis of Algorithm~\ref{fig:bounded-entry-reduction}, the setting of $q$ only appears in Lemma \ref{lem:sub-sample} and the only requirement is that it set so that equation~(\ref{eq:sub-sample-condition}) is satisfied.
Thus, as long as (\ref{eq:sub-sample-condition}) holds, we can apply Theorem \ref{thm:main} to Algorithm \ref{fig:bounded-entry-reduction} and bounded the number of queried entries in $A$ by $O(\log(1/\eps)/\eps^4)$.
\end{remark}

We quickly verify that $q$ satisfies ($\ref{eq:sub-sample-condition}$) for $\bB$. Since Algorithm~\ref{fig:alg} is run with accuracy parameter $\eps/4$, we have $s = 16c\log(4/\eps)/\eps^2$ and $q = 1/\log(4/\eps)$. Algorithm~\ref{fig:alg} samples each row of $\bB$ with probability $p_i = 6s/n$, and the entries of $\bB$, 
and hence of the matrix $\bB'$ formed according to~(\ref{eq:zeroing-condition}), are bounded by $2$ in magnitude.
Hence the left-hand side of~(\ref{eq:sub-sample-condition}) is at most
\[ 2\cdot\frac{n}{6s} = \frac{n}{3s} = \frac{\eps^2 n}{48c\log(4/\eps)}. \]
On the other hand, $\|\bB\|_F \geq n/\sqrt{2}$, so the right-hand side of~(\ref{eq:sub-sample-condition}) is at least $\frac{\eps n}{4\sqrt{2c}\log^{3/2}(4/\eps)}$, and we can conclude that condition~(\ref{eq:sub-sample-condition}) holds. 
Compared to the general case, the entries of $\bB$ are much smaller, making $\sigma$ rather than $\sigma_* \cdot \sqrt{\log |\bS|}$ be the dominant term in the bound of Theorem~\ref{thm:bvh}. 
Reviewing the proof of Lemma \ref{lem:sub-sample}, we have that $\sigma \lesssim \eps \|A\|_F$ holds for any $q \gtrsim 1/\log(1/\eps)$.

As a result, we can apply Theorem~\ref{thm:main} to conclude that with probability $2/3$, the output $\hat{\blambda}_1,\dots \hat{\blambda}_n$ of Algorithm~\ref{fig:alg} given $\bB$, $\eps/4$ and $\rho_1,\dots,\rho_n$ satisfies for all $i \in [n]$
\[ \vert \hat{\blambda}_i - \lambda_i(\bB)\vert \leq \frac{\eps \|\bB\|_F}{4},\]
which is at most $\eps n/2$ given that $\|\bB\|_F^2 \leq 3n^2$. A union bound over the conclusions of both Lemma~\ref{lem:bounded-entry-events} and Theorem~\ref{thm:main} implies that with probability at least $3/5$, the output $\hat{\blambda}_1,\dots \hat{\blambda}_n$ of Algorithm~\ref{fig:bounded-entry-reduction} satisfies for all $i \in [n]$
\[ \vert \hat{\blambda}_i - \lambda_i(A)\vert \leq \eps n.\]
\footnotetext{We assume that $n \geq 6s$, otherwise, one can run Algorithm~\ref{fig:row-norm-reduction} (still setting $q=1/\log(4/\eps)$) to avoid making this assumption.}

Now we turn to bound the query complexity of the reduction. Observe that Algorithm~\ref{fig:bounded-entry-reduction} does not query entries of $A$ other than to provide query access to the matrix $\bB$ used by Algorithm~\ref{fig:alg}. A single query to the matrix $\bB$ requires querying a single entry in the matrix $A$. Thus the query complexity of the reduction is exactly the same as the query complexity of Algorithm~\ref{fig:alg} on $\bB$ with $q=1/\log(1/\eps)$. By Theorem~\ref{thm:main} and Remark \ref{rem:bounded-entry-q}, the reduction will thus query $O(\log(1/\eps)/\eps^4)$ entries of $A$ that lie in a principal sub-matrix of size $O(\log(1/\eps)/\eps^2)\times O(\log(1/\eps)/\eps^2)$.
}

\section{Proof of Lemma~\ref{lem:submatrix}: The Sampled Principal Sub-Matrix}\label{sec:submatrix}

In this section, we prove Lemma~\ref{lem:submatrix}. Throughout, $A \in \R^{n \times n}$ is a symmetric matrix which satisfies Definition~\ref{def:bounded-row-assumption}, $\eps \in (0,\eps_0]$, and the matrices $\bS$ and $A'$ are as in Algorithm~\ref{fig:alg}. We decompose $A' = A'_H + A'_L$ according to Definition~\ref{def:spectral-decomp} with threshold $L = \eps\|A\|_F/200$, so that $A'_H$ corresponds to the outer eigenvalues of magnitude at least $L$, and $A'_L$ keeps the middle eigenvalues.

We prove  $\bS A'\bS^{\intercal}$ approximates the spectrum of $A$ through a chain of approximations $\lambda_i(A) \approx \lambda_i(A') \approx \lambda_i(A'_H) \approx \lambda_i(\bS A'_H\bS^{\intercal}) \approx \lambda_i(\bS A'\bS^{\intercal})$ for all $i \in [n]$, where the spectrum of the sampled matrix is padded with $n - |\bS|$ zeros.
The first step bounds the error from zeroing (Lemma~\ref{lem:spectrum-A'}), the second drops the middle eigenvalues of $A'$, the third shows that sampling preserves the outer eigenvalues of $A'$ (Lemma~\ref{lem:outer-A'}, given $\calbE_1$), and the final that the middle eigenvalues of $A'$ only contribute a matrix of small spectral norm after sampling (Lemma~\ref{lem:event-2}, given $\calbE_2$). The other two conclusions of Lemma~\ref{lem:submatrix} bound the number of sampled rows, and the entries and row norms of $\bS A'\bS^{\intercal}$.

The proof uses four events over the randomness in the draw of $\bS$.

\begin{definition}\label{def:events}
For $\eps \in (0, 1)$, let $\calbE_1, \calbE_2,\calbE_3, \calbE_4$ denote the following events over the randomness in the draw of $\bS$.
    \begin{itemize}
        \item Event $\calbE_1$: For every $\lambda \geq L$, the sampling matrix $\bS$ is a $\min(L/\lambda, 1/10)$-distortion subspace embedding for the span of all eigenvectors of $A'$ with eigenvalue of magnitude at least $\lambda$.
        \item Event $\calbE_2$: The sampled matrix satisfies $\| \bS A'_L \bS^{\intercal}\|_2 \leq \eps\|A\|_F$.
        \item Event $\calbE_3$: The sampling matrix samples at most $c_3 s$ many rows, where $c_3 = 20$.
        \item Event $\calbE_4$: The squared row norms of the sampled principal sub-matrix $\bS A'\bS^{\intercal}$ satisfy \[ \max_{i} \sum_{j} (\bS A'\bS^{\intercal})_{ij}^2 \leq \frac{1000\, \eps^2\|A\|_F^2}{c\log(1/\eps)}. \]
    \end{itemize}
\end{definition}
Each event holds with probability at least $0.95$, by Lemmas~\ref{lem:event-1} and~\ref{lem:event-2} and Claims~\ref{clm:event-3} and~\ref{clm:event-4} below. Events $\calbE_1$ and $\calbE_2$ give the third and fourth steps of the chain, event $\calbE_3$ bounds the number of sampled rows, and event $\calbE_4$ bounds the row norms of $\bS A'\bS^{\intercal}$.

We first state the lemmas for the steps of the chain and the bounds on the events. The following lemma gives the first step of the chain.

\begin{lemma}[Spectrum of $A'$] \label{lem:spectrum-A'} If $c$ is a sufficiently large constant, then for any symmetric matrix $A \in \R^{n \times n}$ which satisfies Definition~\ref{def:bounded-row-assumption}, the symmetric matrix $A' \in \R^{n\times n}$ formed according to (\ref{eq:zeroing-condition}) always satisfies the following property:
\[\forall i : \vert \lambda_i(A') - \lambda_i(A)\vert \leq \eps \|A\|_F.\]
\end{lemma}
A variant of this lemma appears as Lemma 11 in~\cite{BDD+24}. However, their proof incurs a $\log(n)$-factor in the definition of $A'$: their condition for setting $A_{i,j}=0$ for $i\neq j$ is $\|A_{i}\|_2^2  \|A_{j}\|_2^2 \leq \eps^2|A_{i,j}|^2 \|A\|_F^2 / (4\log^4(n))$. This propagates throughout the analysis,  incurring a $\polylog(n)$-factor in the setting of $s$. We defer the proof of Lemma~\ref{lem:spectrum-A'} to Section~\ref{sec:proof-spectrum-A'}. 

The first lemma is taken directly from \cite{SW25} and bounds the probability that event $\calbE_1$ occurs.  
\begin{lemma}[Lemma 4.3 in~\cite{SW25}]\label{lem:event-1} There is an absolute constant $c_1 > 0$ such that if $s \geq \frac{c_1\log(1/\eps)}{\eps^2}$, then event $\calbE_1$ occurs with probability at least $0.95$.
\end{lemma}
Their argument roughly proceeds as follows: Although $p_i$ is defined using the row norms of $A$ rather than $A'$, for every $\lambda \geq L$, the leverage scores of the eigenvectors of $A'$ with eigenvalue of magnitude at least $\lambda$ are at most $\|A'_i\|_2^2/\lambda^2 \leq \|A_i\|_2^2/\lambda^2$, so the probabilities $p_i$ satisfy the condition of Theorem~\ref{thm:sampling-subspace}. There are at most $\rank(A'_H) = O(1/\eps^2)$ distinct such spans, so a union bound over them costs only a $\log(1/\eps)$ factor in $s$.

The second lemma bounds the probability that event $\calbE_2$ occurs. It appears as Lemma 7.6 in~\cite{SW25} and Lemma 13 in~\cite{BDD+24}. However, these lemmas incur a $\polylog(n)$ dependence in the setting of $s$. We combine a recent improvement due to~\cite{MW26} with a new bound on the maximum column norm of a sampled
sub-matrix to completely remove the $\log(n)$-dependence in $s$.

\begin{lemma}[Middle Eigenvalues]\label{lem:event-2} There is an absolute constant $c_2 > 0$ such that if $s \geq \frac{c_2\log(1/\eps)}{\eps^2}$, then event $\calbE_2$ occurs with probability at least $0.95$.
\end{lemma}
We defer the proof of Lemma~\ref{lem:event-2} to Section~\ref{sec:event-2}. 
\begin{claim}\label{clm:event-3} Event $\calbE_3$ occurs with probability at least $0.95$.
\end{claim}
\begin{proof}
By linearity of expectation, the expected number of sampled rows $\E_{\bS} [\sum_{i \in [n]} 1\{i \in \bS\}]  = \sum_{i\in [n]} p_i$. Since $p_i = s\|A_i\|_2^2/\|A\|_F^2$, we have $\sum_{i\in[n]} p_i = s$. The claim then follows by Markov's inequality with $c_3 = 20$.
\end{proof}
The next ingredient in the proof of Lemma~\ref{lem:submatrix} is a lemma which, given event $\calbE_1$, allows us to bound the outer eigenvalues of the sampled principal sub-matrix $\bS A' \bS^{\intercal}$. 
\begin{lemma}[Outer Eigenvalues]\label{lem:outer-A'} If $\bS$ satisfies event $\calbE_1$, then we have that for all $i \in [n]$, where the spectrum of $\bS A'_H \bS^{\intercal}$ is padded with $n - |\bS|$ zeros and sorted,
\[ \vert \lambda_i(\bS A'_H \bS^{\intercal}) - \lambda_i(A'_H)\vert \leq 160 L.\]
\end{lemma}
Lemma~\ref{lem:outer-A'} is a stronger version of Theorem 5.8 in~\cite{SW25}, which bounds the eigenvalues by $O(L\log(\lambda_{\max}/L))$ rather than $O(L)$. In order for this to be $\eps \|A\|_F$, \cite{SW25} requires that $L$ be set to $\eps\|A\|_F / \log(1/\eps)$, which adds a $\log^2(1/\eps)$-factor to $s$. At a high level, the argument upper bounds the top eigenvalue of $\bS A'_H \bS^{\intercal}$ by relating it to the spectral norm of a matrix $M$, whose entries capture the distortion of the eigenvectors of $A'_H$ under $\bS$. We remove the $\log(\lambda_{\max}/L)$-factor in this argument by giving a stronger bound on the spectral norm of $M$.   
We prove Lemma~\ref{lem:outer-A'} in Section~\ref{sec:outer-A'}. 

The last two claims concern the entries and row norms of $\bS A'\bS^{\intercal}$. The first is deterministic, and uses the zeroing step to bound the entries of $\bS A'\bS^{\intercal}$; the second bounds the probability of event $\calbE_4$.

\begin{claim}\label{clm:entry-bound}
For all $i, j \in [n]$, $\displaystyle \frac{|A'_{ij}|}{\sqrt{p_ip_j}} \leq \frac{2\eps\|A\|_F}{c\log(1/\eps)}$.
\end{claim}
\begin{claim}\label{clm:event-4} If $c$ is a sufficiently large constant, then event $\calbE_4$ occurs with probability at least $0.95$.
\end{claim}
We prove both claims in Section~\ref{sec:event-4}.

\begin{proof}[Proof of Lemma~\ref{lem:submatrix} assuming Lemmas~\ref{lem:spectrum-A'},~\ref{lem:event-1},~\ref{lem:event-2} and~\ref{lem:outer-A'}, and Claims~\ref{clm:event-3},~\ref{clm:entry-bound} and~\ref{clm:event-4}]
Let $c$ be a sufficiently large constant, so that $s \geq \max\{c_1, c_2\}\log(1/\eps)/\eps^2$. By Lemmas~\ref{lem:event-1} and~\ref{lem:event-2} and Claims~\ref{clm:event-3} and~\ref{clm:event-4}, each of the events $\calbE_1, \calbE_2, \calbE_3, \calbE_4$ fails with probability at most $0.05$, so they hold simultaneously with probability at least $0.8$. Assume that they do.

The first conclusion is event $\calbE_3$. For the third, we apply the following sequence of bounds. Lemma~\ref{lem:spectrum-A'} gives $|\lambda_i(A') - \lambda_i(A)| \leq \eps\|A\|_F$. Since $\|A'_L\|_2 < L$, Weyl's inequality~\cite{W12} gives $|\lambda_i(A'_H) - \lambda_i(A')| \leq L$. Given event $\calbE_1$, Lemma~\ref{lem:outer-A'} gives $|\lambda_i(\bS A'_H\bS^{\intercal}) - \lambda_i(A'_H)| \leq 160L$. Given event $\calbE_2$, $\|\bS A'\bS^{\intercal} - \bS A'_H\bS^{\intercal}\|_2 = \|\bS A'_L\bS^{\intercal}\|_2 \leq \eps\|A\|_F$, so Weyl's inequality gives $|\lambda_i(\bS A'\bS^{\intercal}) - \lambda_i(\bS A'_H\bS^{\intercal})| \leq \eps\|A\|_F$; padding both matrices with the same zero block does not change the spectral norm of their difference. Summing the four bounds gives $|\lambda_i(\bS A'\bS^{\intercal}) - \lambda_i(A)| \leq 2\eps\|A\|_F + 161L \leq 3\eps\|A\|_F$.

For the second conclusion, $\bS A'\bS^{\intercal}$ has zero diagonal since $A'$ has zero diagonal by definition~(\ref{eq:zeroing-condition}). Its entries are of the form $A'_{ij}/\sqrt{p_ip_j}$, which are at most $2\eps\|A\|_F/(c\log(1/\eps))$ in magnitude by Claim~\ref{clm:entry-bound}, and the bound on the squared norms of its rows is event $\calbE_4$.
\end{proof}

\subsection{Proof of Lemma~\ref{lem:spectrum-A'}}\label{sec:proof-spectrum-A'}
We will first bound the spectral norm of the difference between the original matrix $A$ and the zeroed matrix $A'$ defined in (\ref{eq:zeroing-condition}). We will split this error term into the diagonal and off-diagonal error terms separately. Let $A''$ be the matrix where we only zero out off-diagonal entries; then, by the triangle inequality,
\begin{align*}
    \|A-A'\|_2 \leq \|A-A''\|_2 + \|A'-A''\|_2.
\end{align*}
We start by bounding $\|A'-A''\|_2$. Observe that the only non-zero entries are along the diagonal. Since $A'$ has zero diagonal by Definition~(\ref{eq:zeroing-condition}), the spectral norm is the magnitude of the largest diagonal entry of $A$. By Definition~\ref{def:bounded-row-assumption}, $\|A_{i}\|_2^2 \leq \|A\|_F^2/s \leq \frac{\eps^2}{4}\|A\|_F^2$, since $s \geq 4/\eps^2$ for $c$ sufficiently large. Since $|A_{i,i}| \leq \|A_i\|_2$, we can bound the spectral norm by $\eps \|A\|_F/2$.

Now we turn to bound $\|A-A''\|_2$. Observe that the only nonzero entries in $A-A''$ are the off-diagonals of A with $|A_{i,j}| \geq 2\|A_i\|_2\|A_j\|_2/(\eps\|A\|_F)$. We can rewrite this expression as 
\begin{align}
    1 \leq \frac{\eps \|A\|_F |A_{i,j}|}{2\|A_i\|_2 \|A_j\|_2} \label{eq:1}
\end{align}
We expand the definition of the spectral norm and use the observation that the \emph{only non-zero entries} in the sum are those where (\ref{eq:1}) is true and these non-zero entries have value exactly $A_{i,j}$. As a result, we can substitute in (\ref{eq:1}) and then apply Cauchy-Schwarz.
\begin{align*}
    \|A-A''\|_2
    &\leq \max_{\substack{x \in \R^n \\ \|x\|_2^2 = 1}} \sum_{i,j} \frac{\eps \|A\|_F |A_{i,j}| \cdot \vert A_{i,j}  x_i  x_j \vert}{2\|A_i\|_2 \|A_j\|_2}\\
    &\leq \max_{\substack{x \in \R^n \\ \|x\|_2^2 = 1}} \frac{\eps}{2} \|A\|_F \cdot \sqrt{\sum_{i,j} \frac{\vert A_{i,j}\vert^2 \vert x_i\vert^2 }{\|A_i\|^2_2}} \cdot \sqrt{\sum_{i,j} \frac{\vert A_{i,j}\vert^2 \vert x_j\vert^2 }{\|A_j\|^2_2}}\\
    &\leq \eps  \|A\|_F/2.
\end{align*}
which gives $\|A-A'\|_2 \leq \eps \|A\|_F$. By Weyl's inequality~\cite{W12}, this immediately gives that for all $i \in [n]$, $\vert \lambda_i(A') - \lambda_i(A)\vert \leq \eps \|A\|_F$.

\subsection{Proof of Lemma~\ref{lem:event-2}: Middle Eigenvalues}\label{sec:event-2}
Recall that $L = \eps\|A\|_F/200$. The proof follows by bounding $\E_{\bS \sim \calS} \left [ \|\bS A_L'\bS^{\intercal}\|_2 \right ]$. We split $A_L' = D_L + H_L$ where $D_L$ is a diagonal matrix and $H_L$ is the off-diagonal matrix of $A_L'$. By the triangle inequality,
\begin{align*}
    \Ex_{\bS\sim \calS}\left[ \left\| \bS A_L' \bS^{\intercal} \right\|_2 \right] \leq
    \Ex_{\bS\sim \calS}\left[ \left\| \bS D_L \bS^{\intercal} \right\|_2 \right] + \Ex_{\bS\sim \calS}\left[ \left\| \bS H_L \bS^{\intercal} \right\|_2 \right].
\end{align*}
We can bound $ \Ex_{\bS\sim \calS}\left[ \left\| \bS D_L \bS^{\intercal} \right\|_2 \right]$  deterministically. Observe that since $D_L$ is a diagonal matrix, the spectral norm is simply the magnitude of the largest sampled (and rescaled) entry in $D_L$. Thus we can deterministically bound the expression by $\max_i |D_{L,i,i}|/p_i$. Since $A'$ has zero diagonal by definition~(\ref{eq:zeroing-condition}) and $A'_L = A' - A'_H$, we have $|D_{L,i,i}| = |A'_{L,i,i}| = |A'_{H,i,i}|$. We bound the maximum entry of $A'_H$ using the following claim:

\begin{claim}[Lemma 12 in~\cite{BDD+24}]\label{clm:incoherence-magnitude} For any symmetric matrix $A \in \R^{n \times n}$ and $\eps \in (0,1)$ and $A' \in \R^{n\times n}$ formed according to (\ref{eq:zeroing-condition}), the matrix $A'_H = U'_H \Lambda'_H U_H^{'\intercal}$, decomposed according to Definition~\ref{def:spectral-decomp} with parameter $\lambda > 0$, satisfies for all $i,j \in [n]$, 
\begin{align}
    |A'_{H,i,j} | \leq \frac{\|A_i\|_2\|A_j\|_2}{\lambda}. \label{eq:incoherence-magnitude}
\end{align}
\end{claim}

Now using Claim~\ref{clm:incoherence-magnitude}, we can bound $|A'_{H,i,i}|/p_i$ by
\[\frac{|A'_{H,i,i}|}{p_i} \leq \frac{200\|A_i\|_2^2}{\eps \|A\|_F}\cdot \frac{\|A\|_F^2}{s\|A_i\|_2^2} \leq \frac{200\|A\|_F}{\eps \cdot s},\]
which is at most $\eps \|A\|_F/200$ for $s \geq 4\cdot 10^4/\eps^2$.

Now we turn to bound $\|\bS H_L \bS^{\intercal}\|_2$. Our argument follows the approach used in~\cite{SW25} and~\cite{BDD+24}. These arguments are based on a bound of~\cite{Tro08}, but incur $\polylog(n)$ factors in the setting of $s$. At a high level, the argument first de-correlates the column sampling from the row sampling and then applies a spectral norm bound for column sampling~\cite{RV07}. The dominant term incurred by this spectral bound is $\sqrt{\log(n)}$ times the maximum column norm of the sub-matrix.
In~\cite{SW25} and~\cite{BDD+24}, controlling both the $\sqrt{\log(n)}$ leading term and the maximum column norm requires a $\polylog(n)$-dependence in the setting of $s$. However, recent work~\cite{MW26}, which studies the related problem of approximating the top eigenvector of a symmetric, bounded-entry matrix $A$, shows (via a careful inspection of~\cite{Tro08} and~\cite{RV07}) that this leading $\sqrt{\log(n)}$ factor can be reduced to $\sqrt{\log(s)}$. While they study uniform sampling in the bounded-entry model, the same approach can be applied to the $\ell_2^2$-sampling model. As a result, the only remaining $\polylog(n)$ dependence lies in the maximum column norm bound, which we remove in Lemma~\ref{lem:submatrix-column-norm}.  
\begin{lemma}[Theorem 1.1 in~\cite{Tro08}]\label{lem:tropp} Let $H$ be a symmetric $n \times n$ matrix with an all-zero diagonal, and let $\bS$ be a row-sampling matrix that includes the $i$-th row with probability $p_i$ and rescales it by $1/\sqrt{p_i}$. Then, for the universal constant $C_0$ of Theorem~\ref{thm:rv},
\begin{align}\label{eq:6}
\Ex_{\bS}\left[ \left\| \bS H \bS^{\intercal} \right\|_2 \right]\ \ &\leq 4\|H\|_2 + 4C_0\left( \Ex_{\bS} \left[\log(e+|\bS|) \cdot \| H \bS^{\intercal} \|_{1\to 2}^2\right]\right)^{1/2}\\
&\qquad + 4C_0\Ex_{\bS}\left[ \left( \Ex_{\bS'} \left[\log(e+|\bS'|) \cdot \| \bS H \bS'^{\intercal} \|_{1\to 2}^2\right]\right)^{1/2}\right] .\nonumber
\end{align}
where $\bS'$ is an independent copy of $\bS$.
\end{lemma}
For completeness, we provide a proof of Lemma \ref{lem:tropp} in Appendix \ref{sec:tropp}. After applying the lemma on $H_L$, we are left with three terms: $\|H_L\|_2$ the spectral norm of $H_L$, $\|H_L \bS^{\intercal}\|_{1\rightarrow 2}^2$ the maximum squared norm of the sampled columns, and $\| \bS H_L \bS'^{\intercal} \|_{1\to 2}^2$ the squared maximum column norm of a sampled sub-matrix.

We start by bounding $\|H_L\|_2$. Applying the triangle inequality bounds $\|H_L\|_2 \leq \|A'_L\|_2 + \|D_L\|_2$. Observe that $\|D_L\|_2 \leq \|A'_L\|_2$, and by Definition~\ref{def:spectral-decomp} $\|A'_L\|_2 \leq L = \eps\|A\|_F/200$. Thus
\begin{align}\label{eq:7} \|H_L\|_2 \leq \eps \|A\|_F/100.
\end{align}

Now we can deterministically bound $\|H_L \bS^{\intercal}\|_{1\rightarrow 2}^2$, the maximum squared norm of the sampled columns. We do so by bounding $\frac{\|H_{L,i}\|^2_2}{p_i}$ for all $i \in [n]$.  Observe that $\|H_{L,i}\|_2^2 \leq \|A'_{L,i}\|_2^2 \leq \|A'_i\|_2^2 \leq \|A_i\|_2^2$, where the second inequality holds since $A'_HA'_L = 0$, so that $A'^2 = A_H^{'2} + A_L^{'2}$ and $\|A'_i\|_2^2 = (A'^2)_{ii} = \|A'_{H,i}\|_2^2 + \|A'_{L,i}\|_2^2$. This means that
\begin{align} \frac{\|H_{L,i}\|^2_2}{p_i} \leq \frac{\|A\|_F^2 \cdot \|A'_i\|_2^2}{s\|A_i\|_2^2} \leq \frac{\|A\|_F^2}{s}. \label{eq:8} \end{align}
Applying this bound, together with $\E\log(e+|\bS|) \leq \log(e+s)$ by Jensen's inequality, gives
\[ \left( \Ex_{\bS} \left[\log(e+|\bS|) \cdot \| H_L \bS^{\intercal} \|_{1\to 2}^2\right]\right)^{1/2} \leq \|A\|_F\sqrt{\log(e+s)/s} \leq \eps\|A\|_F/(1600C_0) \]
for $s \geq c_2\log(1/\eps)/\eps^2$ and $c_2$ sufficiently large. We bound the final term $\| \bS H_L \bS'^{\intercal} \|_{1\to 2}^2$ via the following lemma. 

\begin{lemma}\label{lem:submatrix-column-norm} There is an absolute constant $c_2 > 0$ such that if $s \geq c_2\log(1/\eps)/\eps^2$, then \[ \left( \Ex_{\bS, \bS'} \left[\log(e+|\bS'|) \cdot \| \bS H_L \bS'^{\intercal} \|_{1\to 2}^2\right]\right)^{1/2} \leq \eps \|A\|_F/(1600C_0). \]
\end{lemma}
Applying (\ref{eq:7}), (\ref{eq:8}), and Lemma~\ref{lem:submatrix-column-norm} to (\ref{eq:6}) gives
\begin{align*}
    \Ex_{\bS}\left[ \left\| \bS H_L \bS^{\intercal} \right\|_2 \right] &  \leq \eps\|A\|_F/25 + \eps\|A\|_F/200.
\end{align*}
Combined with the bound $\Ex_{\bS}[\|\bS D_L \bS^{\intercal}\|_2] \leq \eps\|A\|_F/200$, this gives $\Ex_{\bS}[\|\bS A'_L \bS^{\intercal}\|_2] \leq \eps\|A\|_F/20$, so by Markov's inequality $\|\bS A'_L \bS^{\intercal}\|_2 \leq \eps\|A\|_F$ with probability at least $0.95$, concluding the proof of Lemma~\ref{lem:event-2}.

\subsubsection{Proof of Lemma~\ref{lem:submatrix-column-norm}}\label{sec:submatrix-column-norm}
Fix a setting of $s \geq c_2\log(1/\eps)/\eps^2$ and fix the draw of $\bS'$ and let $\bdelta_j \sim \Ber(p_j)$ for $j \in [n]$ be the indicator that $\bS$ samples the $j$-th row. We start by applying a standard symmetrization argument:
\begin{align*}
\E\left[\max_{i\in\bS'}\frac{1}{p_i}\sum_{j=1}^{n}\frac{\bdelta_j}{p_j}H_{L,ij}^{2}\right]
&\le 2 \E_{\substack{\bdelta_1,\dots,\bdelta_n \\
\bsigma_1,\dots,\bsigma_n }}\left[\max_{i\in \bS'}\left\{\frac{1}{p_{i}}\sum_{j=1}^{n}\frac{\bsigma_{j}\bdelta_{j}}{p_{j}}\cdot H_{L,ij}^{2}\right\}\right] + \max_{i\in \bS'}\left\{\frac{\|H_{L,i}\|_{2}^{2}}{p_{i}}\right\}
\end{align*}
where we first use the triangle inequality to recenter the more complicated deviation term, introduce another zero-centered term $-(\bdelta_{j}'/p_{j}-1)H_{L,ij}^2$, where $\bdelta'_j$ is an independent copy of $\bdelta_j$, and use Jensen's inequality (since the max of linear functions is convex), add a random sign $\bsigma_{j}\sim\{-1,1\}$ as terms are symmetric, and apply the triangle inequality once more to obtain the final expression. We now consider upper bounding the above complicated term by first considering a fixed $\bS'$ and fixed values of $\bdelta_{1},\dots,\bdelta_{n}$ and evaluating via Hoeffding's inequality:
\begin{align*}
\int_{t:0}^{\infty}\Pr_{\bsigma_1,\dots,\bsigma_n}\left[\max_{i\in \bS'}\frac{1}{p_{i}}\sum_{j=1}^{n}\frac{\bsigma_{j}\bdelta_{j}}{p_{j}}\cdot H_{L,ij}^{2}\geq t\right]dt 
&\le u+\sum_{i\in \bS'}\int_{t:u}^{\infty}\Pr_{\bsigma_{1},\dots,\bsigma_{n}}\left[\sum_{j=1}^{n}\frac{\bsigma_{j}\bdelta_{j}}{p_{j}}\cdot H_{L,ij}^{2}\ge t\cdot p_{i}\right]dt \\
&\le u+\sum_{i\in \bS'}\int_{t:u}^{\infty}\exp\left(-\frac{t^{2}p_{i}^{2}}{2\sum_{j=1}^{n}(\bdelta_{j}/p_{j})^{2}H_{L,ij}^{4}}\right)dt \\
&\le u+\sum_{i\in \bS'}\left(\frac{1}{u\cdot p_{i}^{2}}\sum_{j=1}^{n}\frac{\bdelta_{j}\cdot H_{L,ij}^{4}}{p_{j}^{2}}\right)\exp\left(-\frac{u^{2}p_{i}^{2}}{2\sum_{j=1}^{n}(\bdelta_{j}/p_{j})^{2}H_{L,ij}^{4}}\right).
\end{align*}
Now, we must set $u$ to be large enough to cancel things out. In particular, it suffices to pick 
\[ u=\max_{i\in \bS'}\left\{\frac{1}{p_{i}}\left(\sum_{j=1}^{n}\frac{\bdelta_{j}\cdot H_{L,ij}^{4}}{p_{j}^{2}}\right)^{1/2}\right\}\cdot\sqrt{2\log(e+|\bS'|)}, \] 
Each term in the sum has the form $(x^2/u)\,e^{-u^2/(2x^2)}$ with $x \leq u/\sqrt{2\log(e+|\bS'|)}$. Since this is increasing in $x$, each term is at most $u/(e+|\bS'|)$, so the integral is at most $2u$, which is at most
\[ 2\sqrt{2\log(e+|\bS'|)}\cdot \max_{i,j}\left\{\frac{|H_{L,ij}|}{\sqrt{p_{i}p_{j}}}\right\}\cdot\left(\max_{i\in \bS'}\left\{\frac{1}{p_{i}}\sum_{j=1}^{n}\frac{\bdelta_{j}\cdot H_{L,ij}^{2}}{p_{j}}\right\}\right)^{1/2}. \] 

By Jensen's inequality, we have shown that for every fixed $\bS'$,
\begin{align*}
\E\left[\max_{i\in\bS'}\frac{1}{p_i}\sum_{j=1}^{n}\frac{\bdelta_j}{p_j}H_{L,ij}^{2}\right] &\leq \max_{i}\frac{\|H_{L,i}\|_2^2}{p_i} + 4\sqrt{2\log(e+|\bS'|)}\cdot\max_{i,j}\frac{|H_{L,ij}|}{\sqrt{p_ip_j}}\cdot\E\left[\max_{i\in\bS'}\frac{1}{p_i}\sum_{j=1}^{n}\frac{\bdelta_j}{p_j}H_{L,ij}^{2}\right]^{1/2}.
\end{align*}
Since $A \leq B + \alpha\sqrt{A}$ implies $A \leq 2B + \alpha^2$, and $\|\bS H_L \bS'^{\intercal}\|_{1\to2}^2$ is exactly the maximum on the left-hand side, this gives
\begin{align*}
\E_{\bS}\left[\|\bS H_L \bS'^{\intercal}\|_{1\to2}^2\right] = \E\left[\max_{i\in\bS'}\frac{1}{p_i}\sum_{j=1}^{n}\frac{\bdelta_j}{p_j}H_{L,ij}^{2}\right] &\leq 2\max_i\frac{\|H_{L,i}\|_2^2}{p_i} + 32\log(e+|\bS'|)\cdot\max_{i,j}\frac{|H_{L,ij}|^2}{p_ip_j}.
\end{align*}
We now take the expectation over $\bS'$, using Jensen's inequality to bound $\E\log(e+|\bS'|)$ and $\E\log^2(e+|\bS'|) \leq \E\log^2(e^2+|\bS'|)$ (both $\log(e+x)$ and $\log^2(e^2+x)$ are concave on $[0,\infty)$):
\begin{align} \left( \Ex_{\bS, \bS'} \left[\log(e+|\bS'|) \cdot \| \bS H_L \bS'^{\intercal} \|_{1\to 2}^2\right]\right)^{1/2} &\lsim  \sqrt{\log(e+s)} \cdot \left ( \max_{i\in [n]}\left\{\frac{\|H_{L,i}\|_{2}^{2}}{p_{i}}\right\}\right)^{1/2} \nonumber\\ &\qquad +\log(e+s)\cdot \left ( \max_{ij}\left\{\frac{|H_{L,ij}|^{2}}{p_{i}p_{j}}\right \} \right )^{1/2}  \label{eq:9}\end{align}
Observe that $\|H_{L,i}\|_2 \leq \|A'_{L,i}\|_2 \leq \|A'_i\|_2 \leq \|A_i\|_2$, and thus for a fixed setting of $s \geq c_2\log(1/\eps)/\eps^2$,
\begin{align} \frac{\|H_{L,i}\|^2_2}{p_i} \leq \frac{\|A\|_F^2 \cdot \|A'_i\|_2^2}{s\|A_i\|_2^2} \leq \frac{\eps^2\|A\|_F^2}{c_2\log(1/\eps)}.\label{eq:10}\end{align}
Now by Claim~\ref{clm:incoherence-magnitude} with $\lambda = L = \eps\|A\|_F/200$, the squared entries of $A'_H$ are bounded by $|A'_{H,i,j}|^2 \le \frac{200^2\|A_i\|_2^2 \|A_j\|_2^2}{\epsilon^2 \|A\|_F^2}$.
Furthermore, by (\ref{eq:zeroing-condition}), every entry of $A'$ satisfies $|A'_{i,j}| < 2\|A_i\|_2\|A_j\|_2/(\eps\|A\|_F)$, so
\[ |A'_{i,j}|^2 \le \frac{4 \|A_i\|_2^2 \|A_j\|_2^2}{\epsilon^2 \|A\|_F^2}. \]
Since $H_{L,i,i} = 0$, it suffices to consider $i \neq j$, where $H_{L,i,j} = A'_{i,j} - A'_{H,i,j}$. Combining these two inequalities, we have, with $c' := 2\cdot 200^2 + 8$,
\begin{align*}
    |H_{L,i,j}|^2 \leq 2|A'_{H,i,j}|^2 + 2|A'_{i,j}|^2  &\leq  \frac{c' \|A_i\|_2^2 \|A_j\|_2^2}{\epsilon^2 \|A\|_F^2}.
\end{align*}
Now substituting $p_i = \frac{s \|A_i\|_2^2}{\|A\|_F^2}$ and $p_j = \frac{s \|A_j\|_2^2}{\|A\|_F^2}$ and simplifying yields  
\begin{align} \frac{|H_{L,i,j}|^2}{p_i p_j} \le \frac{c' \|A\|_F^2}{\epsilon^2 s^2} \leq \frac{c'\eps^2 \|A\|_F^2}{c_2^2 \log^2(1/\eps)}. \label{eq:11}\end{align}
for the same fixed setting of $s \geq c_2\log(1/\eps)/\eps^2$. Substituting the inequalities from (\ref{eq:10}) and (\ref{eq:11}) into (\ref{eq:9}) and simplifying gives that the left-hand side of (\ref{eq:9}) is $O(\eps\|A\|_F\log(e+c_2)/\sqrt{c_2})$, which is at most $\eps\|A\|_F/(1600C_0)$ for sufficiently large choice of $c_2$, concluding the proof of the lemma.

\subsection{Proof of Lemma~\ref{lem:outer-A'}: Outer Eigenvalues}\label{sec:outer-A'}
The proof of Lemma~\ref{lem:outer-A'} follows the same structure as the proof of Theorem 5.8 in~\cite{SW25}. In particular, we use event $\calbE_1$ to lower and upper bound  the eigenvalues of $\bS A'_H \bS^{\intercal}$. Lemma 5.6 in~\cite{SW25} upper bounds $\lambda_{\max}(\bS A \bS^{\intercal})$ by $\lambda_{\max}(A) + L \log(\lambda_{\max}(A)/L)$. In order to set $L \log(\lambda_{\max}(A)/L) \leq \eps \|A\|_F$, $s$ must be increased by an extra $\log^2(1/\eps)$-factor. We improve this upper bound to $O(L)$ to avoid paying this extra $\log^2(1/\eps)$-factor. For the remainder of this section, the lemmas assume that the matrix $A$ only has non-zero eigenvalues of magnitude at least $L$. The lemmas assume the following property of $\bS$, taken from~\cite{SW25}.

\begin{definition}[Assumption 4.1 in \cite{SW25}]\label{def:se-condition}
Let $A \in \R^{n \times n}$ be a symmetric matrix. A sampling matrix $\bS$ satisfies the \emph{subspace embedding condition} for $A$ if for every $\lambda \geq L$, $\bS$ is a $\min(L/\lambda, 1/10)$-distortion subspace embedding on the span of the eigenvectors of $A$ with eigenvalue of magnitude at least $\lambda$.
\end{definition}

Note that Event $\calbE_1$ states that $\bS$ satisfies the subspace embedding condition for $A'$. We start with the lower bound on the eigenvalues, which we take directly from~\cite{SW25}.
\begin{lemma}[Lemma 5.5 in~\cite{SW25}]\label{lem:outer-lb} For any symmetric matrix $A \in \R^{n \times n}$ with all non-zero eigenvalues of magnitude at least $L$, if $\bS$ satisfies the subspace embedding condition for $A$, then we have that for all $i$ where $\lambda_i(A) > 0$,
\[ \lambda_i(\bS A \bS^{\intercal}) \geq \lambda_i(A) - 51L.\]
\end{lemma}

Now we need to upper bound the eigenvalues of $\bS A'_H \bS^{\intercal}$. As in~\cite{SW25}, we start with a lemma that upper bounds the largest eigenvalue $\lambda_{\max}$, which we will plug into the Courant-Fischer theorem to upper bound all positive eigenvalues. Our Lemma \ref{lem:outer-top-ub} follows the same structure as Lemma 5.6 in~\cite{SW25}, but we improve the final bound. The Lemma starts by relating the top eigenvalue of $\bS A'_H \bS^{\intercal}$ to the spectral norm of a matrix $M$, whose entries correspond to the inner products between the eigenvectors of $A'_H$ under the subspace embedding $\bS$. Compared to~\cite{SW25}, we prove a tighter $O(L)$ bound on the spectral norm of $M$.

\begin{lemma}\label{lem:outer-top-ub}For any symmetric matrix $A \in \R^{n \times n}$ whose non-zero eigenvalues are all at least $L$, if $\bS$ satisfies the subspace embedding condition for $A$, then
\[ \lambda_{\max}(\bS A\bS^{\intercal}) \leq \lambda_{\max}(A) + 160L.\]
\end{lemma}
\begin{proof}
We first assume that $\lambda_1 \geq 1600L$, and handle the case $\lambda_1 < 1600L$ at the end of the proof. Note that $A$ is PSD, so its eigendecomposition $A = U\Lambda U^{\intercal}$ allows us to reduce $\bS A \bS^{\intercal} $ into $\bS U \Lambda (\bS U)^{\intercal}$. Now we express the largest eigenvalue in terms of the squared spectral norm of $\bS U \Lambda^{1/2}$, where $\Lambda^{1/2}$ is a diagonal matrix containing the square root of the magnitude of the eigenvalues. Writing $\lambda_{\max}(\bS A \bS^{\intercal}) = \max_{\|x\|_2 = 1} \|\bS U\Lambda^{1/2}x\|_2^2$, we can then split $\|\bS U\Lambda^{1/2}x\|_2^2$ into $\|\sum_{i=1}^{\lceil \log_2(\lambda_1/L) \rceil}\bS U_i\Lambda^{1/2}_i x_i\|_2^2$ where $U_i$ is the matrix containing the columns (eigenvectors) of $U$ with eigenvalues in $(\lambda_1/2^i, \lambda_1/2^{i-1}]$ (for the last $i$, in $[L, \lambda_1/2^{i-1}]$), and is set to $0$ elsewhere, $\Lambda_i$ contains the corresponding eigenvalues of $A$ and is set to $0$ elsewhere, and $x_i$ contains the entries of $x$ whose index corresponds to the non-zero columns of $U_i$. Letting $r = \lceil \log_2(\lambda_1/L) \rceil$, we can bound the Rayleigh quotient by
\begin{align*}
\|\bS U\Lambda^{1/2}x\|_2^2 &= \|\sum_{i=1}^{r} \bS U_i\Lambda^{1/2}_i x_i\|_2^2 = \sum_{i=1}^{r}  \| \bS U_i\Lambda^{1/2}_i x_i\|_2^2 + \sum_{i \neq j} \la \bS U_i\Lambda^{1/2}_i x_i,  \bS U_j\Lambda^{1/2}_j x_j\ra 
\end{align*}
Now we bound the sum by placing its terms into a matrix $M$ and bounding the spectral norm, which corresponds to finding the maximizing setting of $x$. Before we do so, we first need to bound the sum's terms. First, observe that for all $i \in [r]$, $\bS$ is a $\frac{2^{i} L}{\lambda_1}$-distortion subspace embedding on $U_i$, $U_i \Lambda_i^{1/2}$, and  $[U_i | U_j]$ for $j\leq i$ (by Definition~\ref{def:se-condition} with $\lambda = \max(L, \lambda_1/2^i)$, since $\min(L/\lambda, 1/10) \leq 2^iL/\lambda_1$). For $j \leq i$ (the case $j > i$ is symmetric), a short calculation gives 
\begin{align*}
    \left \| \left (\Lambda^{1/2}_i \left ( \bS U_i \right)^{\intercal} \right )\left (\Lambda^{1/2}_j \left ( \bS U_j \right)^{\intercal} \right )^{\intercal} - \left (\Lambda^{1/2}_i U_i^{\intercal} \right )\left (\Lambda^{1/2}_j U_j^{\intercal}\right )^{\intercal} \right \|_2 
    &\leq \frac{2^{i}L}{\lambda_1}  \left \|\Lambda^{1/2}_i U_i^{\intercal}\right \|_2 \left \| \Lambda^{1/2}_j U_j^{\intercal}\right \|_2 \\
    &\leq 2\sqrt{2}^{|i-j|}L
\end{align*}
which, since $U_i$ and $U_j$ are orthogonal, implies that 
\begin{align*}
    \left \| \left (\Lambda^{1/2}_i \left ( \bS U_i \right)^{\intercal} \right )\left (\Lambda^{1/2}_j \left ( \bS U_j \right)^{\intercal} \right )^{\intercal} \right \|_2 \leq 2\sqrt{2}^{|i-j|}L
\end{align*}
On the other hand, when $i=j$, the above expressions simplify down to
\begin{align*}
    \left \| \left (\Lambda^{1/2}_i \left ( \bS U_i \right)^{\intercal} \right )\left (\Lambda^{1/2}_i \left ( \bS U_i \right)^{\intercal} \right )^{\intercal} - \left (\Lambda^{1/2}_i U_i^{\intercal} \right )\left (\Lambda^{1/2}_i U_i^{\intercal}\right )^{\intercal} \right \|_2
    &\leq \frac{2^{i}L}{\lambda_1}  \left \|\Lambda^{1/2}_i U_i^{\intercal} \right \|_2^2 \\
    &\leq 2L
\end{align*}
which by the triangle inequality implies that  
\begin{align*}
    \left \| \left ( \Lambda^{1/2}_i \left ( \bS U_i \right)^{\intercal} \right )\left ( \Lambda^{1/2}_i \left ( \bS U_i \right)^{\intercal}\right )^{\intercal}\right \|_2 \leq 2L + \frac{\lambda_1}{2^{i-1}}
\end{align*}
Applying the bounds to the sum, we can factor out the $2L$ term to get 
\begin{align*}
\|\bS U\Lambda^{1/2}x\|_2^2 &\leq 2L + \sum_{i=1}^{r} \frac{\lambda_1}{2^{i-1}} \|x_i\|_2^2 + \sum_{i \neq j} 2L \cdot \sqrt{2}^{|i-j|} \|x_i\|_2 \|x_j\|_2
\end{align*}

Now let $M$ be the symmetric matrix where $M_{i,i} = \lambda_1/2^{i-1}$ and $M_{i,j} = 2L \cdot \sqrt{2}^{|i-j|}$ for $i \neq j$. Since $M$ has non-negative entries, the previous display gives $\lambda_{\max}(\bS A\bS^{\intercal}) \leq 2L + \|M\|_2$. Consider computing the Rayleigh quotient of $M$ given a unit vector $x$, which we express as a linear combination of two vectors, $e_1$ and $y$ where $y$ is an arbitrary unit vector orthogonal to $e_1$. Let $x = \alpha e_1 + \beta y$ for scalars $\alpha, \beta \in \R$  such that $\alpha^2 + \beta^2 = 1$. Observe that the spectral norm of $M$ can be expressed as 
\[ \la (\alpha e_1 + \beta y), M (\alpha e_1 + \beta y)\ra  \leq \alpha^2 M_{1,1}  + 2|\alpha \beta| \|M_{1,-1}\|_2 + \beta^2\|M_{-1,-1}\|_2 \]
where $M_{-1,-1}$ is the sub-matrix of $M$ that excludes the first row and column while $M_{1,-1}$ is the first row of $M$ excluding the first coordinate. Hence $\|M\|_2$ is at most the largest eigenvalue of the following $2 \times 2$ matrix 
\[B = \begin{bmatrix}
   M_{1,1} & \|M_{1,-1}\|_2\\
    \|M_{-1,1}\|_2 & \|M_{-1,-1}\|_2
\end{bmatrix}
\]
The largest eigenvalue of this $2\times 2$ matrix is 
\begin{align} \frac{\Tr(B) + \sqrt{\Tr(B)^2 - 4\det(B)}}{2} = \frac{M_{1,1} + \|M_{-1,-1}\|_2 + \sqrt{(M_{1,1} - \|M_{-1,-1}\|_2)^2 + 4\|M_{1,-1}\|_2^2}}{2} \label{eq:5}\end{align}
Now we need to bound $\|M_{1,-1}\|_2$ and $\|M_{-1,-1}\|_2$. By construction $M_{1,1} = \lambda_1$. The first row norm $\|M_{1,-1}\|_2^2$ is bounded by $ \sum_{i=2}^{r}\left ( 2L\sqrt{2}^{|i-1|}\right)^2 \leq 4L^2 \sum_{i=1}^{r-1}2^i \leq 8L \lambda_1$. We bound the norm of the symmetric sub-matrix $\|M_{-1,-1}\|_2$ via the maximum absolute row sum, $\|M_{-1,-1}\|_2 \leq \max_{k \geq 2}\sum_{i=2}^{r} | M_{k,i} | \leq \frac{\lambda_1}{2} + 2\sum_{i=1}^{r-2} 2L \cdot \sqrt{2}^{|i|} \leq \frac{\lambda_1}{2} + 10\sqrt{\lambda_1\cdot L}$. For $L \leq \lambda_1/1600$, this is at most $3\lambda_1/4$. Plugging these values back into (\ref{eq:5}) and simplifying yields  
\[ \frac{\frac{7\lambda_1}{4} + \sqrt{\frac{\lambda_1^2}{16} + 32 L \lambda_1}}{2} \leq \lambda_1 +  32\cdot L. \]
Hence, if $L \leq \lambda_1/1600$, then $\lambda_{\max}(\bS A\bS^{\intercal}) \leq 2L + \|M\|_2 \leq \lambda_1 + 34L$. Otherwise, $\lambda_1 < 1600L$, and Definition~\ref{def:se-condition} with $\lambda = L$ makes $\bS$ a $1/10$-distortion subspace embedding on the span of the eigenvectors of $A$ with nonzero eigenvalues, so $\lambda_{\max}(\bS A\bS^{\intercal}) = \max_{\|x\|_2 = 1}\|\bS U\Lambda^{1/2}x\|_2^2 \leq \frac{11}{10}\max_{\|x\|_2 = 1}\|U\Lambda^{1/2}x\|_2^2 = \frac{11}{10}\lambda_1 < \lambda_1 + 160L$. In both cases the bound holds, concluding the proof of the lemma.
\end{proof}
Following the approach of~\cite{SW25}, we plug Lemma~\ref{lem:outer-top-ub} into the Courant-Fischer min-max theorem to bound all positive eigenvalues of $\bS A \bS^{\intercal}$.

\begin{lemma}\label{lem:outer-ub} For any symmetric matrix $A \in \R^{n \times n}$ with all non-zero eigenvalues of magnitude at least $L$, if $\bS$ satisfies the subspace embedding condition for $A$, then we have that for all $i$ where $\lambda_i(A) > 0$,
\[ \lambda_i(\bS A \bS^{\intercal}) \leq \lambda_i(A) + 160L\]
\end{lemma}
\begin{proof}
Since we only need to bound the positive eigenvalues of $A$, we can decompose the matrix into its positive and negative semi-definite components. Let $A = A_P - A_N$, where $A_P = U_P\Lambda_P U_P^{\intercal}$ and $A_N = U_N \Lambda_N U_N^{\intercal}$ are both positive semi-definite (PSD) matrices, and $\Lambda_N$ contains the absolute values of the negative eigenvalues of $A$. Since $\bS A_N\bS^{\intercal}$ is PSD, we have $\bS A\bS^{\intercal} \preceq \bS A_P \bS^{\intercal}$, so $\lambda_i(\bS A\bS^{\intercal}) \leq \lambda_i(\bS A_P\bS^{\intercal})$ for all $i$ by Weyl's inequality~\cite{W12}, while $\lambda_i(A_P) = \lambda_i(A)$ whenever $\lambda_i(A) > 0$. Moreover, $\bS$ satisfies the subspace embedding condition for $A_P$, since the eigenvectors of $A_P$ with non-zero eigenvalues are eigenvectors of $A$ with the same eigenvalues. For the remainder of the proof, we can therefore assume without loss of generality that $A$ is PSD. 

Let $A_{-i}$ denote the matrix $A$ with its top $i-1$ eigenvalues zeroed out. By construction, the largest eigenvalue of $A_{-i}$ is exactly $\lambda_i(A)$. Furthermore, let $T_i$ denote the orthogonal complement of the subspace spanned by the top $i-1$ eigenvectors of $A$. Note that $T_i$ has dimension $n-i+1$. We can now bound the $i$-th eigenvalue of the sampled matrix using Courant-Fischer. Because $A$ is PSD, the non-zero eigenvalues of $\bS A \bS^{\intercal}$ are identical to those of $A^{1/2}\bS^{\intercal} \bS A^{1/2}$. Applying Courant-Fischer and choosing $T_i$ as the subspace, we obtain:
\begin{align*}
    \lambda_i (\bS A \bS^{\intercal}) &= \lambda_i (A^{1/2}\bS^{\intercal}  \bS A^{1/2})\\
    &= \min_{\substack{W \subset \R^n\\\dim(W) = n-i+1}} \max_{\substack{x \in W\\ \|x\|_2=1}} x^{\intercal}A^{1/2}\bS^{\intercal}  \bS A^{1/2}x\\
    &\leq \max_{\substack{x \in T_i \\ \|x\|_2=1}} x^{\intercal}A^{1/2}\bS^{\intercal}  \bS A^{1/2}x\\
    &= \max_{\substack{x \in T_i\\ \|x\|_2=1}} x^{\intercal}A_{-i}^{1/2}\bS^{\intercal}  \bS A_{-i}^{1/2}x\\
    &\leq \max_{\substack{x \in \R^n \\ \|x\|_2=1}} x^{\intercal}A_{-i}^{1/2}\bS^{\intercal}  \bS A_{-i}^{1/2}x\\
    &= \lambda_{\max}(\bS A_{-i}\bS^{\intercal})
\end{align*}

Since the nonzero eigenvectors of $A_{-i}$ are a subset of the non-zero eigenvectors of $A$, with the same eigenvalues, $\bS$ also satisfies the subspace embedding condition for $A_{-i}$. Since $A_{-i}$ is PSD and its non-zero eigenvalues are at least $L$, we can apply Lemma~\ref{lem:outer-top-ub} to the matrix $A_{-i}$, which yields:
\[ \lambda_{\max}(\bS A_{-i}\bS^{\intercal}) \leq \lambda_{\max}(A_{-i}) + 160L = \lambda_i(A) + 160L. \]
Combining this with the Courant-Fischer bound completes the proof.
\end{proof}
\paragraph{Proof of Lemma~\ref{lem:outer-A'}}
Every eigenvector of $A'_H$ with a non-zero eigenvalue is an eigenvector of $A'$ with the same eigenvalue, and all non-zero eigenvalues of $A'_H$ have magnitude at least $L$. By event $\calbE_1$, $\bS$ satisfies the subspace embedding condition for $A'$, so it also satisfies it for $A'_H$, and for $-A'_H$. As in the proof of Theorem 5.8 in~\cite{SW25}, where the spectrum of $\bS A'_H\bS^{\intercal}$ is likewise padded with $n - |\bS|$ zeros, applying Lemmas~\ref{lem:outer-lb} and~\ref{lem:outer-ub} to $A'_H$ and to $-A'_H$ gives $\vert \lambda_i(\bS A'_H \bS^{\intercal}) - \lambda_i(A'_H)\vert \leq 160L$ for all $i$ with $\lambda_i(A'_H) \neq 0$. For the remaining $i$, $\lambda_i(\bS A'_H \bS^{\intercal}) = 0$ as well: writing $A'_H = A_P - A_N$ as in the proof of Lemma~\ref{lem:outer-ub}, $\bS A'_H\bS^{\intercal} \preceq \bS A_P\bS^{\intercal}$ has at most $\rank(A_P)$ positive eigenvalues by Weyl's inequality, and similarly at most $\rank(A_N)$ negative eigenvalues. This concludes the proof of the lemma.
\subsection{Proof of Claims~\ref{clm:entry-bound} and~\ref{clm:event-4}: Entries and Row Norms of $\bS A'\bS^{\intercal}$}\label{sec:event-4}
\begin{proof}[Proof of Claim~\ref{clm:entry-bound}]
When $A'_{i,j}=0$ the claim holds trivially; in particular, it holds for $i = j$, since $A'$ has zero diagonal by definition~(\ref{eq:zeroing-condition}). Now suppose $A'_{ij} \neq 0$. Then $i \neq j$, and by~(\ref{eq:zeroing-condition}), we have that $|A_{ij}| < \frac{2\|A_i\|_2\|A_j\|_2}{\eps\|A\|_F}$.Combining this with $\sqrt{p_ip_j} \geq \frac{s\|A_i\|_2\|A_j\|_2}{\|A\|_F^2}$ gives the claim.\footnote{Algorithm~\ref{fig:alg} sets $p_i = s\|A_i\|_2^2/\|A\|_F^2$, but here and in the proof of Claim~\ref{clm:event-4} we only use the lower bound $p_i \geq s\|A_i\|_2^2/\|A\|_F^2$, so the analysis should also apply when the row norms are over-estimated, as in Remark~\ref{rem:bounded-entry}.}
\end{proof}

We now prove a bound on the maximum row norm of $\bS A' \bS^{\intercal}$. The proof follows the same general structure as the proof of Lemma~\ref{lem:submatrix-column-norm} where we first bound the probability of an individual row being too large and then union bound over just the sampled rows. However, $\bS$ determines both the sampled rows and the sampled columns, so the set of rows we union bound over is not independent of their norms. We avoid this with the observation that, since $A'$ has zero diagonal, a row of $\bS A'\bS^{\intercal}$ does not depend on whether that row itself is sampled. Thus the probability that row $i$ is both sampled and large is $p_i$ times the probability that it is large, and the union bound only costs a factor of $\sum_{i} p_i = s$ rather than $n$.

\begin{proof}[Proof of Claim~\ref{clm:event-4}]
Let $H := A'$, which has zero diagonal by definition~(\ref{eq:zeroing-condition}), so that
\[ \max_i \sum_{j}\left(\bS A'\bS^{\intercal}\right)_{ij}^2 = \max_i \|(\bS H\bS^{\intercal})_i\|_2^2. \]

For each $i \in [n]$, let
\[\bG_i := \frac{1}{p_i}\sum_{j\neq i} \bdelta_j \frac{H_{ij}^2}{p_j}.\]
Since $H$ has an all-zero diagonal, when $\bS$ samples row $i$, $\bG_i$ is exactly the squared norm of the row of $\bS H\bS^{\intercal}$ corresponding to row $i$ of $A$. Moreover, $\bG_i$ depends only on $\{\bdelta_j\}_{j \neq i}$, so it is independent of $\bdelta_i$.
Since $\|H_i\|_2 \leq \|A_i\|_2$ and $p_i \geq s\|A_i\|_2^2/\|A\|_F^2$, the expected squared norm of each row is bounded by
\[ \Ex_{\bS}[\bG_i] = \frac{\|H_i\|_2^2}{p_i} \leq \frac{\|A\|_F^2}{s} \leq \frac{\eps^2\|A\|_F^2}{c\log(1/\eps)}. \]
We apply Bernstein's inequality to $\bG_i - \E[\bG_i] = \sum_{j \neq i} (\bdelta_j - p_j)\frac{H_{ij}^2}{p_ip_j}$, which is a sum of independent, mean-zero random variables over the draw of $\bS$. By Claim~\ref{clm:entry-bound}, each of them is bounded in absolute value by
\[ \frac{H_{ij}^2}{p_ip_j} \leq \frac{4\eps^2\|A\|_F^2}{c^2\log^2(1/\eps)}. \]
The variance is then at most
\[ \Var(\bG_i) \leq \sum_{j \neq i} p_j\frac{H_{ij}^4}{p^2_i p^2_j} \leq \max_j \frac{H_{ij}^2}{p_i p_j} \cdot \sum_{j \neq i} \frac{H_{ij}^2}{p_i} \leq \frac{4\eps^2\|A\|_F^2}{c^2\log^2(1/\eps)} \cdot \frac{\eps^2\|A\|_F^2}{c\log(1/\eps)}. \]
For any choice of $t \geq \frac{\eps^2\|A\|_F^2}{c\log(1/\eps)}$, the variance is thus at most $\frac{4\eps^2\|A\|_F^2}{c^2\log^2(1/\eps)} \cdot t$, so by Bernstein's inequality,
\[ \Pr_{\bS}\left[\bG_i - \E[\bG_i] \geq t\right] \leq \exp\left(-\frac{3c^2\log^2(1/\eps)}{32\,\eps^2\|A\|_F^2}\cdot t\right). \]
Since $\E[\bG_i] \leq \frac{\eps^2\|A\|_F^2}{c\log(1/\eps)}$, taking $t = \frac{900\,\eps^2\|A\|_F^2}{c\log(1/\eps)}$ gives
\[ \Pr_{\bS}\left[\bG_i > \frac{1000\,\eps^2\|A\|_F^2}{c\log(1/\eps)}\right] \leq \exp\left(-80c\log(1/\eps)\right) = \eps^{80c}. \]

Event $\calbE_4$ fails only if some row $i$ is both sampled and has $\bG_i > \frac{1000\,\eps^2\|A\|_F^2}{c\log(1/\eps)}$. Rather than union bounding over all $n$ rows of $A$, we weight each row by its probability of being sampled. Since $\bG_i$ is independent of $\bdelta_i$ and $\sum_{i \in [n]} p_i = s$,
\begin{align*}
\Pr_{\bS}\left[\exists i \in [n] : \bdelta_i = 1 \text{ and } \bG_i > \frac{1000\,\eps^2\|A\|_F^2}{c\log(1/\eps)}\right]
&\leq \sum_{i \in [n]} \Pr_{\bS}[\bdelta_i = 1] \cdot \Pr_{\bS}\left[\bG_i > \frac{1000\,\eps^2\|A\|_F^2}{c\log(1/\eps)}\right] \\
&\leq s\,\eps^{80c} \leq 0.05,
\end{align*}
where the last step holds for sufficiently large $c$. We conclude that event $\calbE_4$ occurs with probability at least $0.95$.
\end{proof}

\section{Proof of Lemma \ref{lem:reg-sub-sample}: Regularized Sub-Sampling}\label{sec:reg}

In this section, we prove Lemma~\ref{lem:reg-sub-sample}, which we restate below for convenience.
\regsubsample*
Throughout this section, $\bS$ is fixed such that the conclusions of Lemma~\ref{lem:submatrix} hold. Note that the matrix $\bS A'\bS^{\intercal}$ is a symmetric matrix with zero-diagonal and 
its entries and squared row norms satisfy
\[ \max_{i,j}|(\bS A'\bS^{\intercal})_{ij}| \leq \frac{2\eps\|A\|_F}{c\log(1/\eps)} \qquad\text{and}\qquad \max_i \sum_{j} (\bS A'\bS^{\intercal})_{ij}^2 \leq \frac{1000\,\eps^2\|A\|_F^2}{c\log(1/\eps)}. \]
In order to simplify the analysis, we rescale $\bS A'\bS^{\intercal}$ so that the error bound of Lemma~\ref{lem:reg-sub-sample} becomes $\log(1/\eps)$,
\[ X = \frac{\log(1/\eps)}{\eps\|A\|_F}\,\bS A'\bS^{\intercal}. \]
Thus for $c \geq 1000$, we have that $X$ is an $|\bS|\times |\bS|$ symmetric matrix with zero diagonal, with entries in $[-1,1]$, and maximum squared row norm at most $\log(1/\eps)$. To simplify the notation, we let $\ell = \log\log(1/\eps)$ (at least $1$ for $\eps \leq \eps_0$) so that $q = c_q\ell^4/\log(1/\eps)$.
We write $\wt\bM$ for the output $\bM$ of \RegSub{} after rescaling in the same manner as $X$. In order to prove Lemma \ref{lem:reg-sub-sample}, we will need to show that with probability at least $0.97$ we have $\|X - \wt\bM\|_2 \leq \log(1/\eps)$.
On the normalized matrix $X$, the regularization steps in \RegSub{} proceed as follows:
\begin{itemize}
    \item An entry $(i,j)$ is \emph{heavy} if $|X_{ij}| > c_e\sqrt{q}$, and \emph{light} otherwise.
    \item The \emph{row rule} flags row $i$ if its sampled heavy entries have squared norm more than $c_rq\log(1/\eps)$.
    \item The \emph{cluster rule} flags a set $U$ of unflagged rows with $|U| \leq t_0 = c_t\sqrt{\log(1/\eps)/q}$ such that $\bG_H[U]$ is connected and has at least $4qt_0|U|$ edges, where $\bG_H$ is the graph induced by the sampled heavy entries.
\end{itemize}
We have that $\wt\bM_{ij} = X_{ij}/q$ if $\bxi_{ij} = 1$ and $(i,j)$ is light or $i,j \notin \bF$, and $\wt\bM_{ij} = 0$ otherwise.
\paragraph{Overview} One could directly try to analyze the uniform sub-sampling without any regularization by applying the bound of Bandeira and van Handel (Corollary~\ref{cor:bvh}) to the error matrix $X - \frac1q\,\bxi\circ X$. Its entries are independent and centered, and the bound has two terms: a variance term $\sigma$, the square root of the largest expected squared norm of a row, and a maximum-entry term $\sigma_*\sqrt{\log|\bS|}$, where $\sigma_*$ is the largest magnitude of an entry. Every row of $X$ has squared norm at most $\log(1/\eps)$, so the variance term is at most $\sqrt{\log(1/\eps)/q}$, which is $O(\log(1/\eps))$ for every $q \gtrsim 1/\log(1/\eps)$. The problem is the maximum-entry term. An entry of constant magnitude is rescaled by $1/q$, so this term can be of order $\sqrt{\log|\bS|}/q$, and since $\log|\bS|$ can be of order $\log(1/\eps)$, it is $O(\log(1/\eps))$ only when $q \gtrsim 1/\sqrt{\log(1/\eps)}$. Regularization removes this bottleneck. We show that the error of \RegSub{} is $O(\ell\log(1/\eps)/(q\log(1/\eps))^{1/4}) = O(\log(1/\eps)/c_q^{1/4})$, which is at most $\log(1/\eps)$ for a sufficiently large constant $c_q$.

The maximum-entry term comes from the largest entries of $X$, so the algorithm treats the heavy entries, those larger than $c_e\sqrt{q}$, separately. Since every row has squared norm at most $\log(1/\eps)$, each row contains fewer than $\log(1/\eps)/q$ heavy entries, so the sampled heavy entries form a sparse random matrix. As for sparse random graphs~\cite{FO05,LLV17}, its spectral norm is controlled once a few atypical rows are removed: rows whose sampled heavy entries have overly large norm, and small connected sets of rows which are overly dense. 

 We start by splitting $X$ into a matrix $W$ consisting of the heavy parts and a matrix $R$ consisting of the light parts, as in \RegSub{}:
\[ W_{ij} = X_{ij}\,\ind\{|X_{ij}| > c_e\sqrt{q}\}, \qquad R = X - W. \]
Let $\wh\bW = \bxi \circ W$ be the sampled heavy entries, where $\bxi$ is symmetric with zero diagonal. The threshold $c_e\sqrt{q}$ is chosen so that a light entry rescaled by $1/q$ is $O(1/\sqrt{q})$, allowing us to use the bound of Bandeira and van Handel (Lemma~\ref{lem:reg-light}).

Now that we have split $X$ into heavy and light entries, we introduce the following graph notation, which will be useful in the analysis. Let $G$ be the graph on $[|\bS|]$ with an edge $\{i,j\}$ whenever $W_{ij} \neq 0$, and let $\bG_H$ be the graph with an edge $\{i,j\}$ whenever $\wh\bW_{ij} \neq 0$, which is the graph of sampled heavy entries used by \RegSub{}.
\begin{itemize}
    \item The graph $G$ is fixed, since it only depends on $X$. Every edge of $G$ carries $W_{ij}^2 > c_e^2q \geq q$ of the squared norm of its row, which is at most $\log(1/\eps)$, so every vertex has fewer than $\log(1/\eps)/q = \log^2(1/\eps)/(c_q\ell^4) \leq \log^2(1/\eps)$ neighbors in $G$.
    \item The graph $\bG_H \subseteq G$ is random, and contains each edge of $G$ independently with probability $q$. In particular, every set which is connected in $\bG_H$ is also connected in $G$.
\end{itemize}
In this notation, the row rule flags row $i$ if $\|\wh\bW_i\|_2^2 > c_rq\log(1/\eps)$, and the cluster rule flags a set $U$ with $|U| \leq t_0$ which is connected in $\bG_H$ and spans at least $4qt_0|U|$ edges of $\bG_H$. The threshold of the row rule is $c_r$ times the largest possible expected squared norm of the sampled heavy entries of a row, and the threshold of the cluster rule is eight times the maximum expected number of sampled heavy entries per row in a set of at most $t_0$ rows.

Now we decompose the error into the three terms. Let $\ol{\bF} = [|\bS|]\setminus\bF$ be the rows which are not flagged, and $\bP = \diag(\ind\{i \notin \bF\})$. Then the rescaled output of \RegSub{} is
\[ \wt\bM = \frac1q\,\bxi\circ R + \frac1q\,\bP\wh\bW\bP, \]
and since $\bP W\bP - \frac1q\bP\wh\bW\bP = \frac1q\bP(qW - \wh\bW)\bP$, the error splits into three terms,
\begin{align}\label{eq:reg-error}
X - \wt\bM = \Big(R - \frac1q\,\bxi\circ R\Big) + \big(W - \bP W\bP\big) + \frac1q\,\bP\big(qW - \wh\bW\big)\bP.
\end{align}
We call them the \emph{light-entry error}, the \emph{regularization error} and the \emph{sampling error}, and bound each of them as follows.
\begin{itemize}
    \item The light-entry error is the error of sub-sampling the light entries, which are small enough to deal with using the bound of Bandeira and van Handel (Lemma~\ref{lem:reg-light}).
    \item The regularization error comes from removing the heavy entries in the flagged rows. It is large only if some row has many flagged neighbors, and the regularization process rarely flags a row (Lemma~\ref{lem:reg-bias} and Claims~\ref{clm:reg-deletion}, \ref{clm:reg-row} and \ref{clm:reg-cluster}).
    \item The sampling error is the error on the heavy entries of the rows which are not flagged. A converse of the expander mixing lemma due to Bilu and Linial~\cite{BL06} reduces bounding its spectral norm to bounding its row sums and its value on every cut $(U,V)$ by $O(\sqrt{|U||V|})$ times the target. For small cuts, this bound holds deterministically, since the row and cluster rules remove high degree vertices and small dense clusters. For large cuts, it follows from Bernstein's inequality and a union bound over connected cuts (Lemma~\ref{lem:reg-sampling} and Claims~\ref{clm:reg-reduction}--\ref{clm:reg-large}).
\end{itemize}

\begin{lemma}[Light-entry error]\label{lem:reg-light} With probability at least $0.99$, we have
\[\displaystyle \Big\|R - \frac1q\,\bxi\circ R\Big\|_2 \lsim \sqrt{\frac{\log(1/\eps)}{q}}.\]
\end{lemma}
We prove Lemma~\ref{lem:reg-light} in Section~\ref{sec:reg-light}.

\begin{lemma}[Regularization error]\label{lem:reg-bias}
If $c_q$ is sufficiently large, then with probability at least $0.99$, we have \[\displaystyle \|W - \bP W\bP\|_2 \lsim \frac{\log(1/\eps)}{(q\log(1/\eps))^{1/4}}.\]
\end{lemma}
We prove Lemma~\ref{lem:reg-bias} in Section~\ref{sec:reg-bias}.

\begin{lemma}[Sampling error]\label{lem:reg-sampling}
If $c_q$ is sufficiently large, then with probability at least $0.99$, we have \[\displaystyle \big\|\bP\big(\wh\bW - qW\big)\bP\big\|_2 \lsim (q\log(1/\eps))^{3/4}\,\ell.\]
\end{lemma}
We prove Lemma~\ref{lem:reg-sampling} in Section~\ref{sec:reg-sampling}.

\begin{proof}[Proof of Lemma~\ref{lem:reg-sub-sample} assuming Lemmas~\ref{lem:reg-light},~\ref{lem:reg-bias} and~\ref{lem:reg-sampling}]
The algorithm queries the entries with $\bxi_{ij} = 1$, of which there are $q|\bS|(|\bS|-1)/2 \leq q|\bS|^2/2$ in expectation.

By Lemma~\ref{lem:reg-light}, with probability at least $0.99$ the first term of~\eqref{eq:reg-error} is $O(\sqrt{\log(1/\eps)/q})$. By Lemmas~\ref{lem:reg-bias} and~\ref{lem:reg-sampling}, for $c_q$ sufficiently large, each of the other two terms is bounded with probability at least $0.99$. By a union bound, all three bounds hold with probability at least $0.97$, and then
\[ \|X - \wt\bM\|_2 \lsim \sqrt{\frac{\log(1/\eps)}{q}} + \frac{\log(1/\eps)}{(q\log(1/\eps))^{1/4}} + \frac{(q\log(1/\eps))^{3/4}\,\ell}{q} \lsim \frac{\ell\log(1/\eps)}{(q\log(1/\eps))^{1/4}} = \frac{\log(1/\eps)}{c_q^{1/4}}, \]
since $\sqrt{\log(1/\eps)/q} = \log(1/\eps)/(q\log(1/\eps))^{1/2}$, $(q\log(1/\eps))^{3/4}/q = \log(1/\eps)/(q\log(1/\eps))^{1/4}$, $q\log(1/\eps) \geq 1$ and $q\log(1/\eps) = c_q\ell^4$. The constant does not depend on $c_q$, so $\|X - \wt\bM\|_2 \leq \log(1/\eps)$ once $c_q$ is sufficiently large, which after rescaling the entries by $\eps\|A\|_F/\log(1/\eps)$ to remove the normalization, gives the conclusion of Lemma~\ref{lem:reg-sub-sample}.
\end{proof}

\subsection{Proof of Lemma~\ref{lem:reg-light}: Light-Entry Error}\label{sec:reg-light}

We use the following bound on the spectral norm of random matrices with independent entries, due to Bandeira and van Handel~\cite{BvH16}. Its key property is that it only incurs a $\sqrt{\log d}$ factor on the maximum entry and not on the maximum row norm.

\begin{theorem}[Corollary 3.12 in~\cite{BvH16}]\label{thm:bvh}
Let $\bX$ be a $d\times d$ symmetric matrix whose entries $\{\bX_{ij}\}_{i \leq j}$ are independent \emph{symmetric} random variables, and let
\[
  \tilde\sigma = \max_i \sqrt{\textstyle\sum_j \E[\bX_{ij}^2]},
  \qquad
  \tilde\sigma_{*} = \max_{ij}\|\bX_{ij}\|_\infty .
\]
Then for any $0<\eta\leq 1/2$ there exists a universal constant $\tilde c_\eta$ such that for every $t\geq 0$,
\[
  \Pr\big[\|\bX\|_2 \geq (1+\eta)\,2\tilde\sigma + t\big] \;\leq\; d\,e^{-t^2/\tilde c_\eta\tilde\sigma_{*}^2}.
\]
\end{theorem}

We use the following form of Theorem~\ref{thm:bvh}, which bounds the expected spectral norm and, by a symmetrization step, applies to matrices whose entries are not symmetrically distributed.

\begin{corollary}\label{cor:bvh}
Let $\bZ \in \R^{d\times d}$, $d \geq 2$, be a symmetric random matrix with zero diagonal and independent centered entries $\{\bZ_{ij}\}_{i<j}$, and let
\[
  \sigma^2 = \max_i \sum_j \E[\bZ_{ij}^2],
  \qquad
  \sigma_* = \max_{ij}\|\bZ_{ij}\|_\infty .
\]
Then $\E\|\bZ\|_2 = O\big(\sigma + \sigma_*\sqrt{\log d}\big)$.
\end{corollary}

\begin{proof}
Let $\bZ'$ be an independent copy of $\bZ$. Since $\E[\bZ'] = 0$, Jensen's inequality gives $\E\|\bZ\|_2 = \E\|\bZ - \E[\bZ']\|_2 \leq \E\|\bZ - \bZ'\|_2$. The matrix $\tilde\bZ = \bZ - \bZ'$ is symmetric with independent symmetrically distributed entries, and since $\bZ_{ij}, \bZ'_{ij}$ are independent and centered, $\E[\tilde\bZ_{ij}^2] = 2\E[\bZ_{ij}^2]$ and $\|\tilde\bZ_{ij}\|_\infty \leq 2\|\bZ_{ij}\|_\infty$. Hence $\tilde\sigma = \sqrt{2}\sigma$ and $\tilde\sigma_* \leq 2\sigma_*$. By Theorem~\ref{thm:bvh} applied to $\tilde\bZ$ with $\eta = 1/2$, $\Pr[\|\tilde\bZ\|_2 \geq 3\tilde\sigma + t] \leq d e^{-t^2/a^2}$ for all $t \geq 0$, where $a = \sqrt{\tilde c_{1/2}}\,\tilde\sigma_*$. Integrating this tail bound, and bounding the probability by $1$ for $t \leq a\sqrt{\log d}$,
\[ \E\|\tilde\bZ\|_2 \leq 3\tilde\sigma + a\sqrt{\log d} + \int_{a\sqrt{\log d}}^\infty d\, e^{-t^2/a^2} dt \leq 3\tilde\sigma + a\sqrt{\log d} + \frac{a}{2\sqrt{\log d}} \leq 3\tilde\sigma + 2a\sqrt{\log d}, \]
where the last step uses $d \geq 2$.
\end{proof}

\begin{proof}[Proof of Lemma~\ref{lem:reg-light}]
The matrix $\bZ = R - \frac1q\bxi\circ R$ is symmetric with zero diagonal, and its entries $\bZ_{ij} = (1 - \bxi_{ij}/q)R_{ij}$ for $i < j$ are independent and centered, with
\[ \E[\bZ_{ij}^2] = \Big(\frac1q - 1\Big)R_{ij}^2 \leq \frac{R_{ij}^2}{q} \qquad\text{and}\qquad |\bZ_{ij}| \leq \frac{|R_{ij}|}{q} \leq \frac{c_e}{\sqrt{q}}. \]
Since every row of $X$ has squared norm at most $\log(1/\eps)$, we have $\sigma^2 \leq \log(1/\eps)/q$. By Lemma~\ref{lem:submatrix}, $|\bS| \leq c_3s$, so $\log|\bS| \leq 3\log(1/\eps)$ for $\eps \leq \eps_0$, and hence $\sigma_*\sqrt{\log|\bS|} \lsim \sqrt{\log(1/\eps)/q}$. Corollary~\ref{cor:bvh} gives $\E\|\bZ\|_2 \lsim \sqrt{\log(1/\eps)/q}$, and by Markov's inequality, $\|\bZ\|_2 \leq 100\,\E\|\bZ\|_2 \lsim \sqrt{\log(1/\eps)/q}$ with probability at least $0.99$.
\end{proof}

\subsection{Proof of Lemma~\ref{lem:reg-bias}: Regularization Error}\label{sec:reg-bias}

We bound the regularization error by bounding the number of flagged neighbors of each row in $G$.
The union bounds in this section and the next only range over rows $i$ whose corresponding vertices are connected in the fixed graph $G$, while the algorithm checks connectivity in the random graph $\bG_H \subseteq G$.
The following fact counts the number of connected sets of $G$ and we include a short proof for completeness.

\begin{fact}\label{fact:reg-connected}
Let $G$ be a graph with maximum degree less than $d_{\max}$. For every vertex $v$, the number of $t$-vertex sets $U$ such that $v \in U$ and $G[U]$ is connected is at most $(4d_{\max})^{t-1}$.
\end{fact}
\begin{proof}
Every such $U$ has a spanning tree rooted at $v$, which we view as an ordered tree by ordering the children of each vertex by their labels. There are at most $\frac{1}{t}\binom{2t-2}{t-1} \leq 4^{t-1}$ ordered rooted trees on $t$ vertices, and given the tree, $U$ is determined by specifying each of the $t-1$ non-root vertices as one of the fewer than $d_{\max}$ neighbors of its parent.
\end{proof}

\begin{claim}\label{clm:reg-deletion}
If every $v \in [|\bS|]$ has at most $k$ flagged neighbors in $G$, then $\|W - \bP W\bP\|_2 \leq 2\sqrt{k\log(1/\eps)}$.
\end{claim}
\begin{proof}
Ordering the indices as $(\bF, \ol{\bF})$, the matrix $W - \bP W\bP$ has blocks $W_{\bF\bF}$, $W_{\bF\ol{\bF}}$ and $W_{\ol{\bF}\bF}$, and a zero $\ol{\bF}\times\ol{\bF}$ block. Every row of $W_{\bF\bF}$ has at most $k$ non-zero entries and norm at most $\sqrt{\log(1/\eps)}$, so $\|W_{\bF\bF}\|_2 \leq \max_i \sum_j |(W_{\bF\bF})_{ij}| \leq \sqrt{k\log(1/\eps)}$. Every row of $W_{\ol{\bF}\bF}$ also has at most $k$ non-zero entries, so by Cauchy--Schwarz, for every $y \in \R^{\bF}$,
\[ \|W_{\ol{\bF}\bF}\,y\|_2^2 \leq k\sum_{j \in \ol{\bF}}\sum_{i \in \bF} W_{ji}^2y_i^2 \leq k\log(1/\eps)\|y\|_2^2, \]
and the off-diagonal blocks contribute $\|W_{\ol{\bF}\bF}\|_2 \leq \sqrt{k\log(1/\eps)}$.
\end{proof}

It remains to show that every row has few flagged neighbors. We bound each rule separately.

\begin{claim}[Row flags]\label{clm:reg-row}
If $c_q$ is sufficiently large, then with probability at least $1 - \eps$, every $v \in [|\bS|]$ has fewer than $2/q$ neighbors in $G$ which are flagged by the row rule.
\end{claim}
\begin{proof}
Fix $v$ and a set $T$ of $t$ neighbors of $v$ in $G$. If every row of $T$ is flagged by the row rule, then $\sum_{k \in T}\|\wh\bW_k\|_2^2 > c_rqt\log(1/\eps)$. The rows of $T$ share entries, so these norms are not independent. However, every sampled entry is counted at most twice in this sum, so
\[ \boldsymbol{\Sigma}_T = \sum_{\{k,j\} \in G,\ k \in T}\bxi_{kj}W_{kj}^2 > c_rqt\log(1/\eps)/2, \]
where the sum is over the edges of $G$ with an endpoint in $T$, and an edge with both endpoints in $T$ is counted once. Now $\boldsymbol{\Sigma}_T$ is a sum of independent terms in $[0,1]$ with $\E[\boldsymbol{\Sigma}_T] \leq q\sum_{k\in T}\|W_k\|_2^2 \leq qt\log(1/\eps) = \mu$.
A Chernoff bound with $1 + \delta = c_r/2$ gives
\[ \Pr\big[\boldsymbol{\Sigma}_T > c_rqt\log(1/\eps)/2\big] \leq \Big(\frac{e}{1+\delta}\Big)^{(1+\delta)\mu} = \Big(\frac{2e}{c_r}\Big)^{c_rqt\log(1/\eps)/2} \leq e^{-c_rqt\log(1/\eps)/2}, \]
where the last step uses $c_r \geq 2e^2$.
There are $|\bS|$ choices of $v$ and fewer than $\log^{2t}(1/\eps) = e^{2t\ell}$ choices of $T$, and $2\ell \leq c_rq\log(1/\eps)/4$ once $c_q$ is sufficiently large, so a union bound gives
\[ \Pr\big[\exists v \text{ with at least $t$ row-flagged neighbors}\big] \leq |\bS| e^{2t\ell - c_rqt\log(1/\eps)/2} \leq |\bS| e^{-c_rqt\log(1/\eps)/4}. \]
For $t = \lceil 1/q \rceil$, which is less than $2/q$ since $q < 1$ for $\eps \leq \eps_0$, and since $c_r$ is sufficiently large, the bound is at most $|\bS|\eps^4 \leq \eps$.
\end{proof}

\begin{claim}[Cluster flags]\label{clm:reg-cluster}
If $c_q$ is sufficiently large, then with probability at least $1 - \eps$, every $v \in [|\bS|]$ has fewer than $\sqrt{\log(1/\eps)/q}$ neighbors in $G$ which are flagged by the cluster rule.
\end{claim}
\begin{proof}
The cluster rule flags a whole set of rows at once, so several neighbors of a row $v$ may be flagged by the same set. If $v$ has many flagged neighbors from this rule, the sets that contain them must be large in total, and each must span unusually many sampled edges. We take a union bound over the families of sets that could do this. Each set is connected in $G$ and contains a neighbor of $v$, which limits the number of choices. For any fixed family, the sets are disjoint, so the probability that they all span enough sampled edges is the product of the probabilities for the individual sets.

We first describe the union bound. Fix a row $v$ and an integer $T \geq \sqrt{\log(1/\eps)/q}$. Consider every family of disjoint sets of total size $T$ in which each set contains a neighbor of $v$ in $G$, is connected in $G$, and has at most $t_0$ rows. For each such family, the event we include in the union bound is that \emph{every} set $U$ in the family spans at least $4qt_0|U|$ edges of $\bG_H$. We call such a set $U$ \emph{dense}.

To see why these events suffice, suppose that $v$ has at least $\sqrt{\log(1/\eps)/q}$ neighbors flagged by the cluster rule. Take all the sets flagged by that rule which contain a neighbor of $v$. They are disjoint because the rule only flags clusters of unflagged rows. Each has at most $t_0$ rows and is connected in $\bG_H$, hence also in $G$. Their total size is at least $\sqrt{\log(1/\eps)/q}$ because their union contains all these neighbors. Thus they form one of the families above, and the cluster rule guarantees that every set in this family is dense. In this way we can enumerate the families using $G$ alone and use the sampling only to bound the probability that they are all dense.

Fix $v$ and $T$. We count the families by encoding each one as a tree. In each set of the family, choose a neighbor of $v$ and a spanning tree of the set rooted at it, which exists since the set is connected in $G$. Joining the roots of these spanning trees to a new root gives a single tree on $T+1$ vertices, since the sets are disjoint. A depth-first traversal of this tree from the new root recovers the family: each set consists of the rows visited between a departure from the new root and the next return to it. So it suffices to count the depth-first traversals. A traversal crosses each of the $T$ edges twice, first from parent to child and later from child back to parent. The order of these crossings is determined by the positions of the $T$ parent-to-child crossings, giving at most $\binom{2T}{T} \leq 4^T$ choices. Given this order, every return to a parent is determined, and every move to a child goes either from the new root to a neighbor of $v$ or from a row to one of its neighbors in $G$. Since $G$ has maximum degree at most $\log^2(1/\eps)$, each move to a child has at most $\log^2(1/\eps)$ choices. Thus the number of families for $v$ of total size $T$ is at most
\[
4^T\big(\log^2(1/\eps)\big)^T = \big(4\log^2(1/\eps)\big)^T \leq e^{5\ell T}.
\]

Next fix a single set $U$ of $m \leq t_0$ rows. It spans at most $\binom{m}{2} \leq mt_0/2$ edges of $G$, each sampled independently with probability $q$. Thus $U$ spans at most $qt_0m/2$ sampled edges in expectation, and it must span at least $4qt_0m$ to be dense. By a Chernoff bound,
\[
\Pr[U \text{ is dense}] \leq (e/8)^{4qt_0m} \leq e^{-4qt_0m}.
\]
The density of $U$ depends only on the edges with both endpoints in $U$. For disjoint sets no internal edge is shared, so the events that they are dense are independent from one another. Multiplying the bound for a single set, the probability that every set of a fixed family is dense is at most $e^{-4qt_0T}$.

Finally, we sum over the row $v$, the total size $T$, and the families for that $v$ and $T$. The probability that some row has at least $\sqrt{\log(1/\eps)/q}$ neighbors flagged by the cluster rule is at most
\[
|\bS|\sum_{T \geq \sqrt{\log(1/\eps)/q}}
e^{5\ell T}\,e^{-4qt_0T}.
\]
Here $|\bS|$ counts the choices of $v$, $e^{5\ell T}$ bounds the number of families for fixed $v$ and $T$, and $e^{-4qt_0T}$ bounds the probability that every set in one such family is dense. For $c_q$ sufficiently large, $qt_0 = c_t\sqrt{c_q}\,\ell^2 \geq 5\ell$, so the summand is at most $e^{-3qt_0T}$. The resulting geometric series has ratio at most $1/2$. At the smallest size in the sum, $qt_0T \geq qt_0\sqrt{\log(1/\eps)/q} = c_t\log(1/\eps)$, which pays for the choice of $v$. Hence the failure probability is at most
\[
2|\bS|e^{-3c_t\log(1/\eps)} = 2|\bS|\eps^{3c_t} \leq \eps,
\]
using $|\bS| \leq \eps^{-3}$ and the choice of $c_t$.
\end{proof}

\begin{proof}[Proof of Lemma~\ref{lem:reg-bias}]
By Claim~\ref{clm:reg-deletion}, it suffices to show that every row has $O(k)$ flagged neighbors in $G$, where $k = \sqrt{\log(1/\eps)/q}$. Every flagged row is flagged either by the row rule or by the cluster rule, so we can count the two kinds of flagged neighbors separately.
\begin{itemize}
    \item By Claim~\ref{clm:reg-row}, with probability at least $1 - \eps$, every row has fewer than $2/q$ neighbors flagged by the row rule. This is at most $2k$, since $1/q = k/\sqrt{q\log(1/\eps)}$ and $q\log(1/\eps) = c_q\ell^4 \geq 1$.
    \item By Claim~\ref{clm:reg-cluster}, with probability at least $1 - \eps$, every row has fewer than $k$ neighbors flagged by the cluster rule.
\end{itemize}
By a union bound, with probability at least $1 - 2\eps \geq 0.99$, where the inequality holds for $\eps \leq \eps_0$, every row has fewer than $3k$ flagged neighbors in $G$. Then Claim~\ref{clm:reg-deletion} gives
\[ \|W - \bP W\bP\|_2 \leq 2\sqrt{3k\log(1/\eps)} = 2\sqrt{3}\,\frac{\log^{3/4}(1/\eps)}{q^{1/4}} = 2\sqrt{3}\,\frac{\log(1/\eps)}{(q\log(1/\eps))^{1/4}}. \qedhere\]
\end{proof}

\subsection{Proof of Lemma~\ref{lem:reg-sampling}: Sampling Error}\label{sec:reg-sampling}

Let $\bY = \bP(\wh\bW - qW)\bP$. It is symmetric with zero diagonal, $\bY_{ij} = (\bxi_{ij} - q)W_{ij}$ for $i,j \in \ol{\bF}$, and $\bY_{ij} = 0$ otherwise. In particular, $\bY$ vanishes outside of the edges of $G$. We bound $\|\bY\|_2$ using a converse of the expander mixing lemma, which is stated in terms of cuts. For a matrix $Y \in \R^{|\bS|\times |\bS|}$ and disjoint $U, V \subseteq [|\bS|]$, we call $(U,V)$ a \emph{cut} with \emph{value} $Y(U,V) = \sum_{i\in U,\,j\in V}Y_{ij}$ and \emph{size} $|U| + |V|$.

\begin{lemma}[Lemma 3.3 in~\cite{BL06}]\label{lem:bl}
Let $Y \in \R^{|\bS|\times |\bS|}$ be a symmetric matrix with zero diagonal such that every row of $Y$ has absolute sum at most $\rho$, and such that every non-empty cut $(U,V)$ satisfies $|Y(U,V)| \leq \alpha\sqrt{|U||V|}$. Then $\|Y\|_2 \lsim \alpha\big(1 + \log^+(\rho/\alpha)\big)$, where $\log^+ z = \max\{0, \log z\}$.
\end{lemma}
For completeness, we provide a proof of Lemma \ref{lem:bl} in Appendix~\ref{sec:bl-proof}.
Since a cut only involves disjoint sets $U$ and $V$, the hypothesis of Lemma~\ref{lem:bl} does not constrain the diagonal of $Y$, which is why the lemma requires a zero diagonal; $\bY$ has zero diagonal. Let $C \geq 1$ be a sufficiently large constant, which may depend on $c_e$, $c_r$ and $c_t$ but not on $c_q$. We apply Lemma~\ref{lem:bl} with $\alpha = 2C(q\log(1/\eps))^{3/4}$, so we need to bound the value of every cut of $\bY$. We first reduce to cuts which avoid the flagged rows and lie within a single connected part of $G$. A cut \emph{survives} if $U, V \subseteq \ol{\bF}$, and it is \emph{connected} if $G[U\cup V]$ is connected. The connected cuts are determined by $G$, while the surviving cuts depend on $\bxi$.

\begin{claim}\label{clm:reg-reduction}
If some cut has $|\bY(U,V)| > 2C(q\log(1/\eps))^{3/4}\sqrt{|U||V|}$, then some surviving connected cut does.
\end{claim}
\begin{proof}
Let $(U,V)$ be a cut which violates the bound.
\begin{itemize}
    \item Since $\bP$ zeros the flagged rows and columns, $\bY(U,V) = \bY(U\cap\ol{\bF}, V\cap\ol{\bF})$, while the right-hand side can only decrease, so the surviving cut $(U\cap\ol{\bF}, V\cap\ol{\bF})$ also violates the bound.
    \item Assume now that $(U,V)$ survives. Since $\bY$ vanishes outside of the edges of $G$, the value of $(U,V)$ is the sum of the values of its restrictions $(U\cap J, V\cap J)$ to the connected components $J$ of $G[U\cup V]$, and $\sum_J\sqrt{|U\cap J||V\cap J|} \leq \sqrt{|U||V|}$ by Cauchy--Schwarz. So one of these restrictions, which is connected and survives, also violates the bound.
\end{itemize}
\end{proof}

A cut is \emph{small} if its size is at most $t_0$ and \emph{large} otherwise. The cluster rule rules out small cuts which violate the bound, for every draw of $\bxi$.

\begin{claim}[Small cuts]\label{clm:reg-small}
For every draw of $\bxi$, every surviving small cut satisfies \[ |\bY(U,V)| \leq C(q\log(1/\eps))^{3/4}\sqrt{|U||V|}. \]
\end{claim}

For large cuts, we split the value of a cut according to the magnitude of the entries of $W$. For a cut $(U,V)$, let $\beta(U,V) = (q\log(1/\eps))^{1/4}\sqrt{|U||V|}/(|U|+|V|)$, and
\[ \bY_{\leq\beta}(U,V) = \sum_{\substack{i\in U,\,j\in V\\|W_{ij}| \leq \beta(U,V)}}\bY_{ij}, \qquad \qquad \bY_{>\beta}(U,V) = \sum_{\substack{i\in U,\,j\in V\\|W_{ij}| > \beta(U,V)}}\bY_{ij}. \]
The threshold $\beta(U,V)$ balances two bounds. An entry larger than $\beta(U,V)$ has absolute value at most its square divided by $\beta(U,V)$, so the row rule bounds the contribution of these entries deterministically by $O(q|U|\log(1/\eps)/\beta(U,V)) = O((q\log(1/\eps))^{3/4}\sqrt{|U||V|})$ when $|U| \leq |V|$. The entries which are at most $\beta(U,V)$ are small enough for Bernstein's inequality to give a tail bound of $e^{-\Omega(C\sqrt{q\log(1/\eps)}(|U|+|V|))}$, which pays for the union bound over large connected cuts. Since the two parts sum to $\bY(U,V)$, a large cut which violates the bound has $|\bY_{>\beta}(U,V)|$ or $|\bY_{\leq\beta}(U,V)|$ larger than $C(q\log(1/\eps))^{3/4}\sqrt{|U||V|}$. The row rule rules out the first case, for every draw of $\bxi$.

\begin{claim}[Large entries]\label{clm:reg-large-entries}
For every draw of $\bxi$, every surviving non-empty cut satisfies \[ |\bY_{>\beta}(U,V)| \leq C(q\log(1/\eps))^{3/4}\sqrt{|U||V|}. \]
\end{claim}

In the second case, the cut survives, so $\bY_{\leq\beta}(U,V) = \bZ_{\leq\beta}(U,V)$, where
\[ \bZ_{\leq\beta}(U,V) = \sum_{\substack{i\in U,\,j\in V\\|W_{ij}| \leq \beta(U,V)}}(\bxi_{ij} - q)W_{ij} \]
is the corresponding sum without the projection $\bP$. Since $\beta(U,V)$ only depends on $|U|$ and $|V|$, once the cut is fixed, $\bZ_{\leq\beta}(U,V)$ is a fixed sum of independent terms. We can therefore drop the requirement that the cut survives, so that we never condition on $\ol{\bF}$, and take a union bound over all large connected cuts. This is the only step which uses the randomness of $\bxi$.

\begin{claim}[Small entries of large cuts]\label{clm:reg-large}
If $c_q$ is sufficiently large, then
\[ \sum_{\text{large connected cuts}}\Pr\Big[|\bZ_{\leq\beta}(U,V)| > C(q\log(1/\eps))^{3/4}\sqrt{|U||V|}\Big] \leq \eps. \]
\end{claim}

\begin{proof}[Proof of Lemma~\ref{lem:reg-sampling} assuming Claims~\ref{clm:reg-reduction},~\ref{clm:reg-small},~\ref{clm:reg-large-entries} and~\ref{clm:reg-large}]
We prove Lemma~\ref{lem:reg-sampling} by applying Lemma \ref{lem:bl} to bound $\|\bY\|_2$. This leaves two remaining quantities to bound, the absolute row sums of $\bY$ and the value of every cut of $\bY$.

We start with the row sums. The flagged rows of $\bY$ are zero, so fix an unflagged row $i \in \ol{\bF}$. Every non-zero entry of row $i$ is heavy, that is, $|W_{ij}| > c_e\sqrt{q} \geq \sqrt{q}$, so $|W_{ij}| \leq W_{ij}^2/\sqrt{q}$. Moreover, $|\bxi_{ij} - q| \leq \bxi_{ij} + q$ and $\bxi_{ij}W_{ij}^2 = \wh\bW_{ij}^2$, since $\bxi_{ij} \in \{0,1\}$. Since row $i$ is not flagged by the row rule, $\|\wh\bW_i\|_2^2 \leq c_rq\log(1/\eps)$, and $\|W_i\|_2^2 \leq \log(1/\eps)$, so
\begin{align}\label{eq:reg-row-sum}
\sum_j|\bY_{ij}| \leq \frac{1}{\sqrt{q}}\sum_j(\bxi_{ij} + q)W_{ij}^2 = \frac{1}{\sqrt{q}}\Big(\|\wh\bW_i\|_2^2 + q\|W_i\|_2^2\Big) \leq (c_r + 1)\sqrt{q}\log(1/\eps).
\end{align}
Hence we can take $\rho = (c_r+1)\sqrt{q}\log(1/\eps)$.

Now we turn to the cuts. We show that with probability at least $1 - \eps$, every cut satisfies $|\bY(U,V)| \leq 2C(q\log(1/\eps))^{3/4}\sqrt{|U||V|}$. Suppose that some cut violates this bound. We follow the claims in order.
\begin{itemize}
    \item By Claim~\ref{clm:reg-reduction}, some surviving connected cut $(U,V)$ also violates the bound.
    \item By Claim~\ref{clm:reg-small}, small surviving cuts never violate the bound, so $(U,V)$ is large.
    \item The value of $(U,V)$ splits as $\bY(U,V) = \bY_{>\beta}(U,V) + \bY_{\leq\beta}(U,V)$. By Claim~\ref{clm:reg-large-entries}, the first part is at most $C(q\log(1/\eps))^{3/4}\sqrt{|U||V|}$ in magnitude, so the second part must exceed $C(q\log(1/\eps))^{3/4}\sqrt{|U||V|}$ in magnitude. Since the cut survives, the second part equals $\bZ_{\leq\beta}(U,V)$.
\end{itemize}
Therefore, if some cut violates the bound, there exists some large connected cut which satisfies $|\bZ_{\leq\beta}(U,V)| > C(q\log(1/\eps))^{3/4}\sqrt{|U||V|}$. By a union bound and Claim~\ref{clm:reg-large}, this happens with probability at most $\eps$.

Finally, we apply Lemma~\ref{lem:bl} with $\alpha = 2C(q\log(1/\eps))^{3/4}$ and $\rho = (c_r+1)\sqrt{q}\log(1/\eps)$. Their ratio is $\rho/\alpha \lsim (\log(1/\eps)/q)^{1/4} \leq \sqrt{\log(1/\eps)}$, where the last step uses $\log(1/\eps)/q = \log^2(1/\eps)/(c_q\ell^4) \leq \log^2(1/\eps)$. Hence $\log^+(\rho/\alpha) \leq \frac12\log\log(1/\eps) + O(1) \lsim \ell$, and with probability at least $1 - \eps \geq 0.99$,
\[ \|\bY\|_2 \lsim (q\log(1/\eps))^{3/4}(1 + \ell) \lsim (q\log(1/\eps))^{3/4}\,\ell, \]
where the last step uses $\ell \geq 1$.
\end{proof}

\subsubsection{Proof of Claim~\ref{clm:reg-small}}
On a surviving small cut, the two flagging rules give complementary bounds. The cluster rule bounds the number of sampled heavy entries crossing the cut, and the row rule bounds the sum of their squares. By Cauchy--Schwarz, these two bounds control the sum of their magnitudes.

Fix a surviving cut $(U,V)$ with $|U|+|V|\leq t_0$. By symmetry, we may assume $|U|\leq |V|$. Since every row on either side is unflagged, $\bY_{ij}=\wh\bW_{ij}-qW_{ij}$ for $i\in U$ and $j\in V$. Thus
\[
|\bY(U,V)| \leq \sum_{i\in U,\,j\in V}|\wh\bW_{ij}| + q\sum_{i\in U,\,j\in V}|W_{ij}|.
\]

We first count the nonzero entries in the sampled sum. Each corresponds to one edge of $\bG_H$ between $U$ and $V$. To apply the cluster rule, consider each connected component $J$ of $\bG_H[U\cup V]$. All its rows are unflagged, and $|J|\leq t_0$. If $J$ spanned at least $4qt_0|J|$ edges, the cluster rule could still flag it. Hence each component spans fewer than $4qt_0|J|$ edges when the algorithm stops. Every edge crossing the cut lies in one of these components, so the number of crossing edges is at most
\[
4qt_0(|U|+|V|) \leq 8qt_0|V| = 8c_t\sqrt{q\log(1/\eps)}\,|V|.
\]

For the sum of squares, it suffices to sum over the rows on the smaller side $U$. Each of these rows passed the row rule, so
\[
\sum_{i\in U,\,j\in V}\wh\bW_{ij}^2
\leq \sum_{i\in U}\|\wh\bW_i\|_2^2
\leq c_r q\log(1/\eps)\,|U|.
\]
Applying Cauchy--Schwarz to the nonzero entries crossing the cut now gives
\[
\sum_{i\in U,\,j\in V}|\wh\bW_{ij}|
\leq \sqrt{\big(8c_t\sqrt{q\log(1/\eps)}\,|V|\big)
           \big(c_r q\log(1/\eps)\,|U|\big)}
= \sqrt{8c_tc_r}\,(q\log(1/\eps))^{3/4}\sqrt{|U||V|}.
\]

It remains to bound the centering term. Every entry of $W$ has magnitude at most $1$, and the cut is small, so $\sqrt{|U||V|}\leq |U|+|V|\leq t_0$. It follows that
\[
q\sum_{i\in U,\,j\in V}|W_{ij}|
\leq q|U||V| \leq qt_0\sqrt{|U||V|}
= c_t(q\log(1/\eps))^{1/2}\sqrt{|U||V|}.
\]
Since $q\log(1/\eps)\geq 1$, we can bound the last expression by $c_t(q\log(1/\eps))^{3/4}\sqrt{|U||V|}$. Adding the two contributions gives the claim for $C\geq \sqrt{8c_tc_r}+c_t$.

\subsubsection{Proof of Claim~\ref{clm:reg-large-entries}}
The idea is to bound the large entries one row at a time. Above the threshold $\beta(U,V)$, the magnitude of an entry is at most its square divided by $\beta(U,V)$. This lets us use the row rule to bound the sampled entries and the squared row norms of $W$ to bound the centering term. We then sum over the smaller side of the cut.

Fix a surviving cut $(U,V)$ and write $\beta = \beta(U,V)$. If either side is empty, the cut has value zero. Otherwise, by symmetry we may assume $0 < |U| \leq |V|$. Since the cut survives, $\bY_{ij} = \wh\bW_{ij} - qW_{ij}$ for $i \in U$ and $j \in V$. Thus the contribution of the large entries is
\[
\bY_{>\beta}(U,V)
= \sum_{i\in U}\sum_{\substack{j\in V\\ |W_{ij}|>\beta}}
  (\bxi_{ij}-q)W_{ij}.
\]
Every term in this sum satisfies $|W_{ij}|\leq W_{ij}^2/\beta$. Applying the triangle inequality, then extending the sum of squares in each row to all columns, gives
\begin{align*}
|\bY_{>\beta}(U,V)|
&\leq \sum_{i\in U}\sum_{\substack{j\in V\\ |W_{ij}|>\beta}}
       (\bxi_{ij}+q)|W_{ij}| \\
&\leq \frac{1}{\beta}\sum_{i\in U}\sum_j (\bxi_{ij}+q)W_{ij}^2
 = \frac{1}{\beta}\sum_{i\in U}\big(\|\wh\bW_i\|_2^2+q\|W_i\|_2^2\big).
\end{align*}
For each $i\in U$, the row rule gives $\|\wh\bW_i\|_2^2\leq c_rq\log(1/\eps)$, and the squared row norm bound on $W$ gives $q\|W_i\|_2^2\leq q\log(1/\eps)$. Applying these bounds to the two terms in the sum and substituting the definition of $\beta$, we obtain
\begin{align*}
|\bY_{>\beta}(U,V)|
&\leq \frac{1}{\beta}\sum_{i\in U}\big(c_r q\log(1/\eps)+q\log(1/\eps)\big)
 = (c_r+1)q\log(1/\eps)\frac{|U|}{\beta} \\
&= (c_r+1)(q\log(1/\eps))^{3/4}\sqrt{|U||V|}\,\frac{|U|+|V|}{|V|} \\
&\leq 2(c_r+1)(q\log(1/\eps))^{3/4}\sqrt{|U||V|},
\end{align*}
where the last inequality uses $|U|\leq |V|$.

\subsubsection{Proof of Claim~\ref{clm:reg-large}}
The proof has two steps. We first use Bernstein's inequality to show that a fixed large connected cut of size $t$ violates the bound with probability $e^{-\Omega(\sqrt{q\log(1/\eps)}\,t)}$. Restricting to entries of magnitude at most $\beta(U,V)$ is what makes this tail strong enough even for unbalanced cuts. Then we take a union bound over the $|\bS|e^{O(t\ell)}$ connected cuts of size $t$. It succeeds since $\sqrt{q\log(1/\eps)} = \sqrt{c_q}\,\ell^2 \gg \ell$, and since $t > t_0$ makes the tail small enough to pay for the factor $|\bS|$.

We start with a fixed large connected cut $(U,V)$, surviving or not. Let $u = |U|$, $v = |V|$ and $t = u + v > t_0$. By symmetry we may assume that $u \leq v$, so $v \geq t/2$. Since $U$ and $V$ are disjoint, $\bZ_{\leq\beta}(U,V)$ is a sum of independent centered terms $(\bxi_{ij} - q)W_{ij}$, each of magnitude at most $\beta = \beta(U,V)$ and variance at most $qW_{ij}^2$. Since every row of $U$ has squared norm at most $\log(1/\eps)$, the total variance is at most $\sigma^2 = qu\log(1/\eps)$. Bernstein's inequality bounds the probability that $|\bZ_{\leq\beta}(U,V)| > a$ by $2\exp(-\frac14\min\{a^2/\sigma^2,\ 3a/\beta\})$. We apply it with $a = C(q\log(1/\eps))^{3/4}\sqrt{uv}$, the bound in the claim. Since $\beta = (q\log(1/\eps))^{1/4}\sqrt{uv}/t$, the variance term is $a^2/\sigma^2 = C^2\sqrt{q\log(1/\eps)}\,v \geq \frac{C^2}{2}\sqrt{q\log(1/\eps)}\,t$, and the magnitude term is $3a/\beta = 3C\sqrt{q\log(1/\eps)}\,t$. Both are at least $12\sqrt{q\log(1/\eps)}\,t$ since $C$ is sufficiently large, so
\[ \Pr\Big[|\bZ_{\leq\beta}(U,V)| > C(q\log(1/\eps))^{3/4}\sqrt{uv}\Big] \leq 2e^{-3\sqrt{q\log(1/\eps)}\,t}. \]

Now we turn to the union bound. A connected cut of size $t$ is determined by the connected set $U\cup V$ of $G$ and a split of it into $U$ and $V$. We count the connected sets by encoding each one as a tree, as in the proof of Claim~\ref{clm:reg-cluster}. Choose a starting row in the set, and a spanning tree of the set rooted at it, which exists since the set is connected in $G$. A depth-first traversal of this tree from the starting row recovers the set as the rows it visits. The traversal crosses each of the $t-1$ edges twice, first from parent to child and later from child back to parent. The order of these crossings is determined by the positions of the $t-1$ parent-to-child crossings, giving at most $4^{t-1}$ choices. Given this order, every return to a parent is determined, and every move to a child goes from a row to one of its at most $\log^2(1/\eps)$ neighbors in $G$. With $|\bS|$ choices for the starting row and at most $2^t$ splits, there are at most $|\bS|(8\log^2(1/\eps))^t \leq |\bS|e^{5t\ell}$ connected cuts of size $t$.

So the cuts of size $t$ contribute at most $2|\bS|e^{5t\ell}e^{-3\sqrt{q\log(1/\eps)}\,t}$ to the union bound. Each of the factors $2|\bS|$ and $e^{5t\ell}$ is at most $e^{\sqrt{q\log(1/\eps)}\,t}$: the first since $|\bS| \leq \eps^{-3}$ and $\sqrt{q\log(1/\eps)}\,t > \sqrt{q\log(1/\eps)}\,t_0 = c_t\log(1/\eps)$ for a large cut, and the second since $5\ell \leq \sqrt{c_q}\,\ell^2 = \sqrt{q\log(1/\eps)}$ for $c_q$ sufficiently large. Summing the resulting geometric series over $t > t_0$, the failure probability is at most
\[ \sum_{t > t_0}e^{-\sqrt{q\log(1/\eps)}\,t} \leq 2e^{-\sqrt{q\log(1/\eps)}\,t_0} = 2\eps^{c_t} \leq \eps. \]
This is where the size limit $t_0$ is needed: smaller cuts cannot afford the factor $|\bS|$ in the union bound, and are instead handled deterministically by the cluster rule (Claim~\ref{clm:reg-small}).

\section{Lower Bounds}\label{sec:lb}
In this section, we prove lower bounds on the sample and query complexity of estimating the spectrum of a matrix under the $\ell_2^2$-sampling model.
We show that the $\log(1/\eps)$ factor is inherent to both the sample and query complexities of the algorithm. These bounds also imply that the smallest randomly sampled principal submatrix of a symmetric matrix $A$ whose spectrum approximates that of $A$ up to $\eps \|A\|_F$ must have dimension $\Omega(\log(1/\eps)/\eps^2)$, matching the principal sub-matrix $\bS A \bS^{\intercal}$ sampled by Algorithm~\ref{fig:alg}.
We assume in both cases that the algorithm receives access to the squared row norms $\|A_1\|_2^2,\dots,\|A_n\|_2^2$ of $A$.
\begin{theorem}[Sample Lower Bound]\label{thm:sample-lb}
Given $\eps\in (0,\frac{1}{8})$ and $n$ as in Definition~\ref{def:hard-dist}, there exists a distribution $\calD$ over $n\times n$ symmetric matrices such that any algorithm outputting an additive $\eps \|\bA\|_F$-approximation to the spectrum of $\bA \sim \calD$ with probability at least $2/3$ must, in the worst case, query $\Omega(\log(1/\eps) / \eps^2)$ rows or columns of $\bA$.
\end{theorem}

\begin{theorem}[Query Lower Bound]\label{thm:query-lb}
Given $\eps \in (0, \frac{1}{8})$ and $n$ as in Definition~\ref{def:hard-dist}, there exists a distribution $\calD$ over $n \times n$ symmetric matrices such that any algorithm outputting an additive $\eps\|\bA\|_F$-approximation to the spectrum of $\bA \sim \calD$ with probability at least $2/3$ must, in the worst case, query $\Omega(\log(1/\eps)/\eps^4)$ entries of $\bA$.
\end{theorem}

Both bounds follow from the same hard distribution, consisting of a block matrix containing $\Theta(1/\eps^2)$ blocks where the off-diagonal entries in a block are set to a random sign and the diagonal entries are set to $0$. Our lower bounds proceed by showing that any algorithm which estimates the spectrum with probability at least $2/3$ must learn the sign of each block with probability at least $1/3$, and thus pay a coupon-collector bound. We start by defining the distribution and stating a few of its
properties and then proving that any algorithm which learns the spectrum with high probability must query at least one entry in each block with probability at least $1/3$. We then prove a coupon-collector bound for adaptive algorithms (Lemma~\ref{lem:coupon}), which we use for both lower bounds.

\begin{definition}[Hard Distribution]\label{def:hard-dist}  For $\eps \in (0, \frac{1}{8})$, let $k = 2\lfloor 1/(32\eps^2) \rfloor$ (so that $k \geq 4$), let $m \geq k \log k$ be an integer, and let $n = km$. A draw $\bA \sim \calD$ where $\bA \in \R^{n \times n}$ proceeds by:
\begin{itemize}
    \item Draw $k$ independent and uniform signs $\bb_1, \dots, \bb_k \sim \{-1,1\}$.
    \item Consider the block-diagonal matrix consisting of $k$ blocks of $m\times m$ submatrices where $m=n/k$. For $i \in [k]$, the off-diagonal entries of the $i$-th block are set to $\bb_i$, and its diagonal entries are set to $0$. In other words, the $i$-th block is $\bb_i(J_m - I_m)$, where $J_m$ is the $m \times m$ all-ones matrix.
    \item Draw a permutation $\bpi \colon [n] \to [n]$ uniformly at random, then apply $\bpi$ to permute the rows and columns of the block-diagonal matrix.
\end{itemize}
\end{definition}

Observe that the row norms of $\bA \sim \calD$ are all equal and the spectrum has a fixed number of eigenvalues of the same magnitude, but the number of positive eigenvalues varies based on the draw of $\bb_1,\dots,\bb_k$. We prove these properties formally in the following claim.

\begin{claim}\label{clm:hard-dist}
A draw $\bA \sim \calD$ which is specified by signs $\bb_1,\dots, \bb_k$ and the permutation $\bpi$ satisfies the following properties:
\begin{itemize}
    \item The matrix $\bA$ has squared Frobenius norm $\|\bA\|_F^2 = n(m-1)$ and every row of $\bA$ satisfies  $\|\bA_j\|_2^2 = m - 1$.
    \item For $b \in \{-1,1\}$, let $\boldeta_b$ be the number of signs equal to $b$, i.e., $\sum_i \ind\{\bb_i = b\}$, then $\bA$ has $\boldeta_b$ eigenvalues set to $b(m-1)$, $k-\boldeta_b$ eigenvalues set to $-b(m-1)$, as well as $n-k$ eigenvalues in $\{-1, 1\}$.
\end{itemize}
\end{claim}
\begin{proof}
Consider an arbitrary draw of $\bA\sim \calD$. The Frobenius and row norms are invariant under a permutation of the rows and columns. Observe that there are exactly $(m-1)$ non-zero entries in each row/column, each of which has magnitude $1$, so for all $i \in [n]$ the squared row norms are exactly $\|\bA_i\|_2^2 = m-1$ and the squared Frobenius norm is thus $\|\bA\|_F^2 = \sum_i \|\bA_i\|_2^2 = n(m-1)$.
For the second condition, note that the spectrum of $\bA$ is invariant under the permutation $\bpi$, so $\bA$ can be thought of as a block diagonal matrix. Thus the eigenvalues of $\bA$ consist of the eigenvalues of the disjoint blocks $\bb_i(J_m - I_m)$. A simple calculation shows that the $i$-th block $\bb_i(J_m - I_m)$ has one eigenvalue at $\bb_i(m-1)$ and $m-1$ eigenvalues equal to $-\bb_i$.
Summing over all $k$ disjoint blocks gives $k$ eigenvalues of magnitude $m-1$, of which $\boldeta_1$ are positive and $\boldeta_{-1} = k-\boldeta_1$ are negative, as well as $k(m-1) = n-k$ eigenvalues of magnitude $1$ (of which $\boldeta_{-1}(m-1)$ are positive and $\boldeta_1(m-1)$ are negative).
\end{proof}

Both lower bounds will rely on tracking the number of blocks that get queried by an algorithm. We introduce the following notation to specify which block a particular row/column belongs to.

\begin{definition}[Block Labels]\label{def:block-label}
Consider a draw of $\bA \sim \calD$ specified by a permutation $\bpi$. For $j \in [n]$, the block label of $j$ is given by
\[ \bc(j) = \lceil \bpi^{-1}(j)/m \rceil, \]
which corresponds to the index $\ell \in [k]$ of the block which contains the $j$-th row (and column) of $\bA$. We call the map $\bc \colon [n] \to [k]$ the block assignment of $\bA$.
\end{definition}

Since $\bpi$ is uniform, the block assignment $\bc$ is uniform over the assignments $c \colon [n] \to [k]$ which put exactly $m$ rows/columns into each block, and the entries of $\bA$ are
\[ \bA_{j j'} = \begin{cases}
    \bb_{\bc(j)} & \text{if } j \neq j' \text{ and } \bc(j) = \bc(j'), \\
    0 & \text{otherwise.}
\end{cases} \]
We say that an algorithm \emph{finds} block $\ell \in [k]$ if it queries an entry $(j, j')$ with $j \neq j'$ and $\bc(j) = \bc(j') = \ell$, i.e., a non-zero entry of the $\ell$-th block.

Before we prove the lower bounds, we first specify what it means to produce an additive $\eps\|\bA\|_F$-approximation to the spectrum of $\bA$. By Yao's minimax principle, it suffices to consider deterministic algorithms. Suppose that a randomized algorithm succeeds with probability at least $2/3$ on every input, and on every input and every choice of its random bits, makes at most $q$ queries involving at most $t$ distinct rows and columns. Then averaging over $\bA \sim \calD$, there is a fixing of its random bits which gives a deterministic algorithm that succeeds with probability at least $2/3$ over $\bA \sim \calD$, and makes at most $q$ queries involving at most $t$ distinct rows and columns.

\begin{definition}\label{def:success}
A deterministic algorithm $\Alg$ for estimating the spectrum of a symmetric matrix $A \in \R^{n \times n}$ is given the squared row norms $\|A_1\|_2^2, \dots, \|A_n\|_2^2$, and proceeds as follows.
\begin{itemize}
    \item $\Alg$ queries entries $(j, j') \in [n] \times [n]$ of $A$ one at a time, where each query is a function of the row norms and of the answers to the previous queries. $\Alg$ makes at most $q$ queries if it does so on every input, and it queries at most $t$ rows and columns if, on every input, at most $t$ distinct rows\slash columns $j \in [n]$ appear in its queries.
    \item $\Alg$ outputs estimates $\hlam_1 \geq \dots \geq \hlam_n$, which are a function of the row norms and of the answers to all of its queries.
    \item $\Alg$ \emph{succeeds} on $A$ if the output is an \emph{$\eps\|A\|_F$-approximation to the spectrum} of $A$, i.e. $|\hlam_j - \lambda_j(A)| \leq \eps\|A\|_F$ for every $j \in [n]$, where $\lambda_1(A) \geq \dots \geq \lambda_n(A)$ are the eigenvalues of $A$. $\Alg$ succeeds with probability $p$ over $\bA \sim \calD$ if $\Prx_{\bA \sim \calD}[\Alg \text{ succeeds on } \bA] \geq p$.
\end{itemize}
\end{definition}

We can now relate the success of the algorithm to the condition of it querying at least one entry in all blocks.
\begin{lemma}\label{lem:query-find-all}
If $\Alg$ succeeds with probability at least $2/3$ over $\bA \sim \calD$, then it finds every block with probability at least $1/3$.
\end{lemma}
\begin{proof}
We first show that a correct output determines $\boldeta_1$. Since $k \leq 1/(16\eps^2)$, we have $\eps\|\bA\|_F \leq m/4$.
By Claim~\ref{clm:hard-dist}, $\bA$ has exactly $\boldeta_1$ eigenvalues equal to $m - 1$, $\boldeta_{-1}$ eigenvalues equal to $1-m$, and all of its other eigenvalues have magnitude at most $1$.
Thus a correct output has $\hlam_j > (m - 1) - m/4 \geq m/2$ for $j \leq \boldeta_1$, and $\hlam_j < 1 + m/4 \leq m/2$ for $j > \boldeta_1$, using that $m = n/k \geq k \log k \geq 4$. So it has exactly $\boldeta_1$ positive entries which are larger than $m/2$ and similarly $\boldeta_{-1}$ entries smaller than $-m/2$.

Let $\calE_{\mathrm{FIND}}$ be the event that $\Alg$ finds every block. Now fix the permutation $\pi$, with block assignment $c$, and consider signs $b \in \{-1,1\}^k$ on which $\Alg$ does not find some block. Let $\ell^*$ be the smallest such block, and let $b'$ be obtained from $b$ by flipping $b_{\ell^*}$.
Then $\Alg$ makes the same queries and receives the same answers on $b$ and $b'$. Thus $\Alg$ has the same output on $b$ and $b'$, and since $\boldeta_1$ differs by one between $b$ and $b'$, $\Alg$ is correct on at most one of them. As the signs are uniform, for every fixed $\pi$,
\[ \Prx_{\bb}\left[ \Alg(\bA) \text{ correct} \right] \leq \Prx_{\bb}\left[ \calE_{\mathrm{FIND}} \right] + \frac{1}{2}\left( 1 - \Prx_{\bb}\left[ \calE_{\mathrm{FIND}} \right] \right) = \frac{1}{2} + \frac{1}{2}\Prx_{\bb}\left[ \calE_{\mathrm{FIND}} \right]. \]
The left-hand side (over $\bpi$) is at least $2/3$, so $\Prx[\calE_{\mathrm{FIND}}] \geq 1/3$.
\end{proof}

By Lemma~\ref{lem:query-find-all} we just need to show that an algorithm which queries too few rows\slash columns, or too few entries, is unlikely to find every block.
In the proof of Theorem~\ref{thm:sample-lb}, we track the first appearance of a new row\slash column, and in the proof of Theorem~\ref{thm:query-lb} we track the queries.
Since $\bpi$ is uniform, the algorithm cannot target a particular block, and we show that, whatever the algorithm has seen so far, the next step finds any given block which has not been found with probability $\alpha = O(1/k)$ in the proof of Theorem~\ref{thm:sample-lb}, and probability $\alpha = O(1/k^2)$ in the proof of Theorem~\ref{thm:query-lb}.
This leads to a coupon-collector problem: when $u$ blocks have not been found, the next step finds one of them with probability at most $\alpha u$, so in expectation it takes about $1/(\alpha u)$ steps to find the next block, and in expectation
\[ \sum_{u=1}^{k} \frac{1}{\alpha u} = \frac{H_k}{\alpha} \]
steps to find every block, where $H_{k}$ is the $k$-th harmonic number.

We define the ``progress'' of the algorithm as $H_k - H_{|\bU|}$, where $\bU \subseteq [k]$ is the set of blocks which have not been found. This tracks how much of the algorithm's expected query budget has already been used. Note that the progress of an algorithm is initially $0$ and $H_k$ once it has found every block.
Since finding every block requires progress $H_k$, by Markov's inequality, the probability of finding every block is at most the expected progress divided by $H_k$. The following lemma formalizes this ``coupon collector'' argument, assuming that we can bound the progress which the algorithm makes in each step.

\begin{lemma}[Coupon Collector]\label{lem:coupon}
For $t \in \N$, and for any $0 \leq s \leq t$, let $\bU_s \subseteq [k]$ be the set of blocks which have not been \emph{found} after $s$ steps, with $\bU_0 = [k]$ and $\bU_{s+1} \subseteq \bU_s$. For $0 \leq s < t$, let $\btau_s$ be a random variable, the \emph{transcript up to step $s$}, which determines $\bU_s$ and a number $\balpha_s \geq 0$, such that
\begin{itemize}
    \item every step finds at most one new block, i.e., $|\bU_{s+1}| \geq |\bU_s| - 1$, and
    \item conditioned on the transcript up to step $s$, step $s + 1$ finds a given block in $\bU_s$ with probability at most $\balpha_s$, so for every $\ell \in \bU_s$ we have $\Prx[\ell \notin \bU_{s+1} \mid \btau_s] \leq \balpha_s$.
\end{itemize}
Then $\Prx[\bU_t = \emptyset] \leq \Ex[\sum_{s=0}^{t-1} \balpha_s]/H_k$.
\end{lemma}

\begin{proof}
For $0 \leq s \leq t$, let $\bP_s = H_k - H_{|\bU_s|}$ be the progress after $s$ steps. Fix $0 \leq s < t$. If step $s + 1$ finds a new block, then $|\bU_{s+1}| = |\bU_s| - 1$ by the first condition, and the progress increases by $\bP_{s+1} - \bP_s = H_{|\bU_s|} - H_{|\bU_s| - 1} = 1/|\bU_s|$; otherwise, $\bU_{s+1} = \bU_s$, and the progress does not change. Since step $s + 1$ finds at most one new block, the events $\{\ell \notin \bU_{s+1}\}$ for $\ell \in \bU_s$ are disjoint, and their union is the event that step $s + 1$ finds a new block. So if $\bU_s \neq \emptyset$, the second condition gives
\[ \Ex\left[ \bP_{s+1} - \bP_s \;\middle|\; \btau_s \right] = \frac{1}{|\bU_s|} \sum_{\ell \in \bU_s} \Prx\left[ \ell \notin \bU_{s+1} \;\middle|\; \btau_s \right] \leq \frac{1}{|\bU_s|} \cdot |\bU_s| \cdot \balpha_s = \balpha_s, \]
and if $\bU_s = \emptyset$, the progress does not change, so the bound also holds. In other words, the expected progress of step $s + 1$ is at most $\balpha_s$. Averaging over $\btau_s$ gives $\Ex[\bP_{s+1} - \bP_s] \leq \Ex[\balpha_s]$, and since $\bP_0 = 0$, summing over $s$ gives
\[ \Ex\left[ \bP_t \right] = \sum_{s=0}^{t-1} \Ex\left[ \bP_{s+1} - \bP_s \right] \leq \Ex\left[ \sum_{s=0}^{t-1} \balpha_s \right]. \]
Finally, $\bP_t$ is non-negative, since $|\bU_t| \leq k$, and it equals $H_k$ whenever $\bU_t = \emptyset$. So by Markov's inequality,
\[ \Prx\left[ \bU_t = \emptyset \right] \leq \Prx\left[ \bP_t \geq H_k \right] \leq \frac{\Ex\left[ \bP_t \right]}{H_k} \leq \frac{1}{H_k} \Ex\left[ \sum_{s=0}^{t-1} \balpha_s \right]. \]
\end{proof}

Given this lemma, we can proceed with the proofs of the lower bounds. The core lemma in each proof will show that conditioned on the transcript up to step $s$, step $s + 1$ finds a given block in $\bU_s$ with probability at most $O(1/k)$ in Theorem \ref{thm:sample-lb} and $O(1/k^2)$ in Theorem \ref{thm:query-lb}, which allows us to apply Lemma \ref{lem:coupon} to prove the lower bound.

\subsection{Proof of Theorem \ref{thm:sample-lb}}
{Fix a deterministic algorithm $\Alg$ which queries at most $t$ rows and columns and succeeds with probability at least $2/3$ over $\bA \sim \calD$, as in Definition~\ref{def:success}. Assume that $t \leq n/2$, as otherwise we would have $t > k^2\log k/2$ and the theorem holds vacuously. We may also assume that $\Alg$ queries exactly $t$ distinct rows and columns on every input, since an algorithm which queries fewer can query entries in new rows\slash columns after its last query without changing its output.
We track the execution of $\Alg$ on $\bA$ with the following random variables.
\begin{itemize}
    \item Let $\bj_1, \dots, \bj_t$ be the distinct rows\slash columns which appear in the queries of $\Alg$, in the order of their first appearance. We call the first appearance of $\bj_s$ \emph{step} $s$. If a query $(j, j')$ contains two new rows\slash columns, we count $j$ first, so $j$ is step $s$ and $j'$ is step $s + 1$ for some $s$, and the answer to this query is only seen after step $s + 1$. For $0 \leq s \leq t$, let $\bS_s = \{\bj_1, \dots, \bj_s\}$.
    \item For $0 \leq s \leq t$, let $\bU_s = [k] \setminus \bc(\bS_s)$ be the set of blocks which have not been \emph{queried} by the first $s$ steps, i.e., which contain none of the rows\slash columns in $\bS_s$, where $\bc$ is the block assignment of Definition~\ref{def:block-label}. Every step queries at most one new block, and $\Alg$ queries every block if and only if $\bU_t = \emptyset$.
    \item The \emph{transcript up to step $s$}, $\btau_s$, consists of the signs $\bb$ and the positions $\bpi^{-1}(\bj_1), \dots, \bpi^{-1}(\bj_s)$ of the first $s$ rows\slash columns, which determine $\bU_s$.
\end{itemize}
The core of the proof is the following lemma.}

\begin{lemma}\label{lem:sample-step}
Let $0 \leq s < t$. Conditioned on the transcript $\btau_s$ up to step $s$, the new row\slash column $\bj_{s+1}$ queried at step $s + 1$ lies in any given block which has not been queried with probability at most $2/k$, i.e., for every $\ell \in \bU_s$,
\[ \Prx\left[ \ell \notin \bU_{s+1} \;\middle|\; \btau_s \right] = \Prx\left[ \bc(\bj_{s+1}) = \ell \;\middle|\; \btau_s \right] \leq \frac{2}{k}. \]
In other words, whatever $\Alg$ has seen so far, it cannot steer its next new row\slash column towards a block which it has not queried.
\end{lemma}

\begin{proof}
We generate $\bpi$ as $\Alg$ executes, revealing the position $\bpi^{-1}(\bj_{s+1})$ of the new row\slash column at step $s + 1$. The row norms are the same for every draw by Claim~\ref{clm:hard-dist}, and every query made before step $s + 1$ only involves rows\slash columns in $\bS_s$, so its answer is determined by $\btau_s$. Since $\Alg$ is deterministic, $\btau_s$ therefore determines the row\slash column $\bj_{s+1}$, and only its position is random. Since $\bpi$ is uniform and independent of $\bb$, conditioned on $\btau_s$, the position $\bpi^{-1}(\bj_{s+1})$ is uniformly distributed among the $n - s$ positions which have not been revealed. Every block $\ell \in \bU_s$ has not been queried, so all $m$ of its positions are unrevealed, and step $s + 1$ queries $\ell$ with probability
\[ \frac{m}{n - s} \leq \frac{2m}{n} = \frac{2}{k}, \]
using that $n - s > n/2$, since $s < t \leq n/2$, and that $m = n/k$.
\end{proof}

\begin{proof}[Proof of Theorem~\ref{thm:sample-lb}]
We first relate $\bU_t$ to the success of $\Alg$. Querying a block is weaker than finding it: to find block $\ell$, $\Alg$ must query an entry $(j, j')$ with $\bc(j) = \bc(j') = \ell$, and then the rows\slash columns $j$ and $j'$ of block $\ell$ appear in its queries. So if $\Alg$ finds every block, then every block contains one of its queried rows\slash columns, i.e., $\bU_t = \emptyset$. By Lemma~\ref{lem:query-find-all}, $\Alg$ finds every block with probability at least $1/3$, and therefore
\[ \Prx\left[ \bU_t = \emptyset \right] \geq \Prx\left[ \Alg \text{ finds every block} \right] \geq \frac{1}{3}. \]

To bound $\Prx[\bU_t = \emptyset]$ from above, we apply Lemma~\ref{lem:coupon} with $t$ steps, where step $s$ is the first appearance of $\bj_s$, and a block counts as found once it is queried. That is, $\bU_s$ is the set of blocks which have not been queried by the first $s$ steps, $\btau_s$ is the transcript up to step $s$, and $\balpha_s = 2/k$ for every $s$. We check the conditions of Lemma~\ref{lem:coupon}.
\begin{itemize}
    \item No row\slash column has been queried before the first step, so $\bU_0 = [k]$, and since $\bS_s \subseteq \bS_{s+1}$, a block which has been queried remains queried, so $\bU_{s+1} \subseteq \bU_s$. The transcript $\btau_s$ determines $\bU_s$, since the positions of $\bj_1, \dots, \bj_s$ determine their blocks.
    \item Step $s + 1$ adds a single row\slash column $\bj_{s+1}$ to $\bS_s$, which lies in the single block $\bc(\bj_{s+1})$, so every step queries at most one new block, i.e., $|\bU_{s+1}| \geq |\bU_s| - 1$.
    \item By Lemma~\ref{lem:sample-step}, conditioned on $\btau_s$, step $s + 1$ queries any given block $\ell \in \bU_s$ with probability at most $2/k = \balpha_s$.
\end{itemize}
Since $\balpha_s = 2/k$ for each of the $t$ steps, $\sum_{s=0}^{t-1} \balpha_s = 2t/k$, and Lemma~\ref{lem:coupon} gives
\[ \frac{1}{3} \leq \Prx\left[ \bU_t = \emptyset \right] \leq \frac{1}{H_k} \Ex\left[ \sum_{s=0}^{t-1} \balpha_s \right] = \frac{2t}{k H_k}. \]
Simplifying, we get
\[ t \geq \frac{k \ln k}{6} = \Omega\left( \frac{\log(1/\eps)}{\eps^2} \right), \]
which lower bounds the number of queried rows and columns.

\end{proof}

\subsection{Proof of Theorem \ref{thm:query-lb}}

Fix a deterministic algorithm $\Alg$ which makes at most $q$ queries and succeeds with probability at least $2/3$ over $\bA \sim \calD$, as in Definition~\ref{def:success}.
Assume that $q \leq n/8$, as otherwise we would have $q > k^2\log k/8$ and the theorem holds vacuously.
By Lemma~\ref{lem:query-find-all}, such an algorithm must find every block with probability at least $1/3$. Unlike in the proof of Theorem~\ref{thm:sample-lb}, a query finds a block only if both its row and its column lie in that block, which happens for a given block with probability about $1/k^2$ rather than $1/k$. So once we bound the probability that a single step finds a given block by $O(1/k^2)$, Lemma~\ref{lem:coupon} shows that $\Omega(k^2 \log k)$ queries are necessary.
Since $\bA$ is symmetric with zero diagonal, we assume that every query $(j, j')$ of $\Alg$ has $j \neq j'$, and that every query is a distinct pair $\{j, j'\}$.

In the proof of Theorem~\ref{thm:sample-lb}, the transcript fixes the positions of the rows\slash columns queried so far, and the remaining positions stay uniformly random. Here, queries answered with $0$ also carry information about indices whose blocks are unknown, since every block contains exactly $m$ indices. For example, an index which has been queried against one index of each of the found blocks, with answer $0$ every time, lies in one of the unfound blocks, so pairing it with a new index finds a given unfound block with probability about $1/(uk)$, where $u$ is the number of unfound blocks, which is much more than $1/k^2$ when $u \ll k$.
We handle this with reveals: once an index $j$ has taken part in $k/2$ queries answered with $0$, the transcript also records its block $\bc(j)$, essentially giving $\Alg$ the block for free.

\begin{definition}\label{def:hbp-execution}
We divide the execution of $\Alg$ on $\bA$ into \emph{steps}, where each step is either a query of $\Alg$ or a reveal, and track a \emph{signature} $\sigma = (H, \rho)$: $H$ is the set of pairs $\{j, j'\}$ which have been queried, and $\rho \colon R \to [k]$ records the blocks of a set $R \subseteq [n]$ of indices. Initially, $\sigma = (\emptyset, \emptyset)$. We write $V(H)$ for the set of indices which appear in a pair of $H$, and $\deg_H(j)$ for the number of pairs of $H$ which contain $j$.
\begin{itemize}
    \item If some index $j'' \in [n] \setminus R$ has $\deg_H(j'') = k/2$, the next step is a \emph{reveal} of the smallest such index $j''$. It extends $\rho$ by $j'' \mapsto \bc(j'')$, and we say that block $\bc(j'')$ is \emph{revealed}.
    \item Otherwise, the next step is the next query $(j, j')$ of $\Alg$, if there is one. It adds $\{j, j'\}$ to $H$, and if it finds block $\ell$, i.e., if $\bc(j) = \bc(j') = \ell$, it extends $\rho$ by $j, j' \mapsto \ell$, and we say that block $\ell$ is \emph{queried}.
    \item The \emph{transcript up to step $s$}, $\btau_s$, consists of the signs $\bb$, and for each of the first $s$ steps, the queried pair or the revealed index, together with the block which the step queries or reveals, if any. If there are fewer than $s$ steps, it consists of all of them.
    \item The indices in $R$, and the blocks in $\rho(R)$, i.e., the blocks which have been queried or revealed, are \emph{known}, and all other indices and blocks are \emph{unknown}. We write $U(\sigma) = [k] \setminus \rho(R)$ for the set of unknown blocks.
\end{itemize}
\end{definition}

The transcript $\btau_s$ determines the signature after $s$ steps, as well as the answers to the queries among the first $s$ steps: a query which finds block $\ell$ is answered with $\bb_\ell$, and every other query with $0$. Since the row norms are the same for every draw by Claim~\ref{clm:hard-dist}, and $\Alg$ is deterministic, $\btau_s$ is the only thing that determines step $s + 1$.
Note that the transcript records more than $\Alg$ sees, namely the blocks found by queries rather than only their signs, and the reveals.
This is harmless, since augmenting the transcript only makes our task harder: the bounds on each step which Lemma~\ref{lem:coupon} requires must then hold conditioned on more information.

We note three consequences of Definition~\ref{def:hbp-execution}, for the signature $\sigma = (H, \rho)$ after any number of steps, with set $R$ of known indices. First, a query which finds a block has both of its indices in $R$, so every unknown index $j$ has only taken part in queries answered with $0$, and has $\deg_H(j) \leq k/2$; moreover, $R \subseteq V(H)$. Second, every step queries or reveals at most one block. Third, every reveal is of an index $j''$ with $\deg_H(j'') = k/2$, so since $\sum_{j \in V(H)} \deg_H(j) = 2|H| \leq 2q$ and each revealed index enters $R$ at most once, there are at most $2q/(k/2) = 4q/k$ reveals. Hence there are at most $q + 4q/k \leq 2q$ steps, since $k \geq 4$.

In the proof of Lemma~\ref{lem:sample-step}, conditioned on the transcript, the unrevealed positions of $\bpi$ are uniformly random. Here, a transcript also shows that certain pairs of indices lie in different blocks, so conditioned on it, $\bc$ is not uniform, but it is uniform over the remaining assignments which are consistent with the transcript.

For a signature $\sigma = (H, \rho)$ with set $R$ of known indices, let $\mathcal{C}(\sigma)$ be the set of assignments $c \colon [n] \to [k]$ with $m$ indices in each block which are \emph{consistent} with $\sigma$, i.e., which have $c(j) = \rho(j)$ for every $j \in R$, and $c(j) \neq c(j')$ for every pair $\{j, j'\} \in H$ which is not contained in $R$.

\begin{lemma}\label{lem:hbp-consistent}
Let $\tau$ be a transcript which occurs with non-zero probability, with signature $\sigma$. Conditioned on $\tau$, $\bc$ is uniform over $\mathcal{C}(\sigma)$.
\end{lemma}

\begin{proof}
Since $\Alg$ is deterministic, the execution follows the steps listed in $\tau$ exactly when both the signs in $\tau$ match the draw of $\bb$ and $\bc \in \mathcal{C}(\sigma)$. The labels $\bc$ must match the blocks queried or revealed in $\tau$ and every query of $\tau$ answered with $0$ must have its two indices in different blocks. For a pair contained in $R$, the latter is already enforced by the labels $\rho$, which match the constraints on $\mathcal{C}(\sigma)$. The lemma then follows since $\bc$ is uniform and independent of $\bb$.

\end{proof}

Next, we show that the block of an unknown index $j$ is spread out, which replaces the bound of $2/k$ in Lemma~\ref{lem:sample-step}. In particular, an unknown index $j$ is equally likely to occupy a spot in each of the candidate blocks, which gives a bound of $4/k$ as long as the number of queries is not too large.

\begin{lemma}\label{lem:hbp-spread}
Let $\tau$ be a transcript which occurs with nonzero probability, with signature $\sigma = (H, \rho)$ and set $R$ of known indices, let $S$ be a set of at most $n/4$ indices which contains the queried indices $V(H)$, and let $j \in S \setminus R$ be an unknown index. Then, for every $\ell \in [k]$ and every assignment $\gamma \colon S \setminus \{j\} \to [k]$ of the other indices in $S$ with $\Prx[\bc|_{S \setminus \{j\}} = \gamma \mid \tau] > 0$,
\begin{equation}\label{eq:query-spread-cond}
\Prx\left[ \bc(j) = \ell \;\middle|\; \tau,\ \bc|_{S \setminus \{j\}} = \gamma \right] \leq \frac{4}{k},
\end{equation}
and consequently $\Prx\left[ \bc(j) = \ell \mid \tau \right] \leq 4/k$.
\end{lemma}

\begin{proof}
Fix the assignment $\gamma$. By Lemma~\ref{lem:hbp-consistent}, conditioning on $\tau$ and the event that $\bc|_{S \setminus \{j\}} = \gamma$, the draw of $\bc$ is uniform over the assignments in $\mathcal{C}(\sigma)$ which extend $\gamma$. The proof will follow by counting the possible assignments of $j$.
Since $R \subseteq V(H) \subseteq S$, every constraint on $\mathcal{C}(\sigma)$ only involves indices that lie in the set $S$.
Since $j \notin R$, $j$ cannot lie in the same block as any other index it was queried with, meaning $c(j) \neq \gamma(j')$ for every pair $\{j, j'\} \in H$. Thus $c(j)$ belongs to the following set of candidate blocks
\[ \mathcal{B}_j = [k] \setminus \left\{ \gamma(j') : \{j, j'\} \in H \right\}, \]
which by the reveals always has $|\mathcal{B}_j| \geq k - \deg_H(j) \geq k/2$.

Now we count the number of such assignments.
For $\ell' \in [k]$, let $n_{\ell'} = |\gamma^{-1}(\ell')|$ be the number of indices in $S \setminus \{j\}$ which $\gamma$ has already assigned to block $\ell'$.
For $\ell \in \mathcal{B}_j$, the assignments in $\mathcal{C}(\sigma)$ which extend $\gamma$ and place $j$ in block $\ell$ ($c(j) = \ell$) correspond to the ways of placing the remaining $n - |S|$ indices which lie outside of $S$, such that block $\ell$ receives $m - n_\ell - 1$ of them, and every other block $\ell'$ receives $m - n_{\ell'}$ of them.
If $n_\ell < m$, the number of ways is the multinomial coefficient
\[ \frac{(n - |S|)!}{(m - n_\ell - 1)! \prod_{\ell' \neq \ell} (m - n_{\ell'})!} = (m - n_\ell) \cdot \frac{(n - |S|)!}{\prod_{\ell' \in [k]} (m - n_{\ell'})!}, \]
and if $n_\ell = m$, there is no possible assignment of $j$ to block $\ell$.
The second factor on the right-hand side does not depend on $\ell$. Its product runs over all blocks, since the indices outside $S$ fill every block, while the normalization below only sums over the candidate blocks that $j$ can be assigned to. Normalizing,
\[ \Prx\left[ \bc(j) = \ell \;\middle|\; \tau,\ \bc|_{S \setminus \{j\}} = \gamma \right] = \frac{(m - n_\ell) \, \ind\{\ell \in \mathcal{B}_j\}}{\sum_{\ell' \in \mathcal{B}_j} (m - n_{\ell'})}. \]
In other words, $j$ is equally likely to occupy each of the free places in the candidate blocks.
The numerator is at most $m$. Since $|\mathcal{B}_j| \geq k/2$ and $\sum_{\ell' \in [k]} n_{\ell'} = |S| - 1 < n/4 = km/4$, the denominator is
\[ \sum_{\ell' \in \mathcal{B}_j} (m - n_{\ell'}) \geq \frac{k}{2} m - (|S| - 1) > \frac{k}{2} m - \frac{k}{4} m = \frac{k}{4} m. \]
Hence the probability is at most $m/(km/4) = 4/k$, which recovers~\eqref{eq:query-spread-cond}.
Then averaging~\eqref{eq:query-spread-cond} over $\gamma$, conditioned on $\tau$, gives $\Prx[\bc(j) = \ell \mid \tau] \leq 4/k$.
\end{proof}

We can now bound the probability that a single step queries or reveals a given unknown block $\ell$. A query of two unknown indices finds $\ell$ only if both of them lie in $\ell$, and by Lemma~\ref{lem:hbp-spread}, each of them does so with probability at most $4/k$, even given the block of the other. A query involving a known index can only find a block which is already known.

\begin{lemma}\label{lem:hbp-step}
Let $\tau$ be a transcript which occurs with nonzero probability, with signature $\sigma$, which is followed by another step, and let $\ell \in U(\sigma)$ be an unknown block. Conditioned on $\tau$, if the next step is a query, it queries $\ell$ with probability at most $16/k^2$, and if it is a reveal, it reveals $\ell$ with probability at most $4/k$.
\end{lemma}

\begin{proof}
Let $\sigma = (H, \rho)$ with set $R$ of known indices. The transcript $\tau$ determines the next step. Suppose that it is a query $(j, j')$. If $j$ is known, then the query can only find the block $\rho(j)$, which is already known, so it does not query $\ell$, and similarly if $j'$ is known. Otherwise, let $S = V(H) \cup \{j, j'\}$. Since $H$ contains at most $q - 1$ queries, $|S| \leq 2q \leq n/4$. Since $j' \in S \setminus \{j\}$, applying Lemma~\ref{lem:hbp-spread} first to $j$ and then to $j'$ gives
\begin{align*}
\Prx\left[ \bc(j) = \bc(j') = \ell \mid \tau \right]
&= \Ex\left[ \ind\{\bc(j') = \ell\} \cdot \Prx\left[ \bc(j) = \ell \;\middle|\; \tau,\ \bc|_{S \setminus \{j\}} \right] \;\middle|\; \tau \right] \\
&\leq \frac{4}{k} \Prx\left[ \bc(j') = \ell \mid \tau \right] \leq \frac{16}{k^2}.
\end{align*}
Now suppose that the step is a reveal of $j''$. Then $j''$ is unknown, and $j'' \in V(H)$ since $\deg_H(j'') = k/2 > 0$, so Lemma~\ref{lem:hbp-spread} with $S = V(H)$, which has size at most $2q \leq n/4$, gives $\Prx[\bc(j'') = \ell \mid \tau] \leq 4/k$.
\end{proof}

\begin{proof}[Proof of Theorem~\ref{thm:query-lb}]
By Lemma~\ref{lem:query-find-all}, $\Alg$ finds every block with probability at least $1/3$. If $\Alg$ finds every block, then every block is either queried or revealed by the end of the execution.

To bound the probability of this from above, we apply Lemma~\ref{lem:coupon} with $t = 2q$ steps, which suffices since there are at most $2q$ steps, and where a block counts as found once it is either queried or revealed. For $0 \leq s \leq 2q$, let $\bsigma_s$ be the signature after the steps of $\btau_s$, and let $\bU_s = U(\bsigma_s)$ be the set of unknown blocks. Let $\balpha_s = 16/k^2$ if step $s + 1$ is a query, $\balpha_s = 4/k$ if it is a reveal, and $\balpha_s = 0$ if there are only $s$ steps. We check the conditions of Lemma~\ref{lem:coupon}.
\begin{itemize}
    \item Initially, $\bsigma_0 = (\emptyset, \emptyset)$, so $\bU_0 = [k]$, and a block which is known remains known, so $\bU_{s+1} \subseteq \bU_s$. The transcript $\btau_s$ determines $\bsigma_s$, and hence $\bU_s$, as well as whether step $s + 1$ is a query or a reveal, and hence $\balpha_s$.
    \item A step removes a block $\ell$ from $\bU_s$ exactly when it queries or reveals $\ell$, and every step queries or reveals at most one block, so $|\bU_{s+1}| \geq |\bU_s| - 1$.
    \item By Lemma~\ref{lem:hbp-step}, conditioned on $\btau_s$, step $s + 1$ queries or reveals any given block in $\bU_s$ with probability at most $\balpha_s$, and if there are only $s$ steps, then $\bU_{s+1} = \bU_s$.
\end{itemize}
There are at most $q$ queries and at most $4q/k$ reveals, so for every execution,
\[ \sum_{s=0}^{2q-1} \balpha_s \leq q \cdot \frac{16}{k^2} + \frac{4q}{k} \cdot \frac{4}{k} = \frac{32q}{k^2}. \]
Hence Lemma~\ref{lem:coupon} gives
\[ \frac{1}{3} \leq \Prx\left[ \Alg \text{ finds every block} \right] \leq \Prx\left[ \bU_{2q} = \emptyset \right] \leq \frac{32q}{k^2 H_k}. \]
Rearranging, and using that $H_k \geq \ln k$, we get $q \geq k^2 H_k / 96 \geq k^2 \ln k / 96$. Since $k = \Theta(1/\eps^2)$, and hence $\ln k = \Theta(\log(1/\eps))$,
\[ q \geq \frac{k^2 \ln k}{96} = \Omega\left( \frac{\log(1/\eps)}{\eps^4} \right), \]
which lower bounds the number of entries that the algorithm queries.
\end{proof}

\bibliography{waingarten}
\bibliographystyle{alpha}

\appendix
\section{Deferred Proofs}
\subsection{Proof of Lemma~\ref{lem:tropp}\label{sec:tropp}}
The proof of Lemma \ref{lem:tropp} follows the approach of \cite{MW26} and \cite{Tro08}. The key tools will be the following theorem of~\cite{RV07} and a proposition which decouples the column sampling from the row sampling.
\begin{theorem}[Spectral Norm Decay~\cite{RV07}]\label{thm:rv}
Let $A \in \R^{d \times n}$, and let $\bS$ be a random $n\times n$ diagonal matrix with $\bS_{ii} = \bdelta_i/\sqrt{p_i}$, where the $\bdelta_i \sim \Ber(p_i)$ are independent, and let $|\bS| = \sum_{i} \bdelta_i$. Then, for a universal constant $C_0$,
\[ \Ex_{\bS}\left[ \left\| A \bS^{\intercal} \right\|_2\right] \leq \|A\|_2 + C_0\left( \Ex_{\bS}\left[ \log(e+|\bS|) \cdot \| A \bS^{\intercal} \|_{1\to 2}^2\right] \right)^{1/2},\]
where $\|A\bS^{\intercal}\|_{1\to 2}$ is the maximum column norm of $A \bS^{\intercal}$.
\end{theorem}
\begin{proposition}[Proposition 2.1 in~\cite{Tro08}]\label{prop:decoupling} Let $H$ be an $n \times n$ matrix with an all-zero diagonal, and let $\bS$ be a random $n\times n$ diagonal matrix with independent diagonal entries. Then,
\[\Ex_{\bS}\left[ \left\|\bS H \bS^{\intercal} \right\|_2 \right] \leq 4 \Ex_{\bS,\bS'}\left[ \left\| \bS H \bS'^{\intercal} \right\|_2 \right], \]
where $\bS$ and $\bS'$ are independent and identically distributed. 
\end{proposition}
For completeness, in Appendix~\ref{sec:rv} we provide a proof of Theorem~\ref{thm:rv} and in Appendix~\ref{sec:decoupling} a proof of Proposition~\ref{prop:decoupling}. After applying Proposition~\ref{prop:decoupling} to separate the column sampling from the row sampling, we are able to apply Theorem~\ref{thm:rv} twice, first to $\bS H$ with sampling matrix $\bS'$.
\begin{align*} 
    \Ex_{\bS\sim \calS}\left[ \left\| \bS H \bS^{\intercal} \right\|_2 \right] \
    &\leq 4 \Ex_{\bS, \bS'}\left[ \left\| \bS H \bS'^{\intercal} \right\|_2 \right]  \\
    &\leq 4\Ex_{\bS}\left[ \|\bS H\|_2 \right] + 4C_0\Ex_{\bS}\left[ \left( \Ex_{\bS'} \left[\log(e+|\bS'|) \cdot \| \bS H \bS'^{\intercal} \|_{1\to 2}^2\right]\right)^{1/2}\right].
\end{align*}
We bound $\E_{\bS}\|\bS H \|_2$ by noting that since $H$ is symmetric, $\|\bS H \|_2 = \|H \bS^{\intercal}\|_2$, then applying Theorem~\ref{thm:rv} again, which gives
\begin{align*}
    \Ex_{\bS}\left[ \left\| \bS H \bS^{\intercal} \right\|_2 \right]\ \ &\leq 4\|H\|_2 + 4C_0\left( \Ex_{\bS} \left[\log(e+|\bS|) \cdot \| H \bS^{\intercal} \|_{1\to 2}^2\right]\right)^{1/2}\\
    &\qquad + 4C_0\Ex_{\bS}\left[ \left( \Ex_{\bS'} \left[\log(e+|\bS'|) \cdot \| \bS H \bS'^{\intercal} \|_{1\to 2}^2\right]\right)^{1/2}\right] .
\end{align*}

\subsection{Proof of Theorem~\ref{thm:rv}: Spectral Norm Decay}\label{sec:rv}
We aim to bound the expected spectral norm of a matrix $A\bS^{\intercal} = A\bS$ where $\bS$ is a diagonal matrix where $\bS_{ii} = \bdelta_i/\sqrt{p_i}$ for $\bdelta_i \sim \Ber(p_i)$. The proof begins by expressing the matrix $A$ as a sum of outer-products over its columns. This will make it easy to evaluate what the sampling experiment is, and how to evaluate the expected spectral norm. In particular, let $x_1, \dots, x_n$ be the columns of $A$, and write
\[ A = \sum_{i=1}^n x_i e_i^{\intercal} \qquad \text{and}\qquad A\bS = \sum_{i=1}^n \frac{\bdelta_i}{\sqrt{p_i}}\cdot x_i e_i^{\intercal}. \]
The key here is that the spectral norm of a matrix can be computed by computing the square-root of the spectral norm of the matrix applied to itself, $\|A\|_2 = \| AA^{\intercal} \|_2^{1/2} = \|A^{\intercal} A \|_2^{1/2}$, for any matrix $A$. This means that we may compute the spectral norm of the matrices $AA^{\intercal}$ and $(A\bS)(A\bS)^{\intercal}$, which can be rewritten as:
\begin{align*}
A A^{\intercal} = \left( \sum_{i=1}^n x_i e_i^{\intercal} \right) \left( \sum_{j=1}^n x_j e_j^{\intercal}\right)^{\intercal} = \left( \sum_{i=1}^n x_i e_i^{\intercal} \right) \left( \sum_{j=1}^n e_j x_j^{\intercal} \right) = \sum_{i=1}^n \sum_{j=1}^n \langle e_i , e_j \rangle \cdot x_i x_j^{\intercal} = \sum_{i=1}^n x_i x_i^{\intercal}, \\
(A \bS)(A \bS)^{\intercal} =\left( \sum_{i=1}^n \frac{\bdelta_i}{\sqrt{p_i}} x_i e_i^{\intercal} \right) \left( \sum_{j=1}^n \frac{\bdelta_j}{\sqrt{p_j}} x_j e_j^{\intercal}\right)^{\intercal} = \left( \sum_{i=1}^n \frac{\bdelta_i}{\sqrt{p_i}} x_i e_i^{\intercal} \right) \left( \sum_{j=1}^n \frac{\bdelta_j}{\sqrt{p_j}} e_j x_j^{\intercal} \right) = \sum_{i=1}^n \frac{\bdelta_i}{p_i} x_i x_i^{\intercal}.
\end{align*}
We start by performing a standard symmetrization argument (note that $\beps_1,\dots,\beps_n$ are i.i.d.\ Rademacher random variables):
\begin{align*}
\Ex_{\bdelta_1,\dots, \bdelta_n}\left[  \left\| \sum_{i=1}^n \frac{\bdelta_i}{p_i} \cdot x_i x_i^{\intercal} \right\|_2 \right ]&\leq 2 \Ex_{\substack{\bdelta_1,\dots, \bdelta_n \\ \beps_1, \dots, \beps_n}}\left[ \left\| \sum_{i=1}^n \beps_i \frac{\bdelta_i}{p_i} \cdot x_i x_i^{\intercal} \right\|_2\right] + \|AA^{\intercal}\|_2
\end{align*}
Now consider any fixed setting of $\bdelta_1, \dots, \bdelta_n$, which we refer to as $\delta_1,\dots, \delta_n$, and we let $S$ denote the set of selected indices. We are now left with upper bounding the expected spectral norm under the Rademacher random variables
\begin{align}
\Ex_{\beps_i : i \in S}\left[ \left\| \sum_{i \in S} \beps_i \cdot \frac{x_i x_i^{\intercal}}{p_i} \right\|_2\right].  \label{eq:spect}
\end{align}
Importantly, there are only $|S|$ of them. Thus, consider the $d \times r$ matrix $E$ whose columns form an orthonormal basis of $\Span(x_i : i \in S)$. Furthermore, we can write each $x_i = E y_i$, where $y_i \in \R^{r}$, and crucially, $r \leq |S|$. In this language, (\ref{eq:spect}) is exactly equal to:
\begin{align*}
\Ex_{\beps_i : i \in S}\left[ \left\| \sum_{i\in S} \beps_i \cdot \frac{(E y_i) (E y_i)^{\intercal}}{p_i}\right\|_2 \right] = \Ex_{\beps_i : i \in S}\left[ \left\| E \left(\sum_{i\in S} \beps_i \cdot \frac{y_i y_i^{\intercal}}{p_i}\right) E^{\intercal}\right\|_2 \right] = \Ex_{\beps_i : i \in S}\left[ \left\| \sum_{i\in S} \beps_i \cdot \frac{y_i y_i^{\intercal}}{p_i} \right\|_2 \right] ,
\end{align*}
since $E$ has orthonormal columns, and hence does not affect the spectral norm. We now apply the matrix Rademacher series bound (Theorem~4.1 in~\cite{T12}), and bound for any $u \geq 0$,
\begin{align*}
\Ex_{\beps_i : i \in S} \left[ \left\| \sum_{i \in S} \beps_i \cdot \frac{y_i y_i^{\intercal}}{p_i} \right\|_2 \right] &= \int_{t:0}^{\infty} \Prx_{\beps_i : i \in S}\left[ \left\| \sum_{i\in S} \beps_i \cdot \frac{y_i y_i^{\intercal}}{p_i} \right\|_2 \geq t \right] dt \leq u + \int_{t:u}^{\infty} 2r e^{-t^2 / (2\sigma^2)} dt,
\end{align*}
since probabilities are always at most $1$ (so the integral over $[0,u]$ is at most $u$), and we have $\sigma^2$ given by
\begin{align*}
\sigma^2 = \left\| \sum_{i \in S} \frac{\| y_i\|_2^2}{p_i} \cdot \frac{y_i y_i^{\intercal}}{p_i}  \right\|_2 \leq \max_{i \in S} \frac{\| y_i\|_2^2}{p_i} \cdot \left\| \sum_{i \in S} \frac{y_i y_i^{\intercal}}{p_i} \right\|_2 = \max_{i \in S} \frac{\| x_i\|_2^2}{p_i} \cdot \left\| \sum_{i \in S} \frac{x_i x_i^{\intercal}}{p_i} \right\|_2.
 \end{align*}
The first step bounds the spectral norm of the sum of positive semi-definite matrices with positive scalar multiples (namely, the PSD matrices are $y_iy_i^{\intercal}/p_i$ and their positive scalar multiples $\|y_i\|_2^2/p_i$) by at most the spectral norm of the sum of these PSD matrices times the largest scalar multiple. We now upper bound the integral by summing over all intervals of the form $[u + (j-1) \sigma, u + j \sigma]$ over all $j \in \N$, and we obtain the following simplification:
 \begin{align*}
 \Ex_{\beps_i : i \in S} \left[ \left\| \sum_{i \in S} \beps_i \cdot \frac{x_i x_i^{\intercal}}{p_i} \right\|_2 \right] &\leq u + 2r \int_{t:u}^{\infty} \exp\left( \frac{-t^2}{2\sigma^2} \right) dt \leq u + 2r \sigma \sum_{j=1}^{\infty} \exp\left( -\frac{(u + (j-1) \sigma)^2}{2\sigma^2} \right) \\
 			&\leq u + 2r \sigma \cdot \exp\left(-\frac{u^2}{2\sigma^2}\right) \sum_{j=1}^{\infty} \exp\left(-(j-1)^2/2 \right) \lsim \sigma \sqrt{\log (2r)},
 \end{align*}
 by setting $u = \sigma \sqrt{2\log(2r)}$ (if $r = 0$, every $x_i$ with $i \in S$ is zero and the bound is trivial). Since $r \leq |S|$, this is $\lsim \sigma\sqrt{\log(e+|S|)}$.

We now reintroduce the random choice of $\bdelta_1, \dots, \bdelta_n$, and then apply Cauchy-Schwarz to get:
 \begin{align*}
 \Ex_{\bdelta_1,\dots, \bdelta_n}\left[ \left\| \sum_{i=1}^n \frac{\bdelta_i}{p_i} \cdot x_i x_i^{\intercal} \right\|_2 \right] - \| A A^{\intercal} \|_2 &\lsim  \Ex_{\bdelta_1,\dots, \bdelta_n}\left[ \sqrt{\log(e+|\bS|)} \cdot \max_{i \in \bS} \frac{\| x_i\|_2}{\sqrt{p_i}} \cdot \left\| \sum_{i=1}^n \frac{\bdelta_i}{p_i} \cdot x_i x_i^{\intercal}  \right\|_2^{1/2} \right] \\
 	&\lsim \left( \Ex_{\bdelta_1,\dots, \bdelta_n}\left[\log(e+|\bS|) \cdot \max_{i \in \bS} \frac{\|x_i \|_2^2}{p_i} \right]\right)^{1/2} \\
 	&\qquad \cdot \left( \Ex_{\bdelta_1,\dots, \bdelta_n}\left[ \left\|\sum_{i=1}^n \frac{\bdelta_i}{p_i} \cdot x_i x_i^{\intercal} \right\|_2 \right] \right)^{1/2},
 \end{align*}
where the final step follows from Cauchy-Schwarz. Observe that we have an expression of the form $E \leq \|A\|_2^2 + C_0\sqrt{bE}$, where $b$ is the first expectation on the right, which implies $\sqrt{E} \leq \|A\|_2 + C_0\sqrt{b}$. Therefore we can conclude that
 \begin{align*}
 \Bigl(\Ex_{\bdelta_1,\dots, \bdelta_n}\left[  \left\| \sum_{i=1}^n \frac{\bdelta_i}{p_i} \cdot x_i x_i^{\intercal} \right\|_2\right]\Bigr)^{1/2} \leq \|A\|_2 + C_0\Bigl(\Ex_{\bdelta_1,\dots, \bdelta_n}\left[ \log(e+|\bS|) \cdot \max_{i \in \bS} \frac{\| x_i\|_2^2}{p_i} \right]\Bigr)^{1/2}.
 \end{align*}
Since the left-hand side is $(\E_{\bS}\|A\bS\|_2^2)^{1/2} \geq \E_{\bS}\|A\bS\|_2$ and $\max_{i \in \bS} \|x_i\|_2^2/p_i = \|A\bS\|_{1\to 2}^2$, this proves Theorem~\ref{thm:rv}.

\subsection{Proof of Proposition~\ref{prop:decoupling}}\label{sec:decoupling}
Writing $\bS_i := \bS_{ii}$, we can express $\bS H \bS^{\intercal}$ as a sum over basis vectors: 
\[ \bS H\bS^{\intercal} = \sum_{i \neq j} \bS_i \bS_j H_{i,j} e_i e_j^{\intercal} \]
Adding in independent random variables $
\bdelta_1,\dots,\bdelta_n \sim \Ber(1/2)$, we get
\[ \bS H \bS^{\intercal} = \sum_{i \neq j} 4 \Ex_{\delta}[\bdelta_i (1 -\bdelta_j)] \bS_i \bS_j H_{i,j} e_i e_j^{\intercal} = 4 \Ex_{\delta} \left[ \sum_{i \neq j}\bdelta_i (1 -\bdelta_j) \bS_i \bS_j H_{i,j} e_i e_j^{\intercal} \right] \]

Now by Jensen's inequality we can pull the expectation over $\delta$ outside.
\[\Ex_{\bS} \left\| 4 \Ex_\delta \left[ \sum_{i \neq j}\bdelta_i (1 -\bdelta_j) \bS_i \bS_j H_{i,j} e_i e_j^{\intercal} \right] \right\|_2 \leq 4 \Ex_{\bS,\delta} \left\| \sum_{i \neq j}\bdelta_i (1 -\bdelta_j) \bS_i \bS_j H_{i,j} e_i e_j^{\intercal} \right\|_2\]

Fix a realization of $\bdelta$, and let $T = \{i :\bdelta_i = 1\}$ be the set of rows, and let $\ol{T} = \{j :\bdelta_j = 0\}$ be the set of columns. We have that  $\bdelta_i (1 -\bdelta_j)$ is only non-zero when $i \in T$ and $j \in \ol{T}$. Therefore, the sum simplifies:
\[ \sum_{i \in T, j \in \ol{T}} \bS_i \bS_j H_{i,j} e_i e_j^{\intercal} \]
Because the entries of $\bS$ are independent, the variables $\bS_j : j \in \ol{T}$ are independent of $\bS_i: i \in T$. Thus, replacing $\bS_j : j \in \ol{T}$ with the corresponding variables $\bS'_j : j \in \ol{T}$ from the independent copy $\bS'$ does not change the expectation:
\[ \Ex_{\bS} \left\| \sum_{i \in T, j \in \ol{T}} \bS_i \bS_j H_{i,j} e_i e_j^{\intercal} \right\|_2 = \Ex_{\bS, \bS'} \left\| \sum_{i \in T, j \in \ol{T}} \bS_i \bS'_j H_{i,j} e_i e_j^{\intercal} \right\|_2 \]

We also have that 
\[ \|(\bS H\bS'^{\intercal})_{T \times \ol{T}}\|_2 \leq \|\bS H\bS'^{\intercal}\|_2 \] which concludes the proof.

\subsection{Proof of Lemma~\ref{lem:bl}}\label{sec:bl-proof}
We follow the argument of~\cite{BL06}. Throughout, vectors are indexed by $[|\bS|]$, and for a vector $x$ and a set $U \subseteq [|\bS|]$, we write $x_U$ for the vector which agrees with $x$ on $U$ and is zero outside of $U$. We write $\ind_U$ for the indicator vector of $U$.

Since $Y$ is symmetric, its spectral norm is the largest Rayleigh quotient,
\[ \|Y\|_2 = \max_{x \neq 0}\frac{|x^{\intercal}Yx|}{\|x\|_2^2}. \]
The hypothesis of the lemma is a bound on a similar quotient, but only for \emph{cut vectors}, that is, indicator vectors of disjoint non-empty sets $U$ and $V$. Indeed, $Y(U,V) = \ind_U^{\intercal}Y\ind_V$ and $\|\ind_U\|_2\|\ind_V\|_2 = \sqrt{|U||V|}$, so the hypothesis states that
\[ \frac{|\ind_U^{\intercal}Y\ind_V|}{\|\ind_U\|_2\|\ind_V\|_2} \leq \alpha \qquad \text{for all disjoint } U, V. \]
The proof extends this bound from cut vectors to all vectors in three steps. First, we allow signs, then we allow entries of different magnitudes which are bounded by the same value, and finally we allow arbitrary vectors by splitting them into pieces whose entries have the same magnitude up to a factor of $2$. Two pieces of similar magnitudes are handled by the cut bound. Two pieces of very different magnitudes are handled by the row sum bound $\rho$, which costs little since one of the two pieces is much smaller than the other. The factor $1 + \log^+(\rho/\alpha)$ comes from the number of pieces of similar magnitude to a given piece, each of which we handle with the cut bound.

\paragraph{Step 1: Signed cut vectors.} Let $U$ and $V$ be disjoint, non-empty, and let $\sigma \in \{-1,1\}^U$ and $\tau \in \{-1,1\}^V$ be signs, viewed as vectors which are zero outside of $U$ and $V$. Split $U = U_+ \sqcup U_-$ and $V = V_+ \sqcup V_-$ according to the signs, so that $\sigma = \ind_{U_+} - \ind_{U_-}$ and $\tau = \ind_{V_+} - \ind_{V_-}$. Expanding $\sigma^{\intercal}Y\tau$ into four cuts and applying the hypothesis to each of them,
\[ |\sigma^{\intercal}Y\tau| \leq \alpha\big(\sqrt{|U_+|} + \sqrt{|U_-|}\big)\big(\sqrt{|V_+|} + \sqrt{|V_-|}\big) \leq 2\alpha\sqrt{|U||V|}, \]
where the last step uses $\sqrt{s} + \sqrt{t} \leq \sqrt{2(s+t)}$.

\paragraph{Step 2: Flat vectors.} We say that $x$ is \emph{$a$-flat on $U$} if $x$ is zero outside of $U$ and $|x_i| \leq a$ for every $i \in U$. We first consider two flat vectors on disjoint sets. Let $x$ be $a$-flat on $U$ and $y$ be $b$-flat on $V$, where $U$ and $V$ are disjoint. For fixed $y$, the quantity $x^{\intercal}Yy$ is linear in $x$, so its absolute value is maximized over the box $[-a,a]^U$ at a vertex $x = a\sigma$ with $\sigma \in \{-1,1\}^U$. The same holds for $y$, so Step 1 gives
\begin{align}\label{eq:bl-flat-disjoint}
|x^{\intercal}Yy| \leq ab\max_{\sigma,\tau}|\sigma^{\intercal}Y\tau| \leq 2\alpha ab\sqrt{|U||V|}.
\end{align}
Now we consider a single flat vector, where the sets are not disjoint. Let $x$ be $a$-flat on $U$. We reduce to the disjoint case by a random partition. Put every $i \in U$ into $\bU_1$ or $\bU_2$ independently with probability $1/2$ each. For $i \neq j$, the probability that $i \in \bU_1$ and $j \in \bU_2$ is $1/4$, and since $Y$ has zero diagonal, only pairs $i \neq j$ contribute to $x^{\intercal}Yx$. Hence
\[ \E\big[x_{\bU_1}^{\intercal}Yx_{\bU_2}\big] = \frac14\sum_{i \neq j}x_iY_{ij}x_j = \frac14\,x^{\intercal}Yx. \]
For every partition, \eqref{eq:bl-flat-disjoint} gives $|x_{\bU_1}^{\intercal}Yx_{\bU_2}| \leq 2\alpha a^2\sqrt{|\bU_1||\bU_2|} \leq \alpha a^2|U|$, so
\begin{align}\label{eq:bl-flat-single}
|x^{\intercal}Yx| \leq 4\alpha a^2|U|.
\end{align}
This is the only place where we use that $Y$ has zero diagonal. Without it, the cut bound gives no information about the diagonal entries.

\paragraph{Step 3: All vectors.} Fix a unit vector $x$. We split $x$ into flat pieces at dyadic scales. For $k \geq 0$, let
\[ S_k = \big\{i : 2^{-k-1} < |x_i| \leq 2^{-k}\big\} \qquad\text{and}\qquad a_k = 2^{-k}\sqrt{|S_k|}. \]
Since $\|x\|_2 = 1$, every entry has $|x_i| \leq 1$, so the sets $S_k$ partition the support of $x$, and $x = \sum_k x_{S_k}$. Each piece $x_{S_k}$ is $2^{-k}$-flat on $S_k$. The quantity $a_k$ measures the size of the piece: since $2^{-k} < 2|x_i|$ for $i \in S_k$, we have $a_k^2 < 4\|x_{S_k}\|_2^2$, and summing over $k$,
\[ \sum_k a_k^2 \leq 4. \]
Expanding the Rayleigh quotient over the pieces,
\[ |x^{\intercal}Yx| \leq \sum_{k,l}\big|x_{S_k}^{\intercal}Yx_{S_l}\big|. \]
Let $r \geq 0$ be an integer, which we choose at the end. We say that two pieces $k$ and $l$ are \emph{near} if $|k - l| \leq r$ and \emph{far} otherwise.

We start with the near pairs, for which we use the cut bound. For $k = l$, \eqref{eq:bl-flat-single} gives $|x_{S_k}^{\intercal}Yx_{S_k}| \leq 4\alpha\,2^{-2k}|S_k| = 4\alpha a_k^2$. For $k \neq l$, \eqref{eq:bl-flat-disjoint} gives $|x_{S_k}^{\intercal}Yx_{S_l}| \leq 2\alpha\,2^{-k}2^{-l}\sqrt{|S_k||S_l|} = 2\alpha a_ka_l \leq \alpha(a_k^2 + a_l^2)$. Every $k$ has at most $2r$ near pieces $l \neq k$, so
\[ \sum_{|k-l| \leq r}\big|x_{S_k}^{\intercal}Yx_{S_l}\big| \leq 4\alpha\sum_ka_k^2 + 4r\alpha\sum_ka_k^2 \leq 16\alpha(r + 1). \]

Now we turn to the far pairs, for which we use the row sum bound. By symmetry, it suffices to consider the pairs with $k > l + r$, and to multiply by $2$. For $i \in S_k$ and $j \in S_l$ with $k > l + r$, the entry $x_i$ is much smaller than $x_j$: $|x_i| \leq 2^{-k} \leq 2^{-r}2^{-l-1} < 2^{-r}|x_j|$. Hence $|x_iY_{ij}x_j| \leq 2^{-r}x_j^2|Y_{ij}|$, and summing over all such pairs,
\[ \sum_{k > l + r}\big|x_{S_k}^{\intercal}Yx_{S_l}\big| \leq 2^{-r}\sum_jx_j^2\sum_i|Y_{ij}| \leq 2^{-r}\rho, \]
where we used that every column of $Y$ has absolute sum at most $\rho$, since $Y$ is symmetric. So the far pairs contribute at most $2^{1-r}\rho$.

Finally, we choose $r$ to balance the two bounds. Let $r = 0$ if $\rho \leq \alpha$, and $r = \lceil\log_2(\rho/\alpha)\rceil$ otherwise. In both cases, $2^{1-r}\rho \leq 2\alpha$ and $r \leq 1 + \log_2^+(\rho/\alpha)$. Combining the near and far pairs,
\[ |x^{\intercal}Yx| \leq 16\alpha(r+1) + 2\alpha \lsim \alpha\big(1 + \log^+(\rho/\alpha)\big). \]
Since this holds for every unit vector $x$, the bound on $\|Y\|_2$ follows.

\end{document}